\documentclass[12pt,a4paper]{article}
\pdfoutput=1
\usepackage{graphicx,epsfig}
\usepackage{dcolumn} 
\usepackage{slashed,color,amsmath,amssymb}
\usepackage{jheppub}
\usepackage{enumitem}
\usepackage{bm}
\usepackage{layouts}
\usepackage[svgnames]{xcolor}
\usepackage{caption, subcaption}
\usepackage{multirow}
\usepackage{verbatim}
\usepackage[normalem]{ulem}
\usepackage{parskip}
\usepackage{slashed}
\usepackage{subcaption}
\usepackage{cleveref}
\newcommand{\be}{\begin{equation}}
\newcommand{\ee}{\end{equation}}
\newcommand{\bea}{\begin{eqnarray}}
\newcommand{\eea}{\end{eqnarray}}
\newcommand{\bit}{\begin{itemize}}
\newcommand{\eit}{\end{itemize}}

\definecolor{newgreen}{HTML}{009900}

\newcommand\thefontsize{The current font size is: \f@size pt}

  \definecolor{fsred}{HTML}{c71616}

\definecolor{fsblue}{HTML}{1e88e5}

\definecolor{fsyellow}{HTML}{dca607}

\definecolor{fsgreen}{HTML}{014d40}

\definecolor{fsviolet}{HTML}{a11b9f}

\definecolor{newpurple}{HTML}{7B1DAA}

\def\gsim{\lower0.5ex\hbox{$\:\buildrel >\over\sim\:$}}
\def\lsim{\lower0.5ex\hbox{$\:\buildrel <\over\sim\:$}}

\hypersetup{
   colorlinks=true,       
   linkcolor=blue,        
   citecolor=red,         
   filecolor=magenta,     
}

\title{Light neutralino dark matter in the pMSSM beyond standard cosmology}

        \author[a]{Genevi\`eve B\'elanger,}
        \emailAdd{belanger@lapth.cnrs.fr}
        \affiliation[a]{LAPTh, Universit\'e Savoie Mont Blanc, CNRS, B.P. 110,  
F-74941 Annecy Cedex, France}
					
	\author[b]{Rhitaja Sengupta,}
	\emailAdd{rhitaja@ucas.ac.cn}
        \affiliation[b]{International Centre for Theoretical Physics Asia-Pacific (ICTP-AP), University of Chinese Academy of Sciences, 100190 Beijing, China}

        \author[c]{Anand Sharma}
	\emailAdd{anandsharma2@iisc.ac.in}
    	\affiliation[c]{Centre for High Energy Physics, Indian Institute of Science, Bengaluru 560012, India}
    
\abstract{
Current constraints from dark matter direct detection experiments and electroweakino searches at the LHC severely restrict the viability of light neutralino dark matter in the phenomenological Minimal Supersymmetric Standard Model (pMSSM) under standard cosmological assumptions. We revisit this scenario in a non-standard cosmology with entropy dilution from late scalar decays. In assessing the current experimental constraints, we identify subtleties in the applicability of recasting frameworks such as \texttt{SModelS} to spectra with very light neutralinos and investigate the validity of the mass degeneracy approximation for heavier electroweakinos through dedicated \texttt{XGBoost}-based collider analyses. For the surviving parameter space, we determine the scalar decay widths and corresponding reheating temperatures required to reproduce the observed relic abundance through WIMP-like and FIMP-like mechanisms. Within our framework, the Big Bang Nucleosynthesis constraint on the reheating temperature imposes a lower bound of approximately 22--27\,MeV on the neutralino mass for higgsinos below 2\,TeV. Finally, we show that future direct detection experiments, together with invisible Higgs decay measurements and electroweakino searches at the Future Circular Collider, can potentially probe major parts of the surviving parameter space, including regions below the direct detection neutrino floors.
}

\begin{document}
 \maketitle
 
\interfootnotelinepenalty=10000
\raggedbottom

\section{Introduction}

What constitutes the dark matter (DM) in our Universe is still one of the biggest unsolved problems in fundamental science, which the Standard Model of particle physics (SM) fails to explain. For decades, weakly interacting massive particles (WIMPs) were among one of the most compelling and well-motivated DM candidates\,\cite{Lee:1977ua,Steigman:1984ac,Roszkowski:2017nbc}. However, the recent sensitivity of direct detection (DD) experiments along with collider searches have severely constrained large regions of the WIMP parameter space\,\cite{Arcadi:2024ukq}.  

A similar fate has befallen on the lightest neutralino ($\widetilde{\chi}_1^0$), which has been a popular DM candidate predicted by the minimal supersymmetric extension of the Standard Model (MSSM)\,\cite{Goldberg:1983nd,Ellis:1983ew,Jungman:1995df}.
If we focus on a light $\widetilde{\chi}_1^0$, {\it i.e.,} below  100\,GeV, it has to be a bino-like neutralino\,\cite{Dreiner:2009ic} due to constraints from the Large Electron-Positron (LEP) collider\,\cite{OPAL:2003wxm}.
In the standard cosmological framework, because the bino-like neutralino has an inherently suppressed annihilation cross-section, it typically overproduces the DM relic density. The only viable parameter spaces where it avoids overshooting the observed cosmological abundance for heavy sfermions are the narrow $Z$- and $h$-boson funnel regions, where resonant annihilation occurs.

Previous studies have examined these funnel regions within the phenomenological MSSM (pMSSM) in light of contemporary experimental bounds\,\cite{Bottino:2002ry,Belanger:2001am,Hooper:2002nq,Belanger:2003wb,AlbornozVasquez:2010nkq,Calibbi:2011ug,Arbey:2012na,Choudhury:2012tc,Boehm:2013qva,Choudhury:2013jpa,Belanger:2013pna,Chakraborti:2014gea,Calibbi:2014lga,Cahill-Rowley:2014boa,Han:2014nba,Belanger:2015vwa,Chakraborti:2015mra,Hamaguchi:2015rxa,Cao:2015efs,ATLAS:2015wrn,Bagnaschi:2015eha,Barman:2017swy,Abdughani:2017dqs,Pozzo:2018anw,GAMBIT:2018gjo,Barman:2020vzm,KumarBarman:2020ylm,Wang:2020dtb,VanBeekveld:2021tgn,Barman:2022jdg,Barman:2024xlc,ATLAS:2024qmx,Wang:2026owv,AliMuhammad:2026hza,Bao:2026mir}.
They revealed that the combination of stringent DD upper limits and direct electroweakino searches at the Large Hadron Collider (LHC) have cornered the lightest neutralino into narrow slivers of parameter space\,\cite{LZ:2025zpw,XENON:2025vwd,PandaX:2025rrz,ATLAS:2021yqv,CMS:2022sfi}. Given that ongoing experiments, such as the LUX-ZEPLIN (LZ) dark matter experiment and the LHC Run-3, are expected to fully probe or potentially exclude these remaining pockets, a critical question arises: {\it Does this signal the end of light neutralino dark matter in the pMSSM scenario?}

In this work, we re-evaluate this paradigm by departing from the standard cosmological framework ~\cite{McDonald:1989jd,Giudice:2000ex,Bernal:2022wck} . We investigate the light neutralino DM candidate within a non-standard cosmological history, where the early Universe experiences entropy injection due to the late decay of a heavy particle in the thermal bath, such as an inflaton. This entropy production dilutes the frozen-out neutralino abundance, naturally opening up extensive regions of the pMSSM parameter space that were previously discarded solely due to overabundance in the standard scenario. 
Neutralino dark matter in low-temperature reheating scenarios has been studied in Refs.~\cite{Gelmini:2006pw,Gelmini:2006pq,Roszkowski:2014lga,Fornengo:2002db,Drees:2018dsj} where it was shown that the relic abundance can be either enhanced or suppressed, depending on whether the inflaton decays directly into dark matter. In this work, we assume that inflaton decays into dark matter are negligible and investigate the current status, future prospects, and complementarity of different experimental probes of light neutralino dark matter. Finally, we explore the inverse problem: {\it Can a positive signal across these various experimental fronts provide a unique window into the properties of the underlying non-standard cosmological model?}

The rest of the paper is organised as follows -- in Section\,\ref{sec:framework} we briefly discuss the pMSSM and the non-standard cosmology frameworks. We then discuss the relevant constraints and the current status of the lightest neutralino DM in the pMSSM with non-standard cosmology in Section\,\ref{sec:current}. In Section\,\ref{sec:collider}, we illustrate an \texttt{XGBoost}-based collider analysis and its prospect to assess the validity of the mass degeneracy assumption commonly adopted when interpreting experimental results in the context of realistic parameter space points.
In Section\,\ref{sec:future}, 
we discuss the prospects of upcoming experiments for probing the DM parameter space within the considered framework, highlighting the complementarity among different experimental searches.
Finally, in Section\,\ref{sec:concl}, we discuss how a potential observation of a light neutralino DM signal could constrain the scalar decay width and the reheating temperature, and summarise our conclusions.

\section{The framework: pMSSM with non-standard cosmology}
\label{sec:framework}

In the pMSSM framework, a possible well-motivated DM candidate is the $\widetilde{\chi}_1^0$ lightest supersymmetric particle (LSP), which can be written as 
\begin{eqnarray}
\widetilde{\chi}_1^0 = N_{11}\widetilde{B} + N_{12}\widetilde{W}_3 + N_{13}\widetilde{H}_1^0 + N_{14}\widetilde{H}_2^0,
\label{eq:chi10}
\end{eqnarray}
where, $N_{1i}$ represents the amount of bino ($\widetilde{B}$, $i=1$), wino ($\widetilde{W}_3$, $i=2$) and  higgsinos ($\widetilde{H}_1^0$/$\widetilde{H}_2^0$, $i=3,4$) admixtures.
In the present work, we consider the bino component to be dominant, since we are interested in the light DM parameter space. Below we first discuss our scanning procedure for the pMSSM parameter space, and later outline the deviation from the standard cosmological picture.


\subsection{Our scanning procedure}
 
We consider the pMSSM parameter space with ten free parameters defined at the electroweak scale. Our focus is the light neutralino sector with $m_{\widetilde{\chi}_1^0} \leq 40$\,GeV. This mass range is chosen to avoid the $Z$- and $h$-funnel regions, which have already been extensively explored in previous studies. Moreover, within the framework of standard cosmology with a thermal DM, we do not expect viable parameter points in this mass range, since the predicted dark matter relic density typically exceeds the observed value.

The input parameters which capture the physics of the Higgs and electroweakino sectors are: $M_{1}$, the bino mass, $M_{2}$, the wino mass~($M_{1}$ and $M_{2}$ are collectively referred to as the gaugino masses), $\mu$, the higgsino mass, $\tan\beta$, the ratio of the Higgs vacuum expectation values, $M_A$, the pseudoscalar mass, $M_{\tilde{Q}_{3l}}$, $M_{\tilde{t}_{R}}$, $M_{\tilde{b}_{R}}$, the mass of the third generation squarks, $A_{t}$, trilinear coupling of the stop, and $M_{3}$, the mass of the gluino. We perform a random scan 
over ten input parameters for the pMSSM in the following range:
\begin{eqnarray}
1~{\rm GeV} < M_{1} < 40~ {\rm GeV}, ~1~{\rm TeV} < M_{2} < 3~ {\rm TeV}, \nonumber \\ 
100~{\rm GeV} < \mu <~2~ {\rm TeV}, ~2 <  \tan{\beta} < 50, \nonumber \\
~100~{\rm GeV} < M_{A} < 5~{\rm TeV}, ~3~{\rm TeV} < M_{\tilde{Q}_{3L}} < 10~{\rm TeV}, \nonumber \\
3~{\rm TeV} < M_{\tilde{t}_{R}} < 10~{\rm TeV}, ~3~{\rm TeV} < M_{\tilde{b}_{R}} < 10~{\rm TeV}, \nonumber \\ 
-10~{\rm TeV} < A_{t} < 10~ {\rm TeV}, ~2~{\rm TeV} < M_{3} < 5~ {\rm TeV}, 
\label{eq:scan}
\end{eqnarray}
while we fix
\begin{eqnarray}
M_{\tilde{Q}_{1,2L}} = M_{\tilde{u}_{1,2R}} = M_{\tilde{d}_{1,2R}} = 5\,{\rm TeV}, ~ A_{u/d/c/s/b} = 0, \nonumber \\
M_{\tilde{L}_{1,2,3L}} = M_{\tilde{e}_{1,2,3R}} = 2\,{\rm TeV}, ~ A_{e/\mu/\tau} = 0. 
\label{eq:fix}
\end{eqnarray}
Given our lightest neutralino has to be dominantly bino-like, we scan $M_1$ in the low mass region. The coupling of $Z$ and $h$ bosons to a pair of $\tilde{\chi}_1^0$ also depends on its higgsino ($\widetilde{H}$) and wino ($\widetilde{W}$) components. 
We are primarily interested in the higgsino-like next-to-lightest supersymmetric partner~(NLSP) in the present work due to the existing relatively stronger limits on wino-like NLSPs. Hence, $M_2$ is scanned above 1\,TeV, while $|\mu|$ is varied starting from a comparatively lower value of 100\,GeV, considering only positive values of $\mu$ in the present work\,\footnote{Motivated by the stronger constraints on the positive $\mu$ scenario in the standard cosmology\,\cite{Barman:2022jdg,Barman:2024xlc}, we revisit it in a non-standard cosmological framework.}.

In our analysis, we perform a random scan over the selected parameter space and generate the corresponding particle spectra using \texttt{FeynHiggs-2.19.0}\,\cite{Heinemeyer:1998yj,Bahl:2018qog}. For each parameter space point, we then calculate the flavor observables, Higgs signal strengths and compare it against the heavy Higgs boson searches at the LHC, which we discuss further in Section\,\ref{ssec:present_constaints}. We use \texttt{micrOMEGAs-7.1.10}\,\cite{Belanger:2026asz} for the computation of the dark matter observables, such as the direct detection cross-sections, indirect detection rates, as well as the relic density. As we discussed before, the light bino-like DM is usually overabundant away from the funnel regions in the standard cosmology. In the next section, we discuss how one can still obtain the correct relic abundance for a light bino-like DM on deviating from the standard cosmology.


\subsection{The light neutralino DM in the non-standard cosmology}
\label{ssec:non_std}


In the region of the pMSSM parameter space considered here, annihilation of the light bino-like neutralino proceeds predominantly through $Z$ and $h$ boson exchange. Direct detection searches and limits on invisible $Z$ and Higgs decays, where kinematically allowed, constrain the corresponding couplings. For the points of interest surviving these constraints, neutralino annihilation is too weak to reproduce the observed dark matter abundance through thermal freeze-out in a standard radiation-dominated cosmology.

In the non-standard cosmological scenario considered, the inflaton, $\phi$, continues to decay into the radiation bath after neutralino freeze-out, with a total decay width $\Gamma_\phi$. 
The resulting entropy production increases the comoving entropy and dilutes the neutralino abundance, conventionally expressed in terms of the yield $Y_\chi=n_\chi/s$, where $n_\chi$  and $s$ denote the neutralino number density and the entropy density of the thermal bath, respectively.

The evolution of the cosmological background is governed by a set of coupled Boltzmann equations for the inflaton energy density,  $\rho_\phi$, and the entropy density of the Standard Model (SM) radiation bath~\cite{Gelmini:2006pw}
\begin{eqnarray}
    \frac{d\rho_\phi}{dt} + 3\, H\, \rho_\phi &=& - \Gamma_\phi\, \rho_\phi\,, \label{eq:BEa0}\\
    \frac{ds}{dt} + 3\, H\, s &=& + \frac{\Gamma_\phi\, \rho_\phi}{T}\,, \label{eq:BEb0}
\end{eqnarray}
where $T$ is the temperature of the radiation bath. The Hubble expansion rate $H$ is determined by the Friedmann equation,
\begin{equation}
    H^2 = \frac{8\pi}{3}\, \frac{\rho_\phi + \rho_R}{M_P^2} \,,
\end{equation}
where $M_P \simeq 1.2 \times 10^{19}$~GeV is the Planck mass, and $\rho_R$ denotes  the SM energy density.
The evolution of the neutralino number density, $n_\chi$, is described by
\begin{equation} \label{eq:BEc0}
    \frac{dn_\chi}{dt} + 3 H n_\chi
    = -\langle\sigma v\rangle
    \left(n_\chi^2-n_{\chi,\mathrm{eq}}^2\right),
\end{equation}
where $\langle\sigma v\rangle$ is the thermally averaged neutralino annihilation cross section and $n_\text{eq}$ is its equilibrium number density.

For a smaller inflaton decay width, $\Gamma_\phi$, reheating is delayed, generally resulting in greater entropy production after neutralino freeze-out and, consequently, stronger dilution of the relic abundance.
This assumes that direct neutralino production from inflaton decays is negligible. We determine the reheating temperature $T_{\rm rh}$ numerically using  \texttt{micrOMEGAs} from the condition $\rho_\phi(T_{\rm rh})=\rho_{\rm SM}(T_{\rm rh})$\,\cite{Belanger:2026asz} and  impose the BBN-motivated lower bound $T_{\rm rh}>4\,\mathrm{MeV}$.
During the scalar-dominated era, for $\rho_\phi \gg \rho_{\rm SM}$ and $H \gg \Gamma_\phi$, the Hubble expansion rate can be approximated as
\begin{equation}
H(T) \simeq 
\frac{2\pi^3g_*(T)}{9}
\frac{T^4}{\Gamma_\phi M_P^2},
\end{equation}
where $g_*(T)$ is the effective relativistic degrees of freedom contributing to the energy density. For a given temperature, a smaller value of $\Gamma_\phi$ drives a faster expansion.
   
\section{The current status}
\label{sec:current}

We begin this section by reviewing the constraints relevant to the pMSSM parameter space for light neutralino DM, before presenting our results. We treat the relic density constraint differently -- for the surviving regions of parameter space, we determine the range of $\Gamma_\phi$ that yields the observed DM relic abundance.



\subsection{Present constraints}
\label{ssec:present_constaints}

\vspace*{0.3cm}

\textbf{Bounds from LEP, flavour observables, and the Higgs sector}

For all points in the parameter space, we impose the SM-like Higgs boson mass constraint by requiring an overlap between the $2\sigma$ interval of the ATLAS measurement, $m_h=125.11\pm0.11$\,GeV\,\cite{ATLAS:2023hig}, and the theoretically predicted interval, $[m_h-\Delta_{m_h}^{\rm FH},m_h+\Delta_{m_h}^{\rm FH}]$, where $\Delta_{m_h}^{\rm FH}$ denotes the theoretical uncertainty in the Higgs boson mass as estimated by \texttt{FeynHiggs}. We further require $\Delta_{m_h}^{\rm FH}<1$\,GeV. These requirements are imposed at the scanning stage itself to ensure that all generated points satisfy the Higgs mass constraint.

We apply limits on the partial decay width of the invisible decay of $Z$-boson from new physics, $\Gamma_{\rm inv}^{\rm new}<2$\,MeV\,\cite{ALEPH:2005ab}, chargino mass, $m_{\chi_1^{\pm}}>103$\,GeV\,\cite{OPAL:2003wxm}, and cross-section of associated production of neutralinos in final states with jets, $\sigma(e^+e^-\rightarrow\tilde{\chi}_1^0\tilde{\chi}_2^0)\times{\rm Br}(\tilde{\chi}_2^0\rightarrow\tilde{\chi}_1^0+{\rm jets}) + \sigma(e^+e^-\rightarrow\tilde{\chi}_1^0\tilde{\chi}_3^0)\times{\rm Br}(\tilde{\chi}_3^0\rightarrow\tilde{\chi}_1^0+{\rm jets}) <0.1$\,pb\,\cite{OPAL:2003wxm}, as obtained from experiments at LEP. 

We also include the flavor physics constraints on various observables, like the branching fractions of processes $b\rightarrow s\gamma$, $B_s\rightarrow \mu^+\mu^-$, and $B\rightarrow \tau\nu$ which are required to satisfy $3.11\times10^{-4}<{\rm Br}(b\rightarrow s\gamma)<3.87\times10^{-4}$\,\cite{ParticleDataGroup:2026mpi}, $2.70\times10^{-9}<{\rm Br}(B_s\rightarrow \mu^+\mu^-)<3.83\times10^{-9}$\,\cite{LHCb:2026oio}, and $0.83<({\rm Br}(B\rightarrow \tau\nu))_{\rm obs}/({\rm Br}(B\rightarrow \tau\nu))_{\rm SM}<1.67$\,\cite{Belle-II:2025ruy,HFLAV:2024ctg}, respectively. We use \texttt{micrOMEGAs\,7.1.10}\,\cite{Belanger:2004yn,Belanger:2006is,Belanger:2008sj,Belanger:2010gh,Belanger:2013oya,Belanger:2020gnr,Belanger:2026asz} to calculate both the LEP and flavor physics observables. 

Additionally, we apply the limits from signal strength measurements of the SM Higgs boson implemented in \texttt{HiggsSignals\,2.6.2}\,\cite{Bechtle:2013xfa, Stal:2013hwa, Bechtle:2014ewa}, as well as limits from heavy Higgs searches at the colliders using the \texttt{HiggsBounds\,5.10.0}\,\cite{Bechtle:2008jh,Bechtle:2011sb,Bechtle:2012lvg,Bechtle:2013wla,Bechtle:2015pma} package. The recent search of heavy Higgs bosons decaying to $\tau$ leptons at ATLAS\,\cite{ATLAS:2020zms} excludes a large part of the high ${\rm tan}\beta$ region for $M_A\lesssim1$\,TeV. The parameter space must also satisfy the recent limit on the invisible branching fraction of the SM Higgs boson, Br($h\rightarrow$invisible)$<0.11$\,\cite{ATLAS-CONF-2020-052}. 
We refer to all the constraints related to the Higgs bosons together as the ``Higgs constraints'' hereafter for simplicity, including constraints from \texttt{HiggsSignals}, \texttt{HiggsBounds}, and the invisible decay of the SM-like Higgs boson. Note that the SM-like Higgs mass constraint is already imposed while generating the spectrum. 
\vspace*{0.3cm}

\textbf{Constraints from dark matter searches}

The present-day direct detection experiments put strong constraints on the DM-nucleon couplings. We compare the spin-independent (SI), and spin-dependent neutron (SDn) and spin-dependent proton (SDp) scattering cross sections calculated with \texttt{micrOMEGAs} with the corresponding upper limits from LZ\,\cite{LZ:2024zvo,LZ:2025igz}, PandaX-4T\,\cite{PandaX:2024qfu,PandaX:2025rrz}, XENONnT\,\cite{XENON:2024hup,XENON:2025vwd,XENON:2026gxb}, DarkSide\,\cite{DarkSide-20k:2024yfq}, NEWS-G\,\cite{NEWS-G:2024jms}, and PICO\,\cite{PICO:2019vsc}, including limits from dedicated searches for low-mass DM. Since we require the neutralino to account for the full observed dark matter abundance after dilution, we apply these limits directly.

The scattering cross-sections of light neutralino DM with electrons, mediated by heavy particles such as the $Z$ and $h$ bosons, are predicted to be extremely small within the pMSSM. They lie well below the current upper limits on the DM-electron scattering cross-section ($\bar{\sigma}_e$) reported by the LZ\,\cite{LZ:2025zpw}, XENONnT\,\cite{XENON:2024znc,XENON:2026gxb}, PandaX-4T\,\cite{PandaX:2025rrz}, and COSINE-100\,\cite{COSINE-100:2025inn} experiments, and remain several orders of magnitude below the projected sensitivities of upcoming experiments such as DARWIN\,\cite{DARWIN:2016hyl}, ARGO\,\cite{Seth:2026nch}, and XLZD\,\cite{XLZD:2024nsu}.
Indirect detection and CMB constraints can be ignored here since the corresponding rates are $p$-wave suppressed for the light bino-like dark matter in the pMSSM.

\vspace*{0.3cm}

\textbf{Constraints from LHC searches}

Direct production of electroweakinos, and their subsequent decay to SM particles and the LSP, is extensively searched at the LHC by both the ATLAS and CMS collaborations. The upper limits on cross-section from these searches are recasted and implemented in frameworks, such as  \texttt{SModelS}. We use \texttt{SModelS-3.2.1} to confront our parameter space points with the implementation of the electroweakino search results from ATLAS and CMS. The results are reported in terms of the $R$-value, defined as the ratio of the predicted signal cross-section to the corresponding observed experimental upper limit. In addition, \texttt{SModelS} provides information on the most sensitive analysis and the simplified model topologies contributing to the corresponding signal prediction for each parameter space point. A parameter space point is considered excluded at the 95\% confidence level if $R>1$.
\vspace*{0.3cm}

\textbf{Dark matter relic density}

In addition to the standard SLHA input, we provide the inflaton decay width, $\Gamma_{\phi}$, as an extra parameter for the relic density calculation. The relic density in this case is obtained through the built-in \texttt{micrOMEGAs} functions \texttt{getInflDecay} and \texttt{darkOmegaInfl}. Since these functions do not have closed-form inverses, it is not possible to determine $\Gamma_{\phi}$ directly for a desired relic density value.  

To address this issue, we implemented a custom module within \texttt{micrOMEGAs} that iteratively determines the inflaton decay width consistent with the observed relic density. The relic abundance of the Universe is measured to be $\Omega h^2 = 0.120 \pm 0.001$, and to account for theoretical uncertainties we allow an additional $20\%$ tolerance. This defines the acceptable relic density band as 
\begin{equation}
0.0983 \leq \Omega h^2 \leq 0.1525.
\label{eq:relic_range}
\end{equation}
Our module, named \texttt{FindGammaPhi}, computes the corresponding range of decay widths using the \textit{Regula Falsi} method. The program takes an SLHA file as input and 
determines the range of $\Gamma_\phi$ values for which the neutralino relic abundance lies within the interval specified in Eq.\,(\ref{eq:relic_range}). This file is subsequently read by another \texttt{micrOMEGAs} routine, which generates points linearly within the identified decay width range.

Consequently, for each point in our parameter scan, we can, in principle, identify a range of $\Gamma_\phi$ values for which the relic density constraint is satisfied. Exceptions arise when the algorithm fails to identify such an interval within the maximum number of 10 iterations or when the reheating temperature required to reproduce the observed relic density falls below $T_{\rm rh}=4$\,MeV. The latter condition effectively imposes a lower bound on the lightest neutralino mass. For sufficiently light neutralinos, freeze-out occurs at lower temperatures, and achieving the required dilution of their relic abundance necessitates reheating temperatures below the lower bound imposed by BBN. We investigate this lower bound on the lightest neutralino mass in the next section through a dedicated scan of the low-mass region of the parameter space.


\vspace*{0.3cm}

\subsection{Results}

\begin{figure}[hbt!]
    \centering
    \includegraphics[height=4.9cm]{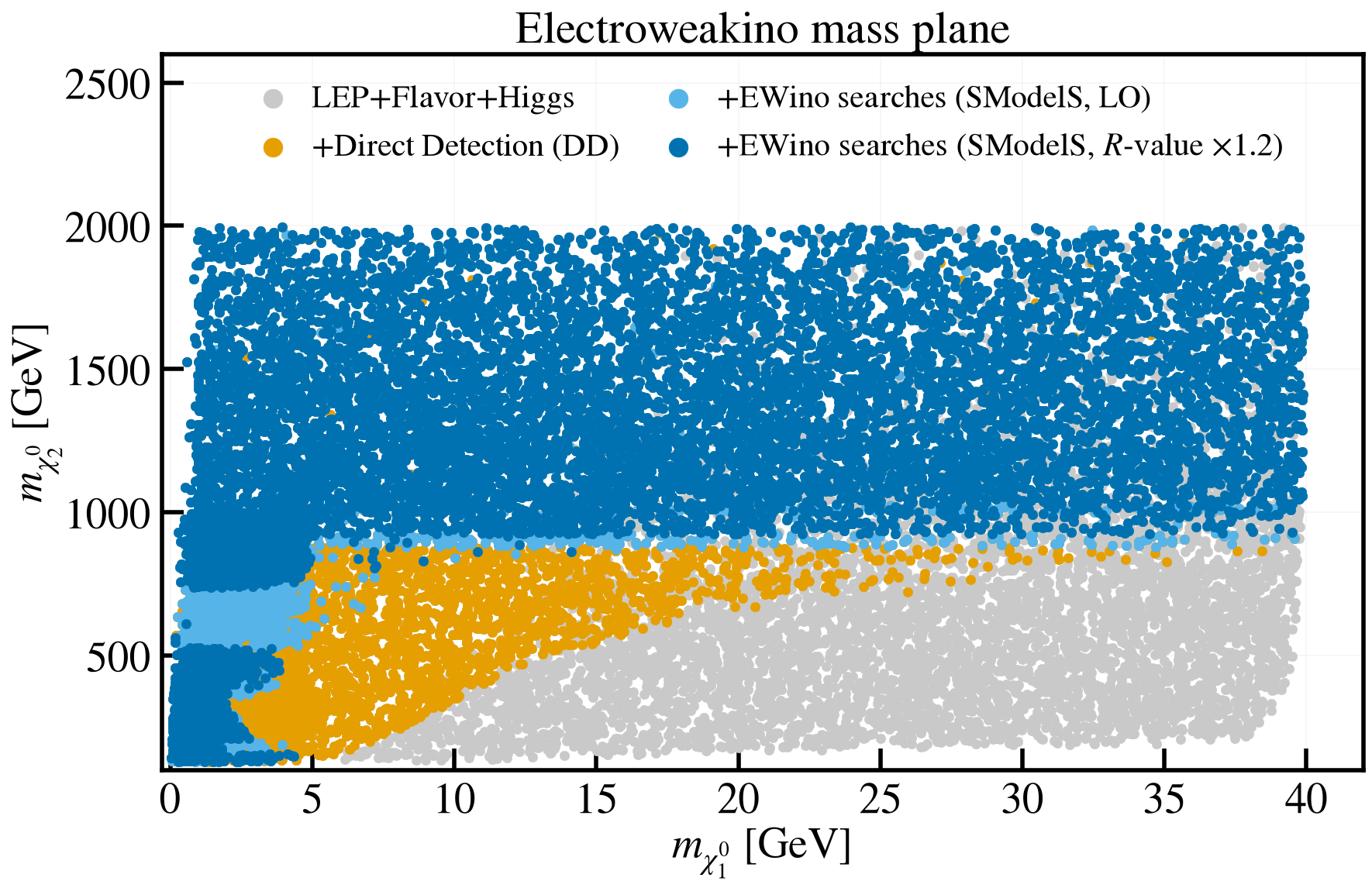}~
    \includegraphics[height=4.9cm]{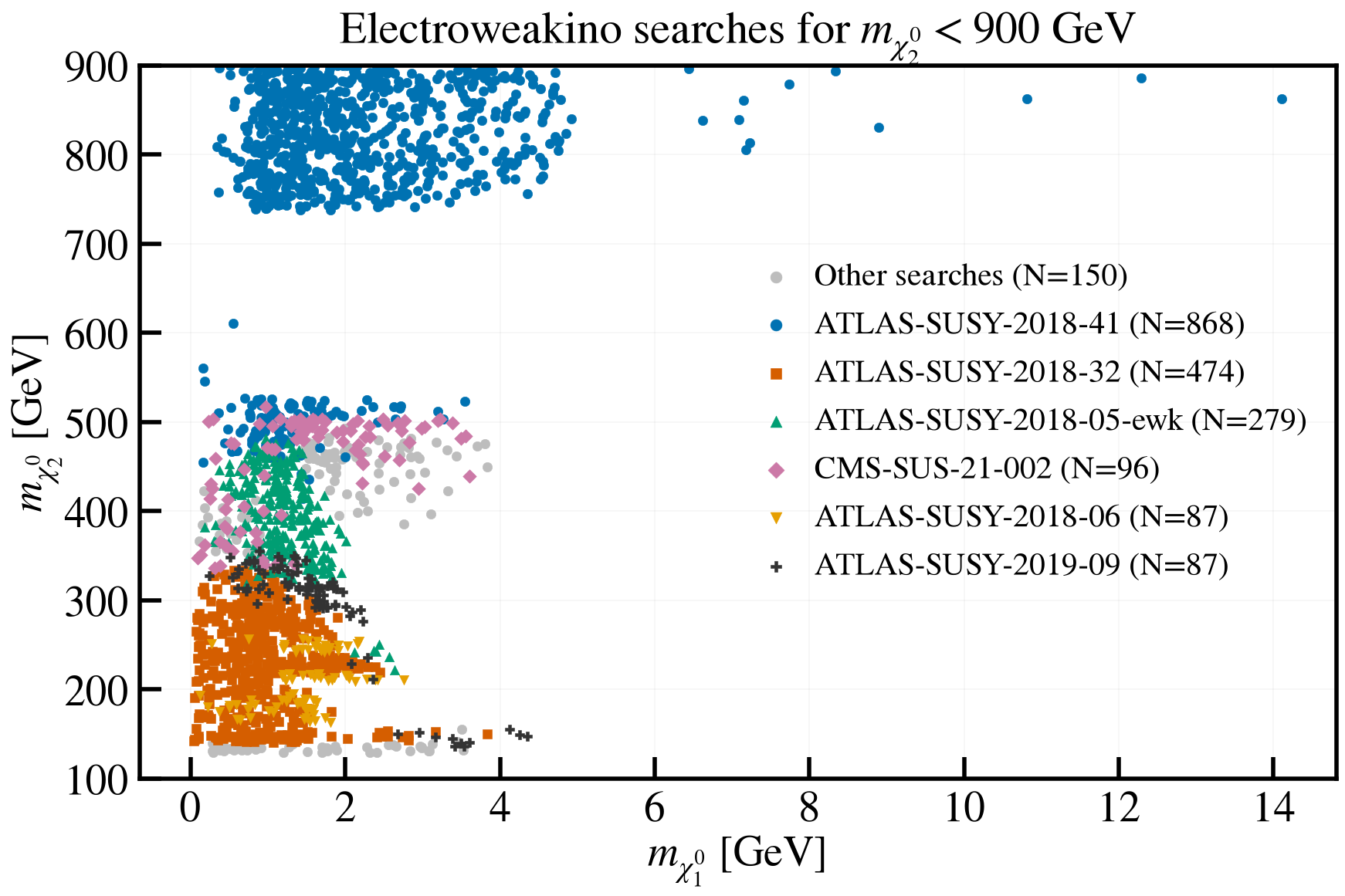}
    \caption{{\it Left:} Parameter space points in the electroweakino mass plane that survive the LEP, flavor, Higgs, direct detection, and direct electroweakino search constraints. For the electroweakino searches, we show \texttt{SModelS} results for three cases: using leading-order (LO) cross sections, scaling the LO cross sections by a factor of 1.2, and imposing mass degeneracy as described in the text. {\it Right:} Surviving points with $m_{\tilde{\chi}_2^0}<900$\,GeV, classified according to the most sensitive analyses identified by \texttt{SModelS}. The numbers in parentheses indicate the number of points for which the respective analysis is the most sensitive.}
    \label{fig:smodels}
\end{figure}

We now show the surviving regions of the light neutralino DM in different parameter planes after the present-day constraints are applied. Fig.\,\ref{fig:smodels} shows the parameter space in the electroweakino mass plane, $m_{\tilde{\chi}_1^0}-m_{\tilde{\chi}_2^0}$. In the {\it left panel} we observe the effect of each set of constraints on the parameter space. One important point to note is that applying the collider constraints from \texttt{SModelS} still leaves a narrow region below $m_{\tilde{\chi}_1^0}\approx 5$\,GeV for higgsino masses even below 850\,GeV. After scaling the cross-sections (and equivalently the $R$-value) by a $K$-factor of 1.2\,\footnote{
We estimate the average $K$-factor using the next-to-leading order (NLO) cross-sections computed with \texttt{Prospino\,2.1}\,\cite{Beenakker:1996ed,Beenakker:1999xh} and \texttt{Resummino}\,\cite{Fiaschi:2023tkq} for a representative subset of parameter space points, chosen to adequately sample the region of parameter space under consideration. Since the $K$-factor does not vary significantly across the representative subset and in order to reduce the computational cost, the resulting average $K$-factor is subsequently used to rescale the LO $R$-values for all points in our scan.} removes a small region around higgsino masses of 500-700\,GeV. Still we have allowed points in the low mass region, a band below $\sim500$\,GeV and then above 700\,GeV for $m_{\tilde{\chi}_1^0}\lesssim 5$\,GeV. 

The {\it right panel} of Fig.\,\ref{fig:smodels} shows the most relevant analyses for the allowed points in the region of parameter space with $m_{\tilde{\chi}_2^0}<900$\,GeV. We show the corresponding $R$-values for these points in Fig.\,\ref{fig:smodels_Rvalues} of Appendix\,\ref{app:non_degenerate}. We find that the dominant search, particularly in the higher higgsino mass region, is \texttt{ATLAS-SUSY-2018-41}\,\cite{ATLAS:2021yqv}, which targets the boosted hadronic decays of $W$, $Z$ and Higgs bosons originating from NLSP decays. This search typically becomes sensitive to higgsino masses above $\sim400$\,GeV and has an exclusion reach of up to 900\,GeV. However, this exclusion reach is reflected in the \texttt{SModelS} results only for LSP masses above 5\,GeV. This behaviour is somewhat unexpected, since, in the presence of a large mass hierarchy between the higgsinos and the LSP, small variations in the LSP mass are not expected to significantly affect the missing transverse momentum or the overall signal kinematics, and hence the sensitivity of the search.

We investigate this region more closely by examining the mass assumptions underlying the experimental interpretations. The simplified-model maps considered here assume exact degeneracy between the chargino and neutralino parent states, whereas our parameter points exhibit a finite splitting $\Delta m_i = |m_{\tilde{\chi}_1^\pm}-m_{\tilde{\chi}_i^0}|$, with $i=2,3$. To assess whether an equal-mass map can be applied to a given benchmark, \texttt{SModelS} first projects the two parent masses onto their mean, $\bar m_i=(m_{\tilde{\chi}_1^\pm}+m_{\tilde{\chi}_i^0})/2$. It then probes nearby points on the grid to estimate how rapidly the upper limit or signal-region efficiency varies around $(\bar m_i,m_{\tilde{\chi}_1^0})$. The distance of the benchmark from the equal-mass plane is directly proportional to the parent mass splittings, $\Delta m_i$, and sets the scale of these probes. A larger parent-mass splitting therefore requires information from a wider neighborhood of the projected point.

Two effects can limit the applicability of the map. First, a probe required to estimate the local variation can fall outside the available grid. Second, even when the variation can be evaluated, it can reach or exceed the default tolerance of 5\%. In either case, \texttt{SModelS} returns no map value for that topology at the specified masses. The first effect is particularly relevant for the light LSPs in our scan. A probe along an internal grid axis can shift both the common parent mass and the LSP mass. Consequently, even when the projected benchmark lies inside the grid, a sufficiently large $\Delta m_i$ can take a probe below the lowest LSP mass covered. This reduces the range of parent-mass splittings for which the experimental map can be used at low $m_{\tilde{\chi}_1^0}$. In our selected sub-GeV LSP sample, such grid-boundary failures account for most of the unsuccessful $WZ$ and $Wh$ map lookups. The actual experimental sensitivity to the corresponding split spectra, therefore, remains undetermined by the recast.

\begin{figure}[hbt!]
    \centering
    \includegraphics[width=0.87\linewidth]{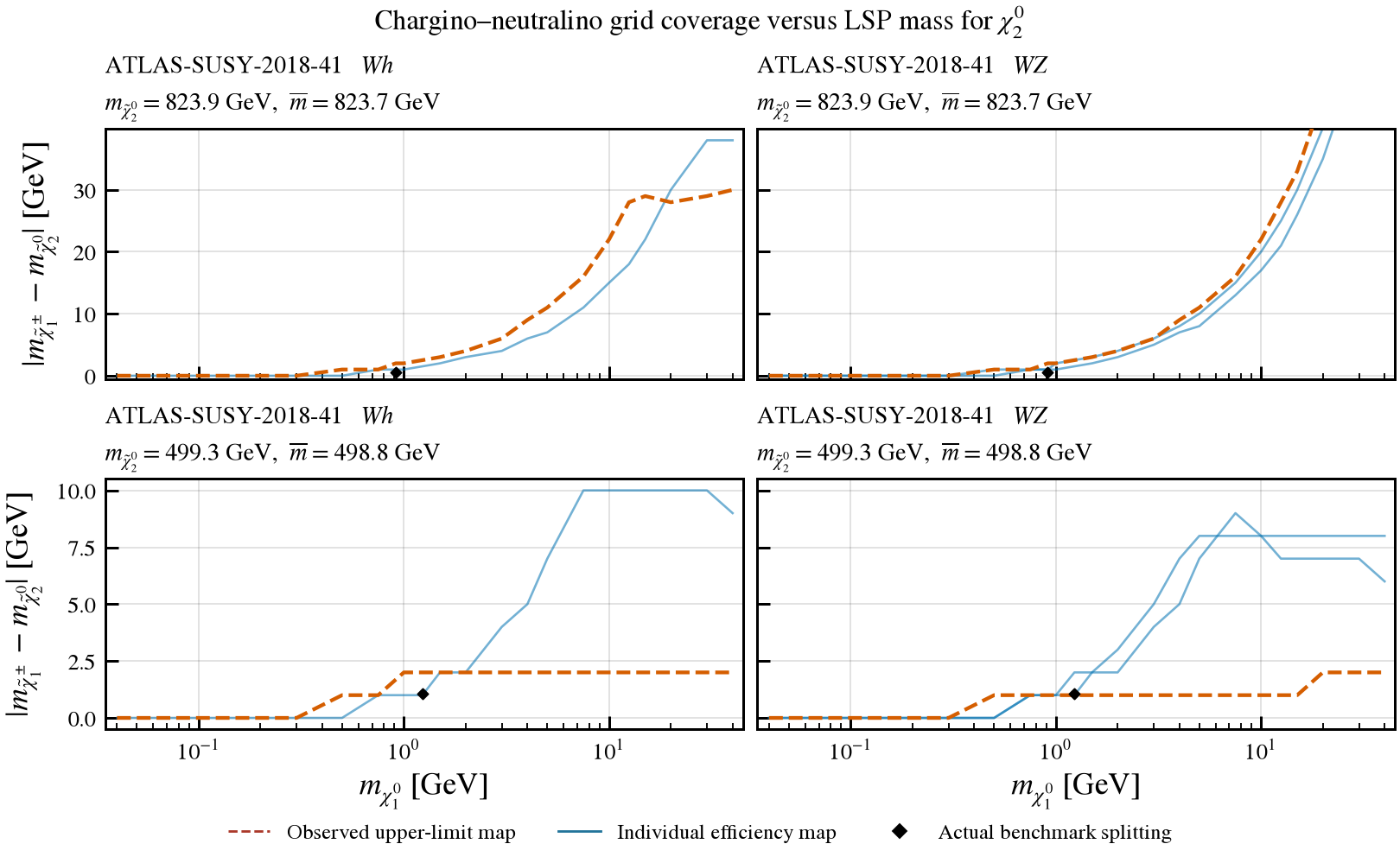}\\
    \includegraphics[width=0.87\linewidth]{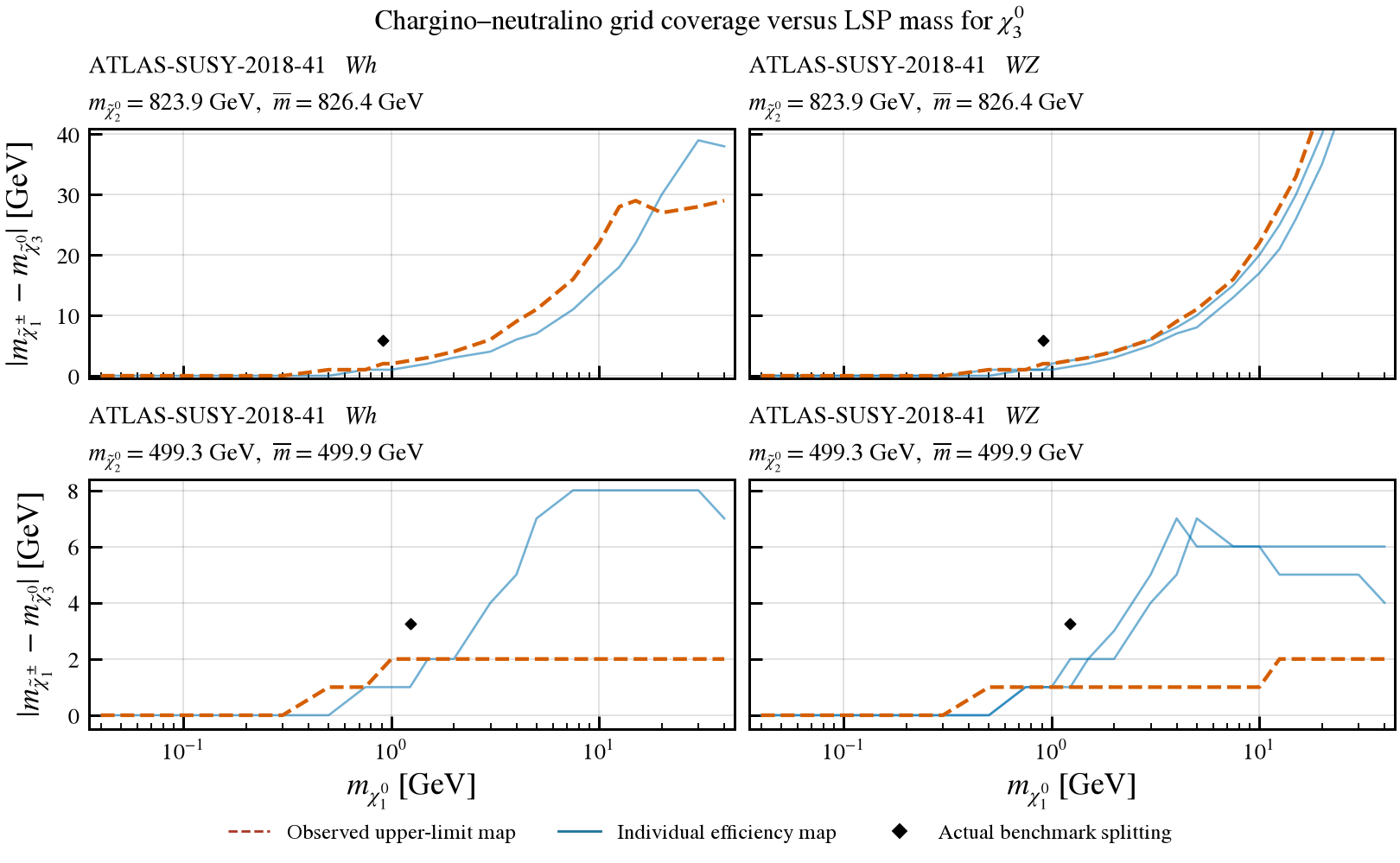}
    \caption{Illustration of the dependence of the \texttt{SModelS} recast of \texttt{ATLAS-SUSY-2018-41} on the LSP mass in terms of the maximum permissible mass splitting between the $\tilde{\chi}_1^\pm-\tilde{\chi}_2^0$ pair ({\it top panel}) and the $\tilde{\chi}_1^\pm-\tilde{\chi}_3^0$ pair ({\it bottom panel}) for the $Wh$ ({\it left}) and $WZ$ ({\it right}) topologies obtained from the observed upper-limit map ({\it dashed orange line}) and the efficiency maps ({\it solid blue lines}). Within each panel, the {\it upper plot} corresponds to the heavier higgsino benchmark with $m_{\tilde{\chi}_2^0}=823.9$\,GeV, while the {\it lower plot} corresponds to the lighter higgsino benchmark with $m_{\tilde{\chi}_2^0}=499.3$\,GeV. The {\it dots} indicate the locations of the respective benchmark points.}
    \label{fig:splitting_vs_lsp}
\end{figure}

We illustrate this effect using two benchmark points with $m_{\tilde{\chi}_2^0}=823.9$\,GeV and $m_{\tilde{\chi}_2^0}=499.3$\,GeV, respectively, considering \texttt{ATLAS-SUSY-2018-41}, which is the dominant analysis in this region of parameter space. We focus on the $Wh$ and $WZ$ topologies, as these involve the associated production of a chargino and a neutralino and are therefore sensitive to the mass splitting between them in the recasting procedure. For each value of the LSP mass, we fix the average mass of the chargino-neutralino pair and vary the mass splitting between them in steps of 1\,GeV. We then determine the maximum mass splitting for which \texttt{SModelS} returns a result for the corresponding analysis and topology. The corresponding results are shown in Fig.\,\ref{fig:splitting_vs_lsp}. We find that the maximum permissible mass splitting increases with increasing LSP mass, thereby explaining the observed dependence of the recast exclusion limits on the LSP mass. The {\it dots} indicate the locations of the respective benchmark points. The {\it top panel} shows the results for the $\tilde{\chi}_1^\pm-\tilde{\chi}_2^0$ pair, while the {\it bottom panel} shows those for the $\tilde{\chi}_1^\pm-\tilde{\chi}_3^0$ pair. For both benchmark points, the mass splitting between $\tilde{\chi}_1^\pm$ and $\tilde{\chi}_2^0$ lies within the region of applicability of the \texttt{SModelS} results, whereas that between $\tilde{\chi}_1^\pm$ and $\tilde{\chi}_3^0$ lies outside this region. Consequently, the contributions from the latter production channel are not accounted for in the recast for the corresponding topologies, resulting in weaker exclusion limits.

\enlargethispage{2\baselineskip}

\begin{figure}
    \centering
    \includegraphics[width=0.55\linewidth]{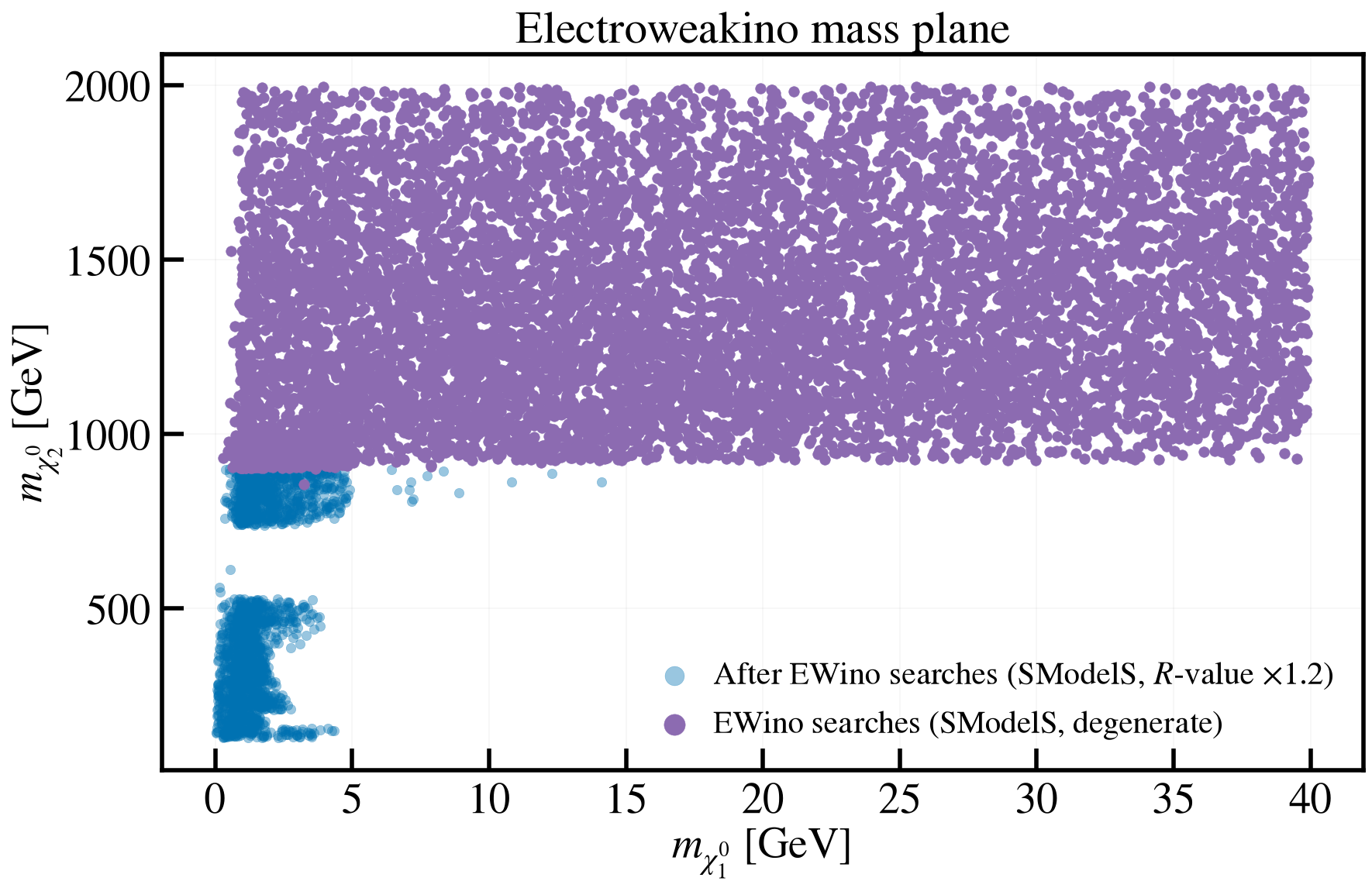}
    \caption{Surviving parameter space in the $m_{\tilde{\chi}_1^0}-m_{\tilde{\chi}_2^0}$ mass plane after imposing the electroweakino search constraints using \texttt{SModelS}, without ({\it blue}) and with ({\it purple}) the mass degeneracy assumption, $m_{\tilde{\chi}_1^\pm}=m_{\tilde{\chi}_2^0}=m_{\tilde{\chi}_3^0}$, as described and motivated in the text.}
    \label{fig:aftersmod_deg}
\end{figure}

In principle, given the relatively small mass splittings among the higgsino-like states, we do not expect significant differences in the signal efficiencies associated with the $pp\to\tilde{\chi}_1^\pm\tilde{\chi}_2^0$ and $pp\to\tilde{\chi}_1^\pm\tilde{\chi}_3^0$ production channels for a given topology. To circumvent the limitations of the recasting procedure arising from the finite mass splittings between the NLSP chargino and neutralinos, we therefore set the masses of the three NLSP states to their common average mass, $(m_{\tilde{\chi}_1^\pm}+m_{\tilde{\chi}_2^0}+m_{\tilde{\chi}_3^0})/3$, immediately before running \texttt{SModelS}\,
\footnote{We do not employ \texttt{CheckMATE}~\cite{Drees:2013wra,Dercks:2016npn,Lara:2025cpm} in this study, as several of the most constraining searches in our \texttt{SModelS} analysis, including \texttt{ATLAS-SUSY-2018-41}\,\cite{ATLAS:2021yqv}, \texttt{ATLAS-SUSY-2018-05}\,\cite{ATLAS:2022zwa} and \texttt{ATLAS-SUSY-2018-06}\,\cite{ATLAS:2019wgx}, are currently unavailable in its public implementation. The recasting approach of \texttt{CheckMATE} is based on simulating the signal processes and then comparing the signal yield directly, which would allow us to account for the physical electroweakino mass splittings without invoking any mass-degeneracy approximation. An independent assessment of the light higgsino-bino region would be worthwhile with \texttt{CheckMATE} once these searches are implemented.}. This ensures that the mass degeneracy assumption adopted in the experimental analyses is satisfied, thereby avoiding the loss of sensitivity arising from the finite mass splittings. For the parameter space points in our scan, the maximum mass splitting between the chargino and either of the two neutralinos remains below 30\,GeV for $m_{\tilde{\chi}_2^0}<900$\,GeV, and below 10\,GeV for $m_{\tilde{\chi}_2^0}<500$\,GeV. For the heavier higgsino benchmark, the maximum permissible mass splitting in the \texttt{SModelS} recast of \texttt{ATLAS-SUSY-2018-41} reaches $\sim30$\,GeV or more at higher LSP masses. These observations motivate the use of the mass degeneracy approximation for the higgsino-like states in our parameter space. Upon adopting this approximation, we find that all points with $m_{\tilde{\chi}_2^0}<900$\,GeV are excluded, as shown in Fig.\,\ref{fig:aftersmod_deg}. We further investigate the validity of the degenerate mass assumption with a dedicated \texttt{XGBoost}-based collider analysis in Section\,\ref{sec:collider}.
In the following, we present the results obtained under the mass degeneracy assumption, while the corresponding results from the standard \texttt{SModelS} recast are provided in Appendix\,\ref{app:non_degenerate}. The limited applicability of the \texttt{SModelS} recast to non-degenerate spectra at very low LSP masses may arise either from limited availability of experimental results and the input grids used in the recasting procedure or from insufficient coverage of this region by the available experimental simplified model results. In either case, this region of parameter space warrants further dedicated investigation from both the experimental and recasting perspectives. 

\begin{figure}[hbt!]
    \centering
    \includegraphics[width=0.5\linewidth]{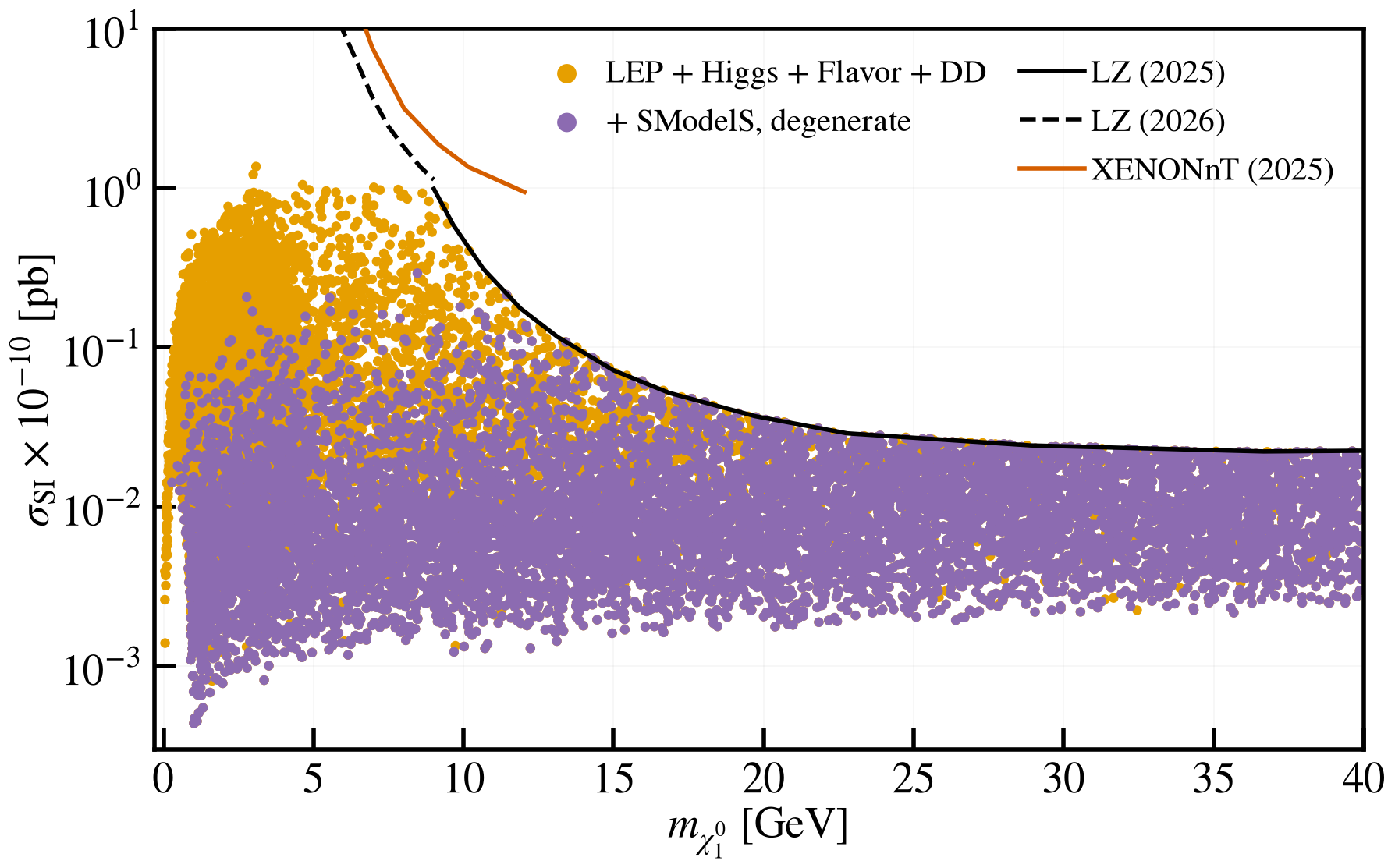}~
    \includegraphics[width=0.5\linewidth]{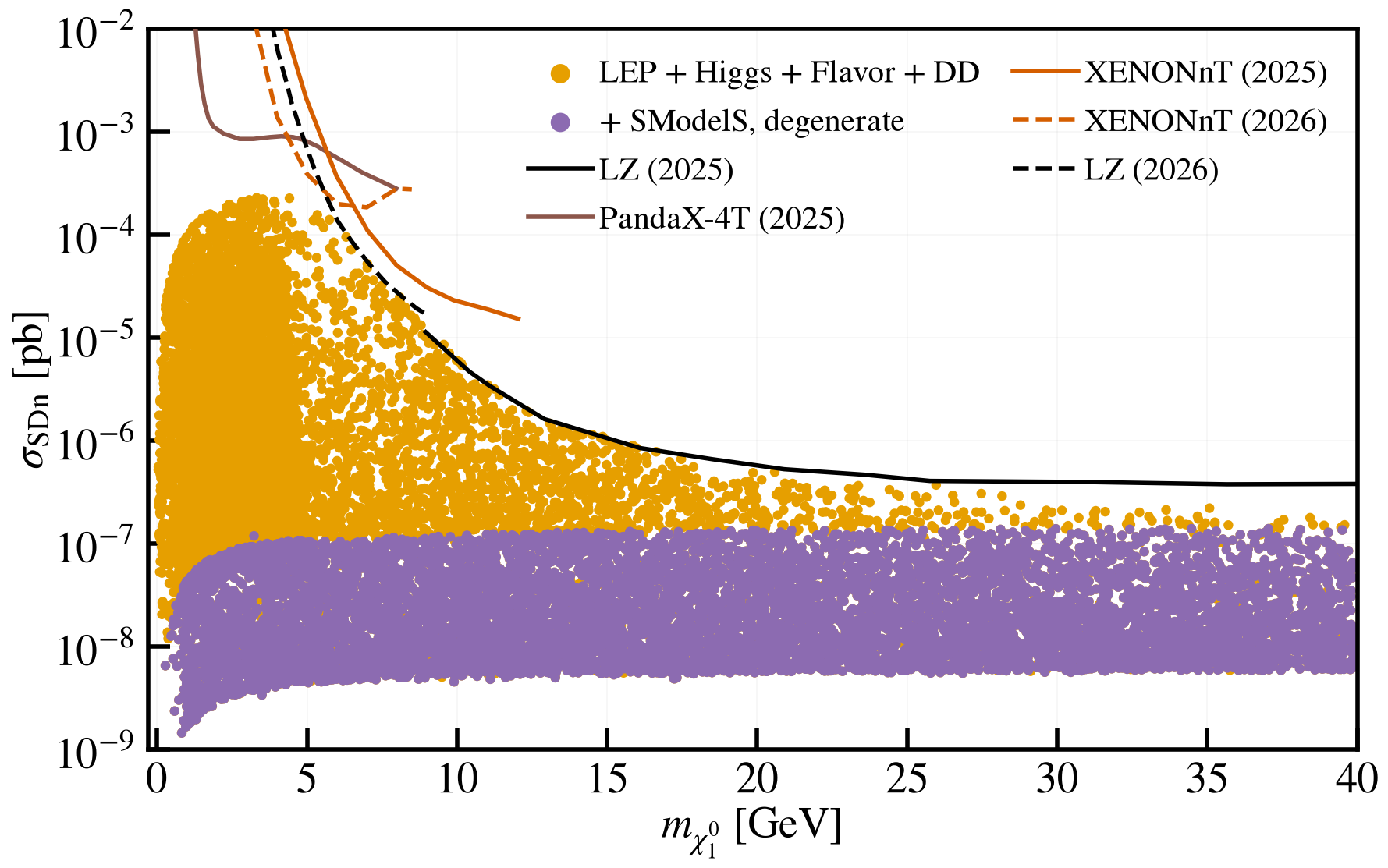}\\
    \includegraphics[width=0.5\linewidth]{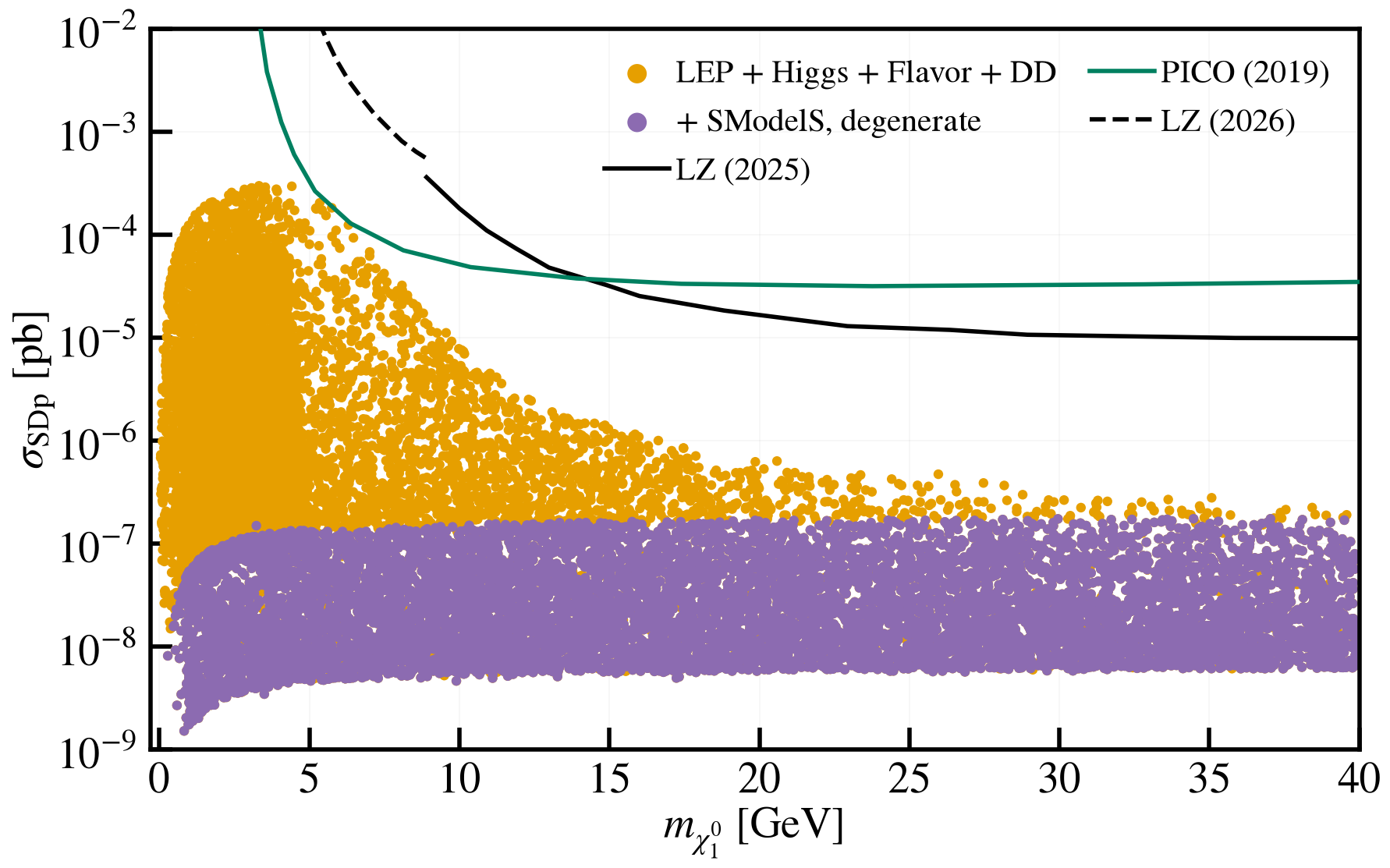}
    \caption{The spin-independent ({\it top left}), spin-dependent neutron ({\it top right}), and spin-dependent proton ({\it bottom}) direct detection cross sections for the surviving parameter points before ({\it mustard}) and after ({\it purple}) applying \texttt{SModelS} are shown together with the corresponding upper limits from LZ, PandaX-4T, XENONnT, and DarkSide.}
    \label{fig:DD_current}
\end{figure}

\begin{figure}[hbt!]
    \centering
    \includegraphics[height=4.5cm]{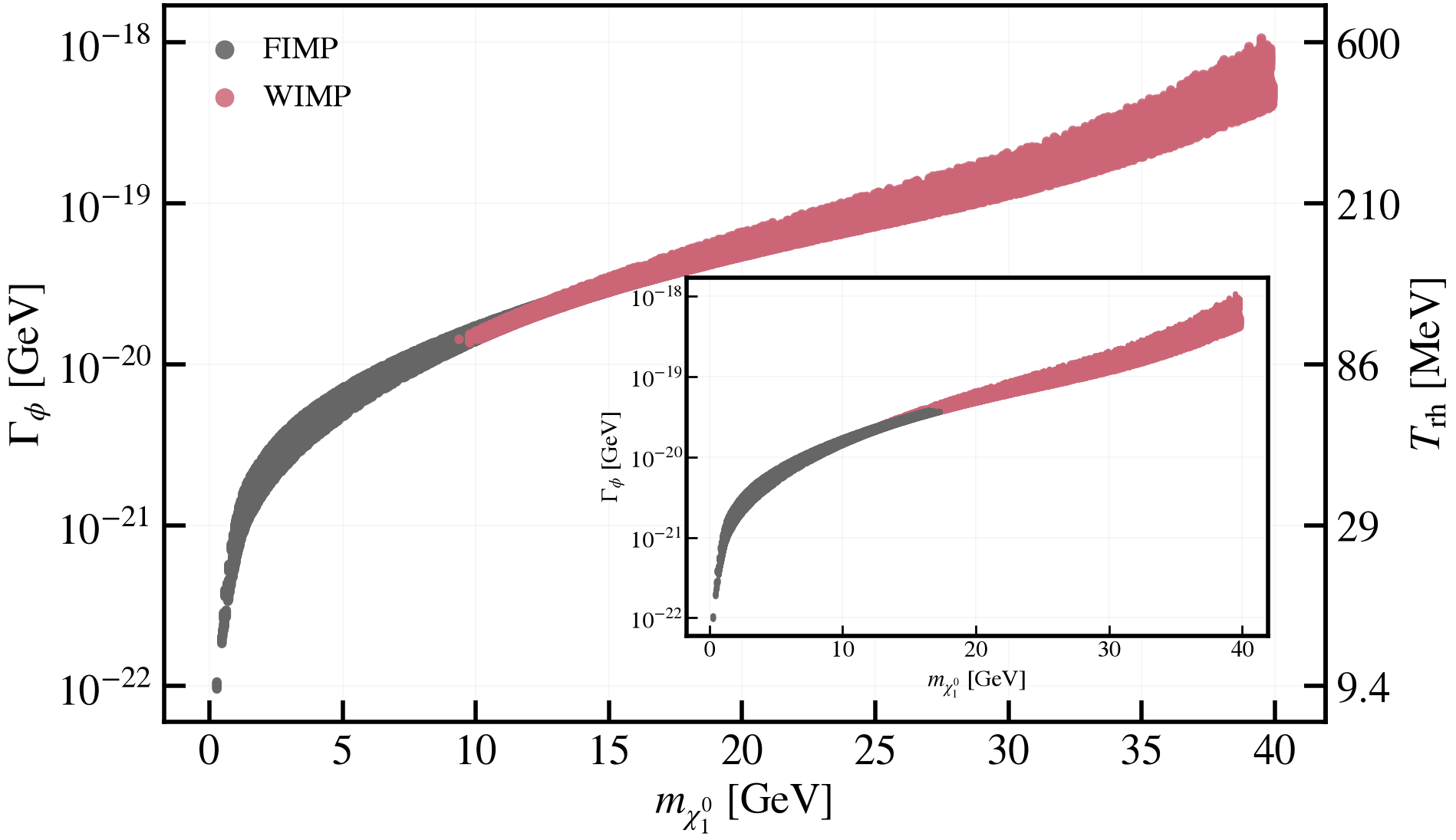}~
    \includegraphics[height=4.5cm]{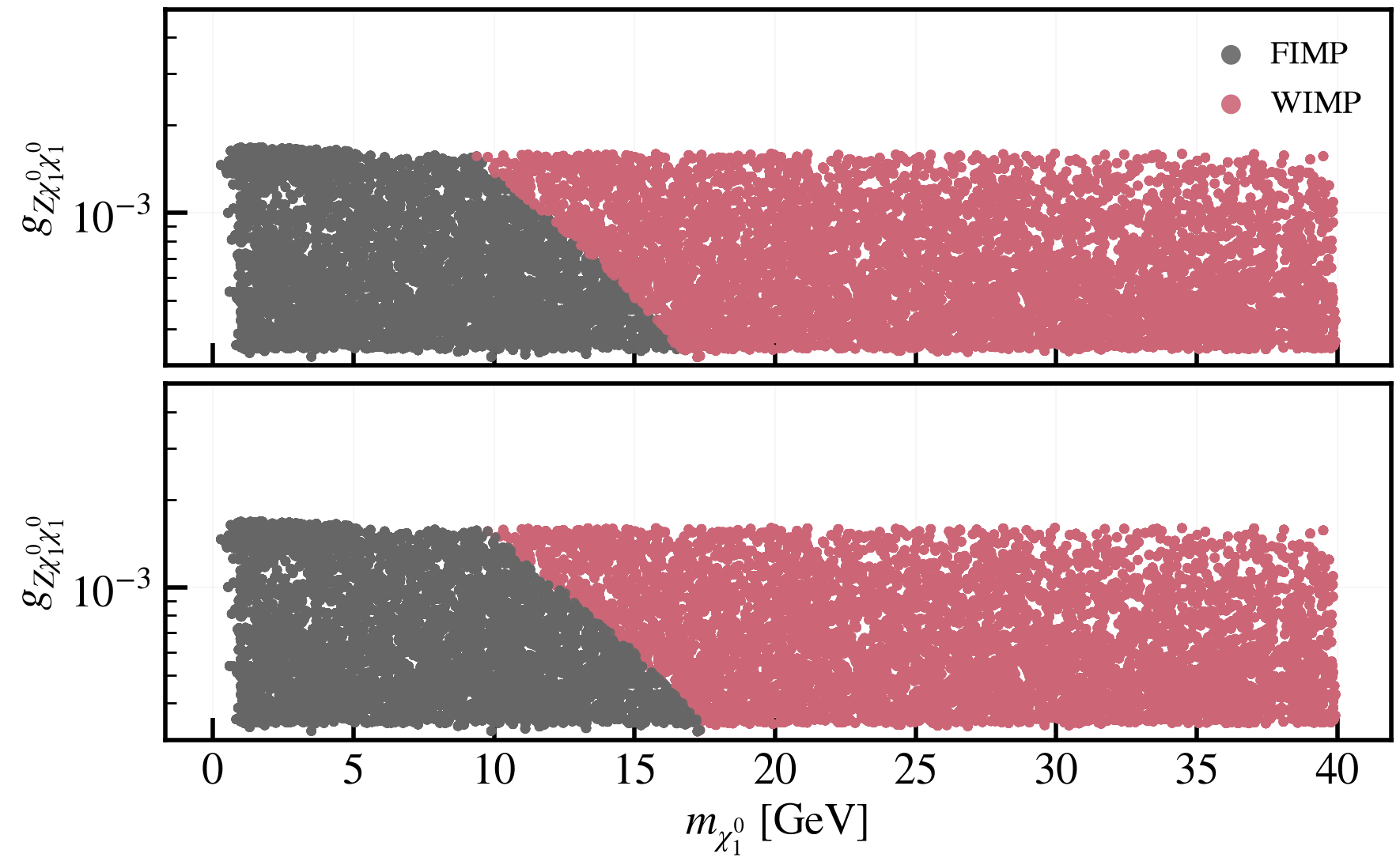}
    \caption{{\it Left:} For each surviving parameter point, the range of $\Gamma_\phi$ and the corresponding $T_{\rm rh}$ that yields the dilution required to satisfy the relic density constraint is shown. {\it Right:} The same points are shown in the $m_{\tilde{\chi}_1^0}$–$g_{Z\tilde{\chi}_1^0\tilde{\chi}_1^0}$ plane. In both panels, the colors distinguish between points for which the relic abundance is achieved through a WIMP-like or a FIMP-like mechanism, as identified by the \texttt{isWIMP} flag in \texttt{micrOMEGAs}. The {\it inset} in the {\it left panel} and the two panels in the {\it right panel} illustrate the effect of reversing the plotting order of the WIMP and FIMP points to improve the visibility of the two populations in regions where they overlap.}
    \label{fig:relic}
\end{figure}

In Fig.\,\ref{fig:DD_current}, we show the direct detection cross-sections of the surviving parameter space points along with the current experimental upper limits. While the SI cross-sections of several of our points lie close to the present experimental sensitivity, the current SDn limit remains a factor of 3-4 above the maximum SDn cross-section attained in our scan. The corresponding SDp limit is even less constraining, lying almost two orders of magnitude above the maximum predicted SDp cross-section.

We employ the dedicated module \texttt{FindGammaPhi} in \texttt{micrOMEGAs} for each surviving parameter space point
as discussed in Section\,\ref{ssec:present_constaints}.
The results are presented in the {\it left panel} of Fig.\,\ref{fig:relic} and constitute one of the main findings of this work. We find that, for a given $\tilde{\chi}_1^0$ mass, the requirement of reproducing the observed relic abundance restricts $\Gamma_\phi$, and consequently the reheating temperature $T_{\rm rh}$, to a well-defined range of values.

The {\it right panel} of Fig.\,\ref{fig:relic} illustrates the interplay between the LSP mass and the neutralino coupling to the $Z$ boson, $g_{Z\tilde{\chi}_1^0\tilde{\chi}_1^0}$, in determining whether the observed relic abundance is achieved through a WIMP-like or a FIMP-like mechanism. We find that the FIMP-like mechanism predominantly accounts for the relic abundance at lower LSP masses, whereas the WIMP-like mechanism becomes dominant at higher LSP masses. The LSP mass at which the transition from a FIMP-like to a WIMP-like regime occurs exhibits a clear dependence on $g_{Z\tilde{\chi}_1^0\tilde{\chi}_1^0}$. For smaller couplings of $\sim3\times10^{-4}$, the transition occurs around an LSP mass of 17\,GeV, whereas for larger couplings of $\sim2\times10^{-3}$, the onset of the WIMP-like regime is already observed at LSP masses of around 10\,GeV.

Here, the FIMP-like mechanism does not correspond to the conventional freeze-in scenario, which requires feeble couplings. Instead, the distinction between the FIMP-like and WIMP-like regimes is based on the dependence of the relic abundance on the thermally averaged annihilation cross-section, $\langle\sigma v\rangle$. While an increase in $\langle\sigma v\rangle$ leads to a decrease in the relic abundance in the WIMP-like regime, the opposite behaviour is observed in the FIMP-like regime. For neutralino DM in the pMSSM, the latter behaviour can arise from an early departure from chemical equilibrium, before annihilations become sufficiently efficient to significantly deplete the comoving neutralino abundance.

\begin{figure}[hbt!]
    \centering
    \includegraphics[width=\linewidth]{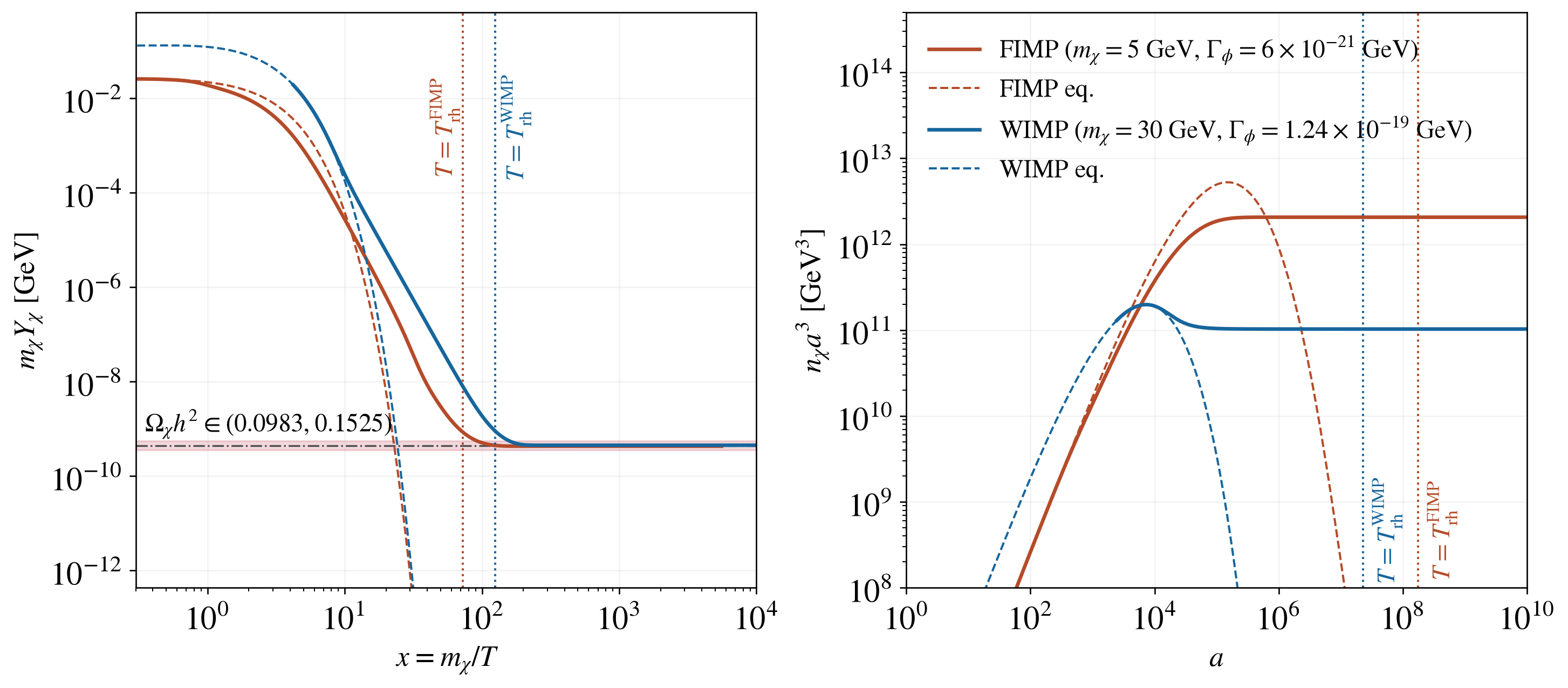}
    \caption{Evolution of the neutralino yield $Y_\chi m_\chi = m_\chi n_\chi/s$ as a function of $x=m_\chi/T$ ({\it left}) and evolution of the comoving number density $n_\chi a^3$ with the scale factor, $a$ ({\it right}) for a FIMP-like benchmark having $m_{\tilde{\chi}_1^0}=5$\,GeV and $\Gamma_\phi=6\times10^{-21}$\,GeV and a WIMP-like benchmark with $m_{\tilde{\chi}_1^0}=30$\,GeV and $\Gamma_\phi=1.24\times10^{-19}$\,GeV.}
    \label{fig:FIMP-WIMP}
\end{figure}

To illustrate this distinction, we extract the evolution of $Y_\chi(a)$, $Y_{\chi,\rm eq}(a)$, $n_\chi(a)$ and $n_{\chi,\rm eq}(a)$ from \texttt{micrOMEGAs} for two representative benchmarks corresponding to a FIMP-like neutralino of mass 5\,GeV and a WIMP-like neutralino of mass 30\,GeV, as shown in Fig.\,\ref{fig:FIMP-WIMP}. In the {\it right panel}, the equilibrium comoving number density,
$n_{\chi,\rm eq}a^3$, initially increases, reaches a maximum and
subsequently decreases. While the rising branch favours net production
of neutralinos, the falling branch favours their depletion through
annihilations. For the FIMP-like benchmark, the neutralino departs from equilibrium sufficiently early that its final abundance is predominantly governed by production, with subsequent annihilations playing a subdominant role. In contrast, for the WIMP-like benchmark, annihilations remain efficient for a longer period, leading to a depletion of the comoving neutralino abundance.

The effect of entropy injection from scalar decays is also evident in Fig.\,\ref{fig:FIMP-WIMP}. Once the number-changing processes become inefficient, the comoving neutralino number density, $n_\chi a^3$, shown in the {\it right panel}, remains constant. However, the neutralino yield, $Y_\chi=n_\chi/s$, shown in the {\it left panel}, continues to decrease due to the increase in the comoving entropy density of the thermal bath. This dilution persists until reheating is complete, allowing both benchmarks to reproduce the observed DM relic abundance.

In the transition region around neutralino masses 10-17\,GeV, we also identify parameter space points for which varying $\Gamma_\phi$ alone, while keeping all pMSSM parameters fixed, induces a transition between the WIMP-like and FIMP-like regimes. This behaviour arises due to the fact that the extent to which the neutralino abundance follows the equilibrium abundance depends on the efficiency of its interactions with the SM bath relative to the expansion rate of the Universe. During scalar domination, a smaller $\Gamma_\phi$ corresponds to a larger expansion rate at a given temperature, leading to an earlier departure from equilibrium and favouring FIMP-like behaviour.


\clearpage

\paragraph{Lower bound on the lightest neutralino mass\\}
\noindent
An interesting extension is to investigate whether the relic abundance requirement, together with the BBN constraint on the reheating temperature, imposes a lower bound on the neutralino mass. To investigate the lower mass bound on the LSP, we perform a dedicated scan in the vicinity of the massless neutralino limit. All parameters are varied within the ranges specified in Eq.\,(\ref{eq:scan}), except for $M_1$, which is determined according to
\begin{equation}
    M_1 = M_1^{(0)} + \delta.
\end{equation}
Following Ref.\,\cite[Eq.\,(18)]{Dreiner:2009ic}, we have
\begin{equation}
    M_1^{(0)} = \frac{M_2M_Z^2\sin2\beta\sin^2\theta_W}
    {\mu M_2-M_Z^2\sin2\beta\cos^2\theta_W},
\end{equation}
where $\theta_W$ is the Weinberg angle and $M_1^{(0)}$ is the value of the bino mass parameter corresponding to a massless neutralino at tree level. The deviation from this limit is parametrised by $\delta$, whose absolute value is scanned logarithmically in the range 0.01--1\,GeV, subject to the requirement that $M_1>0$\,\footnote{Note that the default electron and muon masses in the MSSM model files in \texttt{micrOMEGAs} are set to zero, which doesn't affect the results for neutralino masses greater than 1\,GeV. However, for this low mass scan, we set the electron and muon masses to their measured mass values.}.

\begin{figure}[hbt!]
    \centering
    \includegraphics[width=0.7\linewidth]{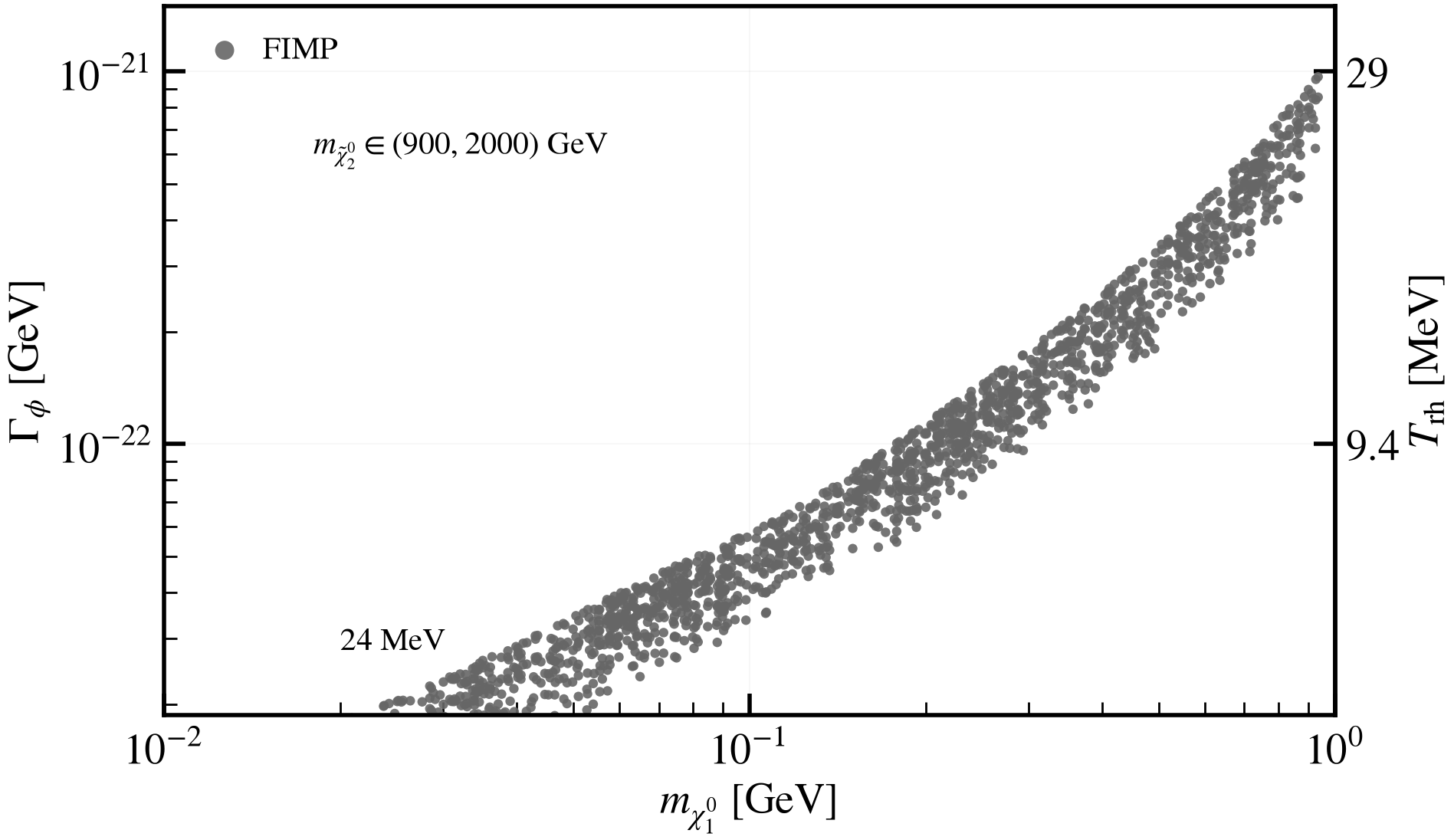}
    \caption{Result from a dedicated low LSP mass scan from $0.01-1$\,GeV and $m_{\tilde{\chi}_2^0}\in(900,2000)$\,GeV, showing only the points for which $T_{\rm rh}>4$\,MeV ($\Gamma_\phi>1.87\times10^{-23}$\,GeV). This sets a lower mass limit on $\tilde{\chi}_1^0$.}
    \label{fig:low_mass_relic}
\end{figure}

In Fig.\,\ref{fig:low_mass_relic}, we present the results of this dedicated scan after imposing the relevant constraints, together with the corresponding ranges of $\Gamma_\phi$ required to reproduce the observed relic abundance for different values of $m_{\tilde{\chi}_1^0}$. 
From these results, we infer a lower bound on the LSP mass of $m_{\tilde{\chi}_1^0}>24$\,MeV for $m_{\tilde{\chi}_2^0}\in(900,2000)$\,GeV from the requirement of reproducing the observed relic abundance while satisfying the BBN constraint on the reheating temperature. 

To further verify the lower mass boundary obtained from our scan, we select a representative parameter point with a higgsino mass of approximately 2\,TeV and fix $\Gamma_\phi$ to the value corresponding to $T_{\rm rh}=4$\,MeV, around $1.87\times10^{-23}$\,GeV. Keeping the remaining pMSSM parameters fixed, we vary $M_1$ in the vicinity of the massless neutralino limit and compute the corresponding relic abundance. Interpolating the resulting $\Omega_\chi h^2$ as a function of the physical neutralino mass, we find that the allowed relic abundance interval, $\Omega_\chi h^2=(0.0983,0.1525)$, is reached around $m_{\tilde{\chi}_1^0}\simeq 22-27$\,MeV, in good agreement with the lower mass boundary inferred from the scan. Note that the lower bound on the neutralino mass depends on the choice of the supersymmetric spectrum. In particular, heavier higgsinos or lighter sleptons could modify this bound. A detailed investigation of this dependence is left for future work.

In Ref.\,\cite{Barbieri:2026yik}, the authors derive a stronger bound on the reheating temperature of $T_{\rm rh}>5.13$\,MeV 
from a combined analysis of BBN, CMB, and galaxy-survey constraints, considering only the electromagnetic decay products of the scalar field.
However, they define the reheating temperature through $\Gamma_\phi = 3H(T_{\rm rh})$, which leads to a slightly different relation between $T_{\rm rh}$ and $\Gamma_\phi$ compared to the definition adopted in our study, $\rho_\phi(T_{\rm rh})=\rho_{\rm SM}(T_{\rm rh})$. In their prescription, the lower bound of $T_{\rm rh}=5.13$\,MeV corresponds to $\Gamma_\phi=3.53\times10^{-23}$\,GeV. We use this $\Gamma_\phi$ value to determine the lower bound on the neutralino mass.
The lowest bound on the LSP mass then shifts to around 54-64\,MeV for $m_{\tilde{\chi}_2^0}\in(900,2000)$\,GeV.



\section{Collider analysis}
\label{sec:collider}

In Section\,\ref{sec:current}, we adopted the mass degeneracy approximation for the NLSPs to circumvent the limited applicability of the \texttt{SModelS} recast to spectra with finite mass splittings, particularly in the low LSP mass region. We now investigate the validity of this approximation through a dedicated collider analysis, assessing the extent to which finite mass splittings among the NLSPs affect the signal discrimination and, consequently, the sensitivity of electroweakino searches.

To this end, we perform two complementary analyses of the associated electroweakino production processes, $pp\to\tilde{\chi}_1^\pm\tilde{\chi}_2^0$ and $pp\to\tilde{\chi}_1^\pm\tilde{\chi}_3^0$, targeting the fully leptonic and semileptonic decay modes of the $WZ$ final state, where the $W$ and $Z$ bosons originate from the decays of the chargino and neutralino into the LSP, respectively. In the fully leptonic channel, we focus on the resolved $3\ell+\slashed{E}_T$ final state. For the semileptonic channel, we restrict ourselves to the boosted regime, in which the hadronically decaying $Z$ boson is reconstructed as a single large-radius jet, while the $W$ boson decays leptonically. This leads to the $Z_J+1\ell+\slashed{E}_T$ final state, where $Z_J$ denotes the boosted hadronic $Z$ jet.

Although the fully hadronic searches provide some of the strongest constraints on heavy electroweakinos, a reliable study of these analyses requires a detailed simulation of the hadronic backgrounds, including multijet and $t\bar{t}$ processes. Such an analysis would benefit from data-driven background estimation techniques and is beyond the scope of the present work. We therefore consider two complementary final states with different kinematic and reconstruction requirements to assess the sensitivity of the signal efficiencies to finite electroweakino mass splittings.

For each analysis, we train an \texttt{XGBoost} classifier using a set of kinematic observables chosen to discriminate the higgsino--bino signal from the relevant SM backgrounds. The signal samples used for training are generated under the mass degeneracy assumption, $m_{\tilde{\chi}_1^\pm}=m_{\tilde{\chi}_2^0}=m_{\tilde{\chi}_3^0}$. 
We subsequently evaluate the performance of the trained classifier using independent signal samples with different chargino–neutralino mass splittings, without retraining the classifier.
By comparing the results with those obtained in the degenerate scenario, we assess the robustness of the mass degeneracy approximation in interpreting experimental searches for realistic electroweakino spectra. For this study, we choose the benchmark point shown in Table\,\ref{tab:benchmarks_SH} that satisfies all current constraints and investigate the collider sensitivity by varying the chargino–neutralino mass splitting and the LSP mass around this benchmark.

\begin{table}[hbt!]
    \resizebox{0.97\textwidth}{!}{
    \centering
    \begin{tabular}{c|c|c}
    \hline
    \multicolumn{2}{c|}{Benchmark (mass parameters in GeV)} & $M_{h} [\Delta_{M_h}^{FH}]~$[GeV] \\\hline
    \multirow{2}{*}{BP}
                & $M_t=173.0$, $M_1=1.06$, $M_2=2413.18$, $\mu=331.26$, tan$\beta=34.48$, $M_A=2019.46$, & \multirow{2}{*}{ 125.05~[$\pm$0.69]} \\
        & $M_{\tilde{Q}_{3L}}=8195.51$, $M_{\tilde{t}_{R}}=5877.68$, $M_{\tilde{b}_{R}}=5133.16$, $A_t=4212.67$, $M_3=3848.69$ & \\\hline
    \end{tabular}}
    \caption{Parameters corresponding to a benchmark point in the light higgsino region satisfying all the present constraints.}
    \label{tab:benchmarks_SH}
\end{table}

\subsection{3 lepton + $\slashed{E}_T$ final state}
\label{ssec:leptonic_analysis}

For lighter electroweakinos, the leptonic decay modes of the $W$ and $Z$ bosons offer better sensitivity owing to the cleaner signal environment. We therefore perform an \texttt{XGBoost}-based analysis\,\cite{chen2016xgboost} of the $3\ell+\slashed{E}_T$ final state at $\sqrt{s}=14$\,TeV. The relevant SM backgrounds, along with their cross-sections and simulation details, are summarised in Table\,\ref{tab:backgrounds}. We begin by training the signal process $pp\to\tilde\chi_1^{\pm} \tilde\chi_2^{0}$ with $m_{\tilde{\chi}_1^\pm} = m_{\tilde{\chi}_2^0} = (m_{\tilde{\chi}_1^\pm}+m_{\tilde{\chi}_2^0}+m_{\tilde{\chi}_3^0})/3 = 332.8$\,GeV and $m_{\tilde{\chi}_1^0}=1$\,GeV against the SM backgrounds.


\begin{table*}[hbt!]
\centering
\resizebox{\textwidth}{!}{
\begin{tabular}{lccc}
\hline\hline
Background &
Cross section [pb] &
Generated using &
Total generated \\
\hline


$WZ$, leptonic, $2j$ matched &
$1.02\times1.2$ &
MadGraph 3.7.2 &
$1\times10^{6}$ \\

$ZZ$, leptonic, $2j$ matched &
$0.1\times1.2$ &
MadGraph 3.7.2 &
$1\times10^{6}$ \\

$t\bar t$, leptonic &
$51\times1.74$ &
MadGraph 3.7.2 &
$1\times10^8$ \\

$VVV$, inclusive &
$0.23\times1.2$ &
MadGraph 3.7.2 &
$1\times10^{6}$ \\

$Wh$, inclusive &
$1.522$~\cite{higgsxs} &
Pythia 8.312 &
$5\times10^{5}$ \\

$Zh$, inclusive &
$0.9690$~\cite{higgsxs} &
Pythia 8.312 &
$5\times10^{5}$ \\

ggF $h\to ZZ$, leptonic &
$0.013$ &
Pythia 8.312 &
$5\times10^{5}$ \\

VBF $h\to ZZ$, leptonic &
$0.0018$ &
Pythia 8.312 &
$5\times10^{5}$ \\

$t\bar t h$, inclusive &
$0.6113$~\cite{higgsxs} &
Pythia8.312 &
$5\times10^{5}$ \\

$t\bar t W$, leptonic &
$0.012\times1.22$ &
MadGraph 3.7.2 &
$1\times10^{6}$ \\

$t\bar t Z$, leptonic &
$0.006\times1.23$ &
MadGraph 3.7.2 &
$1\times10^{6}$ \\

\hline\hline
\end{tabular}}
\caption{Details of the background simulation and cross-sections for the $3\ell+\slashed{E}_T$ analysis.}
\label{tab:backgrounds}
\end{table*}
The generated signal and background events are passed through \texttt{Delphes}\,\cite{deFavereau:2013fsa} for detector simulation using the \texttt{delphes\_card\_CMS.tcl} card. From the resulting ROOT files, we select events with no reconstructed $b$-tagged jets and exactly three reconstructed leptons ($e$ or $\mu$), satisfying transverse momentum thresholds of 25, 25 and 20\,GeV, respectively.
We further require $|\eta|<2.8$ for muons and $|\eta|<4$ for electrons. Since the signal involves an on-shell $Z$ boson, we require at least one same-flavour opposite-sign (SFOS) lepton pair with an invariant mass satisfying $|m_{\ell\ell}-m_Z|<10$\,GeV. In addition, the invariant mass of the three-lepton system is required to satisfy $m_{3\ell}>20$\,GeV. Following these preselection requirements, we train the \texttt{XGBoost} classifier to discriminate between the signal and SM backgrounds using the following kinematic observables:
\begin{itemize}
    \item Transverse momenta ($p_T$) of the three leptons
    \item Transverse mass ($m_T$ ) and contransverse mass ($m_{CT}$ ) of the lepton, which is not part of the SFOS pair of
    leptons, with the $\slashed{E_T}$
    \item  $\Delta R$ and $\Delta \eta$ between the SFOS lepton pair
    \item  $\Delta \phi$ and $\Delta \eta$ between the SFOS lepton pair system and the unpaired lepton
    \item  $\Delta \phi$ between the SFOS lepton pair system and $\slashed{E_T}$
    \item  Missing transverse momentum
    \item  Number of jets in the event with the $p_T$ of the two leading jets
    \item  Scalar sum of $p_T$ of all the jets in the event ($H_T$)
    \item  Invariant mass of the three leptons, $m_{3\ell}$
    \item Absolute impact parameter ($|d_0|$) of three leptons
\end{itemize}
To account for the finite experimental resolution of the transverse impact parameter, $d_0$, we set $d_0$ to zero for $|d_0|<0.1$\,mm. This prevents the \texttt{XGBoost} classifier from exploiting differences in $d_0$ below the assumed experimental resolution. We subsequently train the classifier using the following hyperparameters:
\begin{verbatim}
{`objective':`multi:softprob',
 `colsample_bytree':0.3,
 `learning_rate':0.1,
 `num_class':12,
 `max_depth':7,
 `alpha':5,
 `eval_metric':`mlogloss',
 `num_round':1000,
 `early_stopping_rounds':3}
\end{verbatim}

We divide the event samples into two independent sets for training and validation. The background samples are combined by assigning an event weight to each background process, given by the ratio of the expected event yield at a given integrated luminosity to the number of generated events. The event weights are subsequently normalised such that the sum of the weights over the combined background sample is unity.
At each epoch, the model is trained on the training sample, and its performance is evaluated on the validation sample. To mitigate overfitting, we employ an early stopping criterion where the training is terminated if the validation loss does not improve for three consecutive iterations.

\begin{figure}[hbt!]
    \centering
    \includegraphics[width=0.8\linewidth]{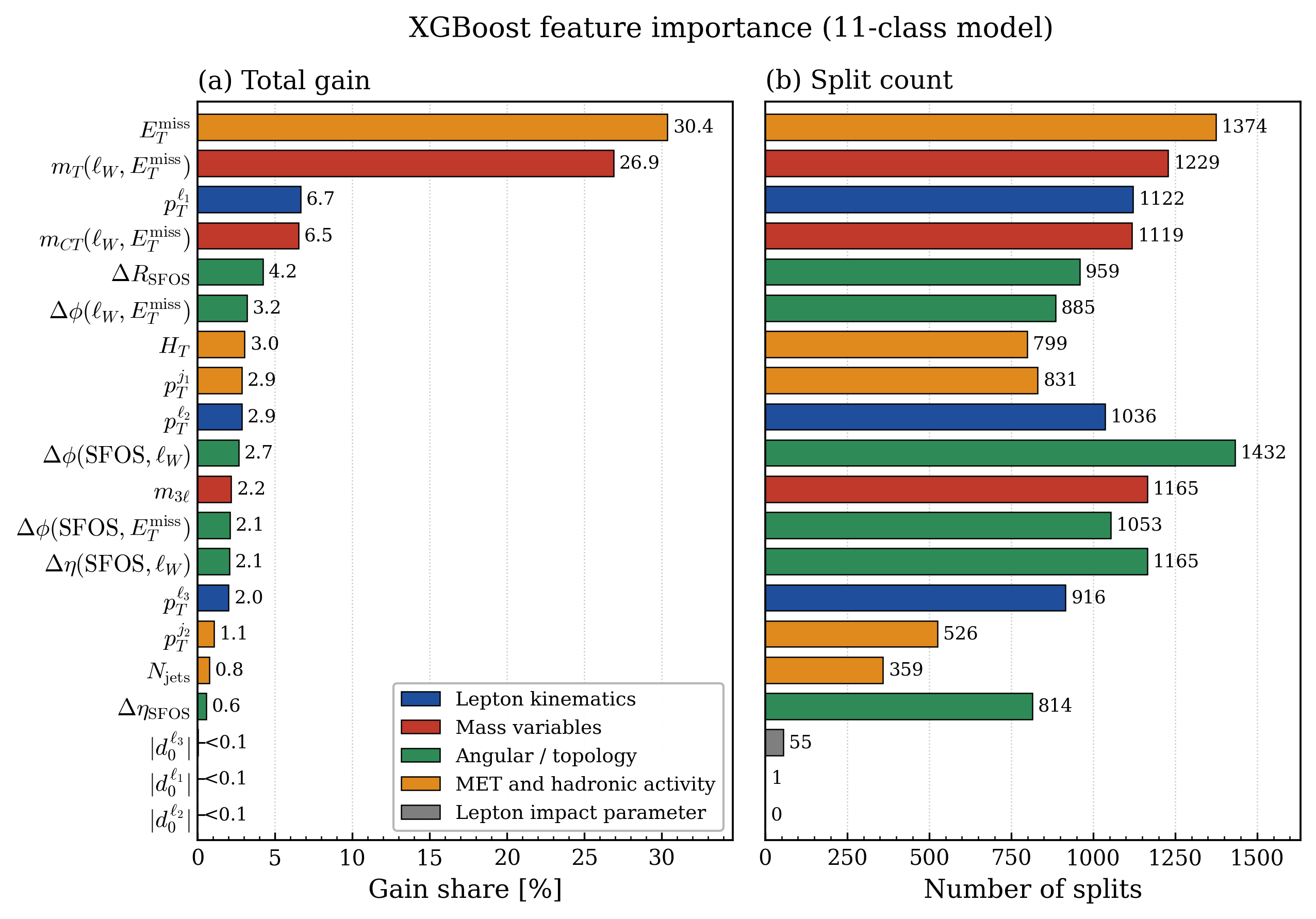}
    \caption{Feature importance for the $3\ell+\slashed{E}_T$ analysis.}
    \label{fig:lep_features}
\end{figure}

Despite generating $10^8$ Monte Carlo events for the $t\bar{t}$ background, only a small fraction of events survive the preselection requirements, resulting in insufficient statistics for reliable training. Given the large production cross-section of this process and the consequently large weights associated with the few surviving events, its inclusion could bias the training. We therefore exclude the $t\bar{t}$ background from the training procedure but include it, with its appropriate event weight, alongside the other SM backgrounds when evaluating the performance of the trained classifier. Fig.\,\ref{fig:lep_features} illustrates the relative importance of the input features used to discriminate the signal from the SM backgrounds. The {\it right panel} shows the number of times each feature is used to split a node in the decision trees, while the {\it left panel} shows the corresponding gain in the objective function. We find that $\slashed{E}_T$ is the most discriminating variable, followed by $m_T$ and $p_T^{\ell_1}$. In contrast, the lepton impact parameters have negligible discriminating power, as expected 
since both the signal and the dominant background processes predominantly involve prompt leptons. The signal and background distributions for the top five features are shown in Figs.\,\ref{fig:lep_higgs_bkg_top5} and \ref{fig:lep_non_higgs_bkg_top5} in Appendix\,\ref{app:collider}.

\begin{figure}[hbt!]
  \centering
  \includegraphics[width=0.7\textwidth]{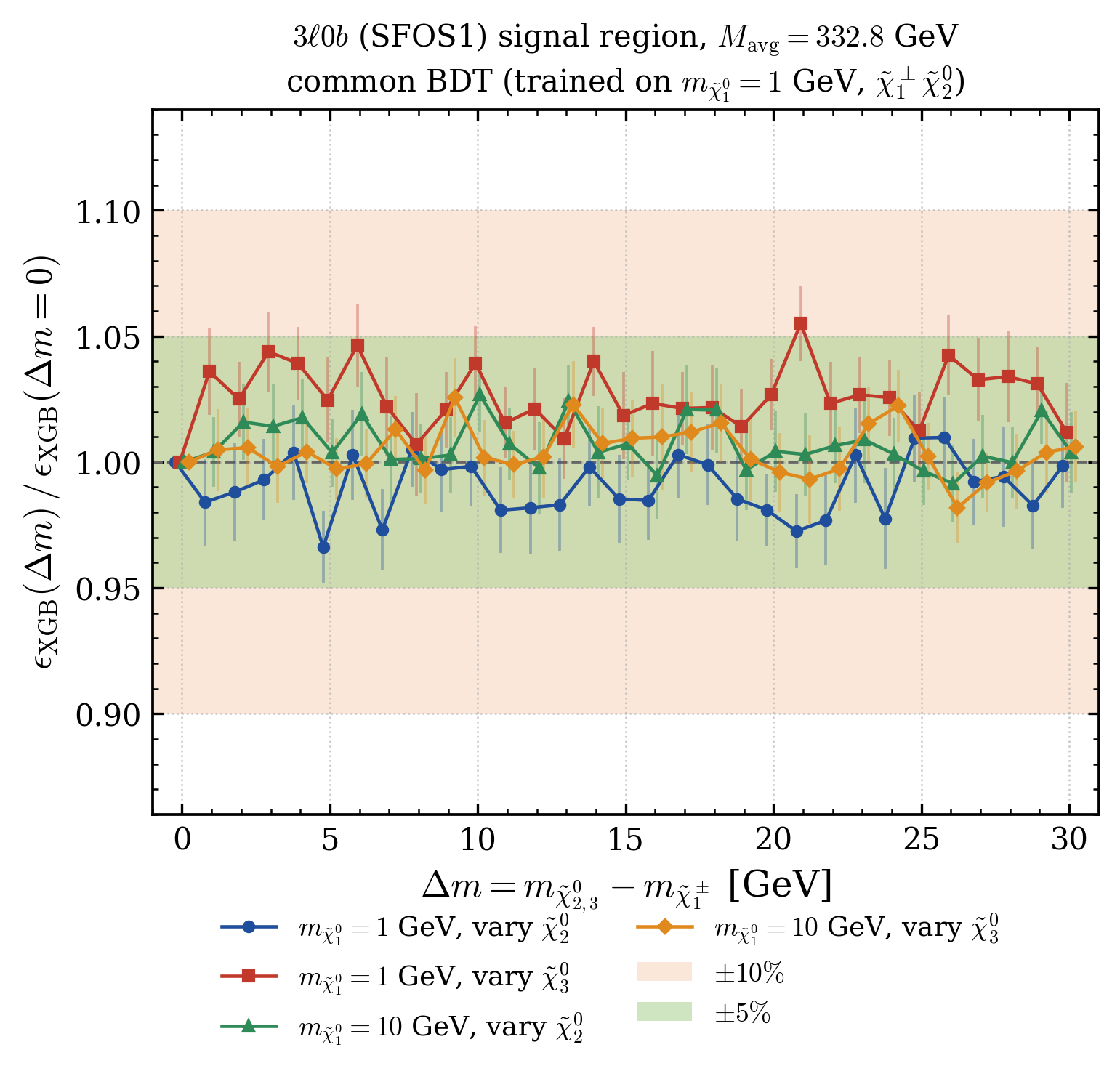}
  \caption{Signal efficiency in the $3\ell0b$ SFOS1 channel as a function of the mass splitting $\Delta m$, normalised to the degenerate point ($\Delta m=0$).
  The average mass $M_{\mathrm{avg}}=(m_{\tilde\chi_1^\pm}+m_{\tilde\chi_2^0}+m_{\tilde\chi_3^0})/3=332.8$~GeV is held fixed.
  The four scans are:
  (i) $\tilde\chi_1^\pm$ and $\tilde\chi_2^0$ split, with $pp\to\tilde\chi_1^\pm\tilde\chi_2^0$;
  (ii) $\tilde\chi_1^\pm$ and $\tilde\chi_3^0$ split, with $pp\to\tilde\chi_1^\pm\tilde\chi_3^0$.
  In each case the two states are shifted symmetrically about $M_{\mathrm{avg}}$.
  Both scans are done for $m_{\tilde\chi_1^0}=1$~GeV and for $m_{\tilde\chi_1^0}=10$~GeV.
  The efficiency is defined for \texttt{XGBoost} signal-probability cut $P_{\mathrm{sig}}>0.8$.
  The same \texttt{XGBoost} classifier is applied to all four scans.
  It was trained on the degenerate $m_{\tilde\chi_1^0}=1$~GeV, $pp\to\tilde\chi_1^\pm\tilde\chi_2^0$ sample.
  The shaded bands show $\pm5\%$ and $\pm10\%$ deviations from unity.
  Error bars show the $1\sigma$ statistical uncertainty: the standard errors of the 10-seed means at $\Delta m$ and at $\Delta m=0$, added in quadrature.}
  \label{fig:eff_ratio_leptonic_common}
\end{figure}

Having trained the classifier on the degenerate signal sample, we introduce a mass splitting between the chargino and neutralino while keeping their average mass fixed. The mass splitting is varied in steps of 1\,GeV up to 30\,GeV, covering the range of splittings encountered in our parameter scan for higgsino masses below 900\,GeV. The resulting non-degenerate signal samples are evaluated using the classifier trained on the degenerate signal, without any additional training. For each signal point, we generate ten independent Monte Carlo samples and average the corresponding signal efficiencies to account for statistical fluctuations. We perform this exercise for both the $\tilde{\chi}_1^\pm\tilde{\chi}_2^0$ and $\tilde{\chi}_1^\pm\tilde{\chi}_3^0$ production channels, considering two representative LSP masses of 1\,GeV and 10\,GeV.

Fig.\,\ref{fig:eff_ratio_leptonic_common} shows the ratio of the average signal efficiency obtained for each non-degenerate spectrum to that of the corresponding degenerate spectrum, requiring a predicted signal score greater than 0.8 in the \texttt{XGBoost}-based analysis. In all cases, the efficiency ratio remains within 5\% of unity, demonstrating the robustness of the analysis against variations in the chargino--neutralino mass splitting and the LSP mass within the ranges considered. These results support the validity of the mass degeneracy approximation adopted in our interpretation of the electroweakino search constraints.

\subsection{Boosted $Z$ jet, single lepton and $\slashed{E}_T$ analysis}
\label{ssec:hadronic_analysis}

While the fully leptonic channel offers a cleaner signal environment, the fully hadronic channel benefits from the larger hadronic branching fractions of the $W$ and $Z$ bosons, particularly in the high NLSP mass region~\cite{ATLAS:2021yqv}. Although these searches together exclude the higgsino mass region up to $\sim900$\,GeV under the mass degeneracy assumption for our parameter space, the semileptonic channel provides a complementary probe, particularly at intermediate higgsino masses. Furthermore, given the more challenging background environment of the fully hadronic channel, we adopt the semileptonic channel as an alternative boosted analysis to investigate the impact of finite chargino--neutralino mass splittings on the signal efficiency.

We focus on the $Z_J+\ell+\slashed{E}_T$ final state at $\sqrt{s}=14$\,TeV, where the hadronically decaying $Z$ boson is reconstructed as a boosted jet ($Z_J$), while the $W$ boson decays leptonically. The relevant SM backgrounds, together with their cross-sections and simulation details, are summarised in Table\,\ref{tab:backgrounds_SH}.

\begin{figure}[hbt!]
    \centering
    \includegraphics[width=0.6\linewidth]{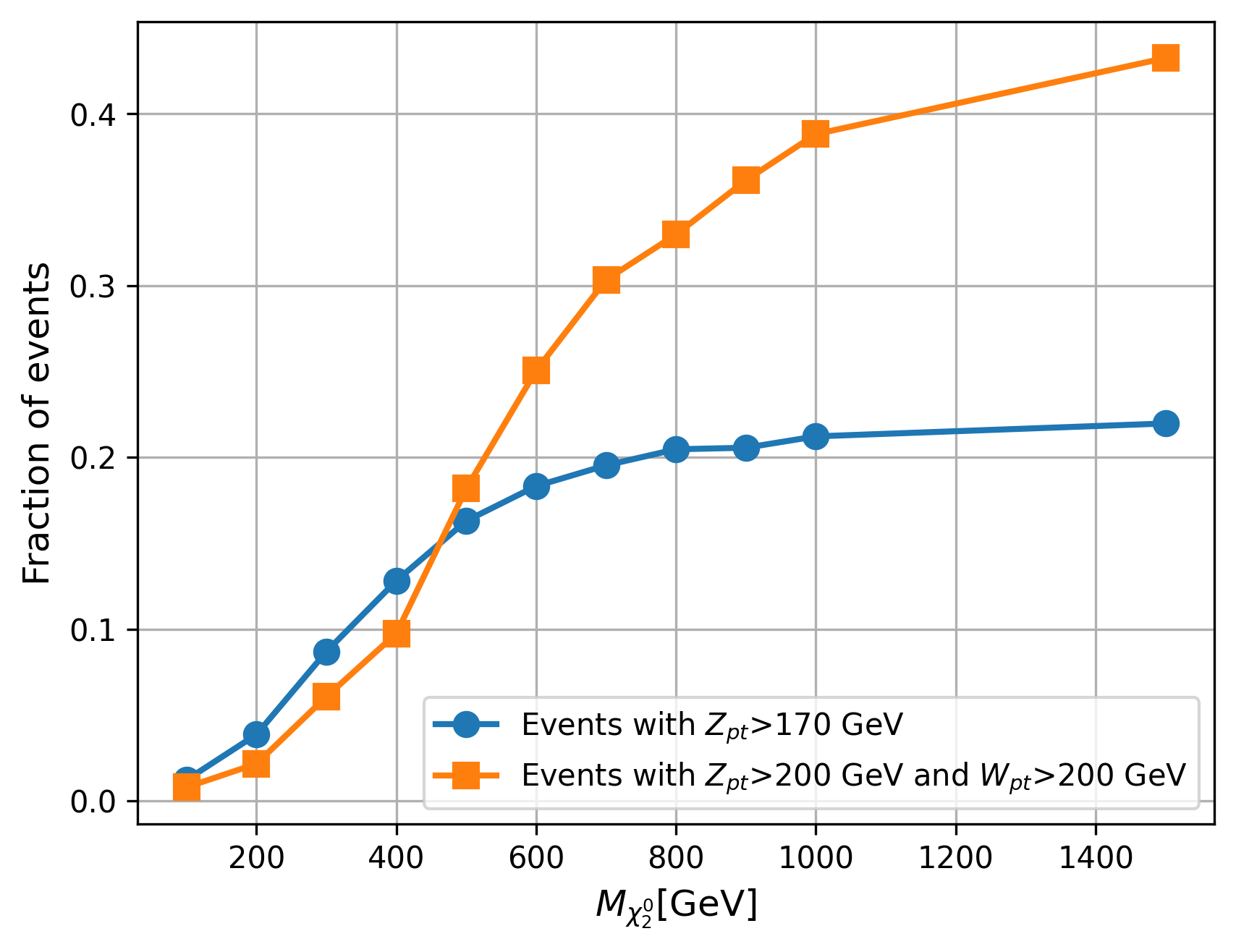}
    \caption{Fraction of events where $Z$ boson has $p_T>170$\,GeV and decays hadronically while $W$ decays leptonically ({\it orange}) and where $Z$ and $W$ bosons have $p_T>200$\,GeV and both decays hadronically ({\it blue}).}
    \label{fig:single_vs_double_jet_eff}
\end{figure}

To motivate the semileptonic channel, we simulate the associated production of higgsino-like charginos and neutralinos using \texttt{Pythia8}, assuming unit branching fractions for their decays into $W$ and $Z$ bosons and the LSP, with $m_{\tilde{\chi}_1^0}=2$\,GeV. In Fig.\,\ref{fig:single_vs_double_jet_eff}, we compare the fraction of events in which the $Z$ boson decays hadronically with $p_T>170$\,GeV and the $W$ boson decays leptonically, with the fraction in which both bosons decay hadronically and satisfy $p_T>200$\,GeV\,\cite{ATLAS:2021yqv}, as a function of the NLSP mass. 
For the semileptonic channel, we adopt a less restrictive $p_T$ requirement on the hadronically decaying $Z$ boson, as the presence of an isolated lepton might provide an additional handle for suppressing the SM backgrounds.
We find that the former fraction is larger for NLSP masses below $\sim450$\,GeV, whereas the latter becomes dominant at higher masses. This illustrates the potential relevance of the semileptonic channel at intermediate higgsino masses and motivates its inclusion in our study of the mass degeneracy approximation.

\begin{table*}[t]
\centering
\resizebox{\textwidth}{!}{
\begin{tabular}{lccc}
\hline\hline
Background &
Cross section [pb] &
Generated using &
Total generated \\
\hline

$WZ$ ($W\rightarrow l\nu$,$Z\rightarrow jj$) &
5.465 &
MadGraph 3.7.2 &
$10^5$ \\

$ZZ$ ($Z\rightarrow ll$,$Z\rightarrow jj$) &
1.307 &
MadGraph 3.7.2 &
$10^5$\\

$WW$ ($W\rightarrow l\nu$,$W\rightarrow jj$) &
27.86 &
MadGraph 3.7.2 &
$10^5$ \\

ggF $h\to ZZ$ ($Z\rightarrow ll$,$Z\rightarrow jj$) &
0.005508 &
MadGraph 3.7.2 &
$10^5$ \\

ggF $h\to WW$ ($W\rightarrow l\nu$,$W\rightarrow jj$) &
0.06998  &
MadGraph 3.7.2 &
$10^5$ \\

VBF $h\to ZZ$ ($Z\rightarrow ll$,$Z\rightarrow jj$) &
$5.57\times10^{-5}$ &
MadGraph 3.7.2 &
$10^6$ \\

VBF $h\to WW$ ($W\rightarrow l\nu$,$W\rightarrow jj$) &
0.004356 &
MadGraph 3.7.2 &
$10^6$ \\
$t\bar t$, leptonic &
51.28 &
MadGraph 3.7.2 &
$10^5$ \\

$t\bar t$ ($W\rightarrow l\nu$,$W\rightarrow jj$) &
205.1 &
MadGraph 3.7.2 &
$10^6$ \\
$t\bar{t}W$, inclusive &
0.3529 &
MadGraph 3.7.2 &
$10^5$ \\

$t\bar{t}Z$, inclusive &
0.592 &
MadGraph 3.7.2 &
$10^5$ \\

$l+\nu+j$ &
24.5 &
MadGraph 3.7.2 &
$10^5$ \\

$Z+j$ &
56.02 &
MadGraph 3.7.2 &
$10^5$ \\

\hline\hline
\end{tabular}}
\caption{Details of the background simulation and cross-sections for the $Z_J+1\ell+\slashed{E}_T$ analysis.}
\label{tab:backgrounds_SH}
\end{table*}

The generated signal and background events are passed through \texttt{Delphes} using a modified CMS detector card. The radius parameter for the standard jet clustering algorithm is reduced from $R=0.5$ to $R=0.4$. For fat-jet reconstruction, we employ the Cambridge--Aachen clustering algorithm and increase the radius parameter from $R=0.8$ to $R=1.2$ to capture the decay products of moderately boosted $Z$ bosons with larger angular separations. The minimum transverse momentum threshold for fatjet reconstruction is also lowered from 200 to 100\,GeV.

The resulting ROOT files are subjected to a set of preselection requirements. We veto events containing any $b$-tagged or $\tau$-tagged jets and require missing transverse energy $\slashed{E}_T>100$\,GeV, at least one reconstructed \texttt{FatJet} with $p_T>100$\,GeV, and exactly one reconstructed lepton with $p_T>50$\,GeV, satisfying $|\eta|<2.8$ for muons and $|\eta|<4$ for electrons. Among the reconstructed fat jets satisfying an azimuthal separation of $\Delta\phi(J,\ell)>1.2$ from the selected lepton, the one with the highest $p_T$ is chosen as the hadronic $Z$ boson candidate.

After preselection we reconstruct the following variables for training on \texttt{XGBoost},
\begin{itemize}
    \item Transverse momenta ($p_T$) of lepton
    \item  Missing transverse momentum ($\slashed{E_T}$)
    \item Transverse mass ($m_T$ ) and contransverse mass ($m_{CT}$) of the lepton with the $\slashed{E_T}$
    \item Transverse momenta ($p_T$), $\eta$, $\phi$ and \texttt{softDrop} mass of the \texttt{FatJet}
    \item $N$-subjettiness variables $\tau_1,\tau_2,\tau_3,\tau_4$ and $\tau_5$, along with the ratios $\tau_{32}=\tau_3/\tau_2$ and $\tau_{21}=\tau_2/\tau_1$
    \item  $\Delta \phi$ and $\Delta \eta$ between the \texttt{FatJet} and the lepton
    \item  $\Delta \phi$ between the \texttt{FatJet} and $\slashed{E_T}$
    \item  $\Delta \phi$ between the lepton and $\slashed{E_T}$
    \item  Number of jets in the event 
    \item  Scalar sum of $p_T$ of all the jets in the event ($H_T$)
    \item Absolute impact parameter ($|d_0|$) of the lepton
\end{itemize}

\begin{figure}[hbt!]
    \centering
    \includegraphics[width=0.8\linewidth]{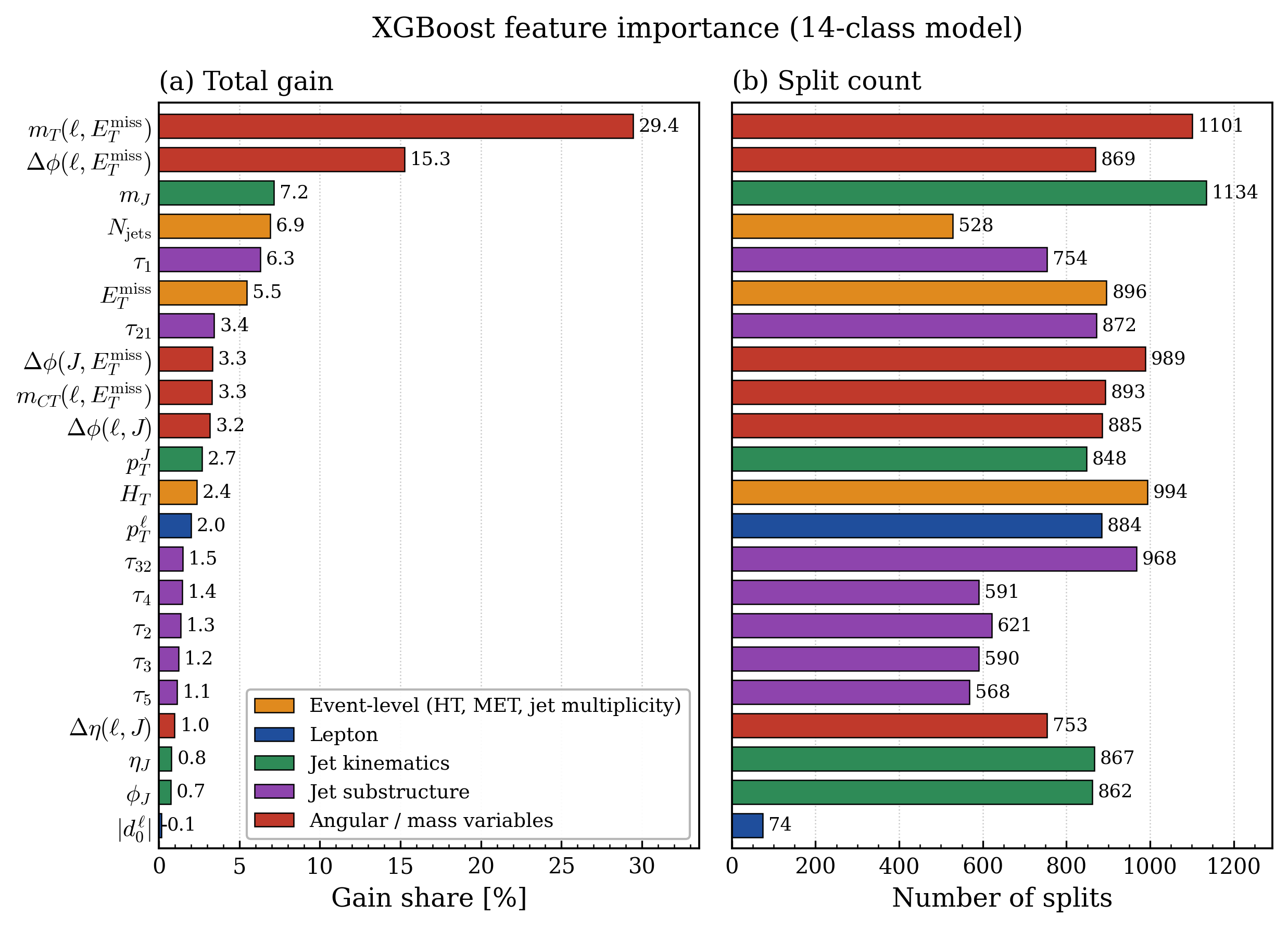}
    \caption{Feature importance for the $Z_J+1\ell+\slashed{E}_T$ analysis.}
    \label{fig:had_features}
\end{figure}

We set $d_0$ values below 0.1\,mm to zero to prevent \texttt{XGBoost} from exploiting differences in $d_0$ that are below the experimental resolution. Then we train our \texttt{XGBoost} model using the same hyperparameters as the previous analysis, only changing \texttt{`num\_class'} to 10.

The event samples are weighted and divided into training and validation sets following the same procedure as in the fully leptonic analysis. We also adopt the same early stopping criterion, terminating the training if the validation loss does not improve for three consecutive boosting iterations. Fig.\,\ref{fig:had_features} shows the importance of the different variables used in training the \texttt{XGBoost} model for the $Z_J+1\ell+\slashed{E}_T$ analysis, where the $m_T$ is the most important feature followed by the azimuthal separation between the lepton and the $\slashed{E}_T$ direction, $\Delta\phi(\ell,\slashed{E}_T)$ and the \texttt{FatJet} mass, $m_J$. The signal and background distributions for the top five features are shown in Figs.\,\ref{fig:had_higgs_bkg_top5} and \ref{fig:had_non_higgs_bkg_top5} in Appendix\,\ref{app:collider}.

\begin{figure}[hbt!]
  \centering
  \includegraphics[width=0.7\textwidth]{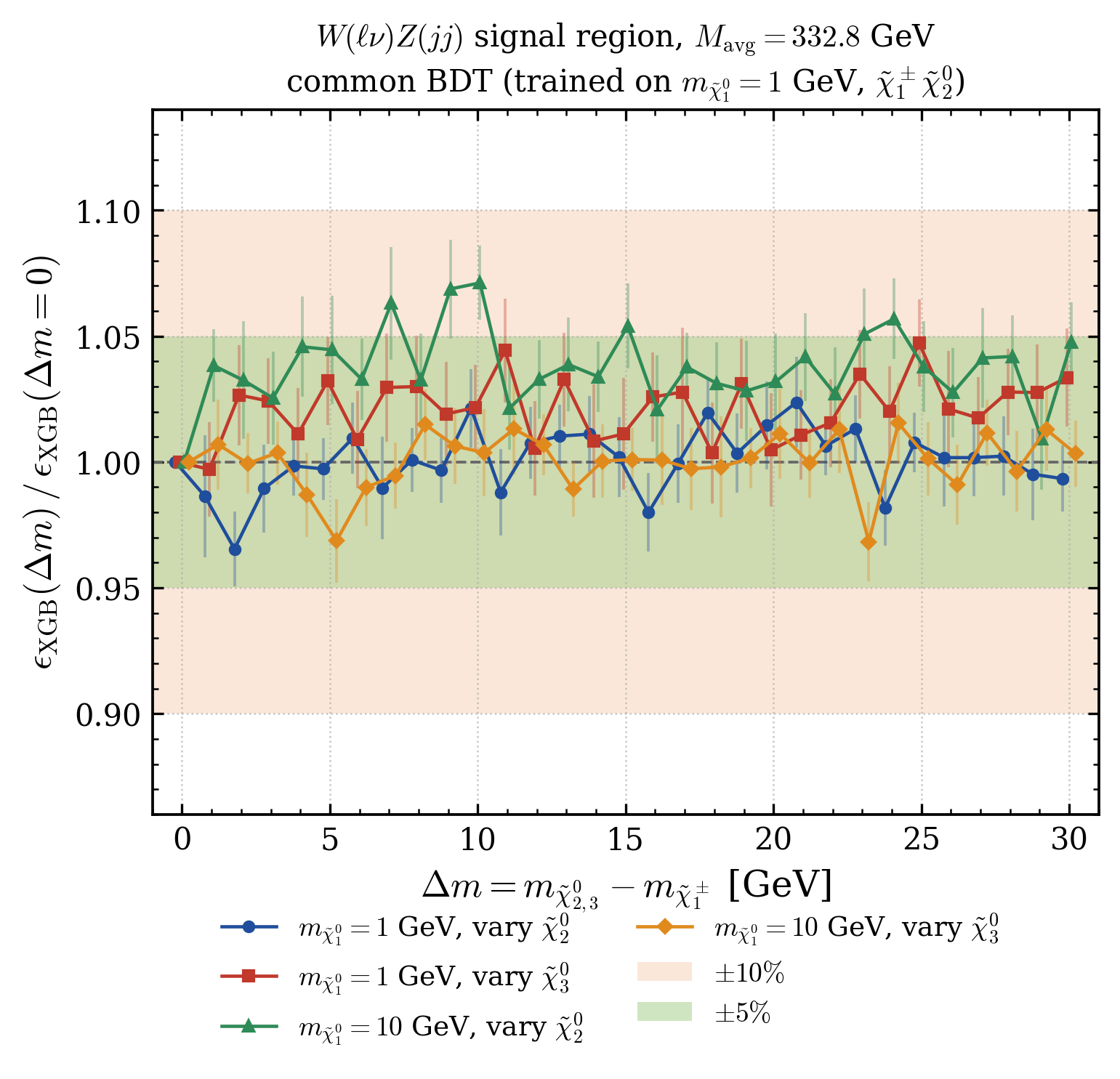}
  \caption{Same as Fig.~\ref{fig:eff_ratio_leptonic_common}, but for the $W(\ell\nu)Z(jj)$ channel.}
  \label{fig:eff_ratio_hadronic_common}
\end{figure}

We perform an analogous exercise for this channel as we did for the previous analysis, evaluating the non-degenerate signal samples using the classifier trained on the degenerate spectrum. We show the corresponding results in Fig.\,\ref{fig:eff_ratio_hadronic_common}. Similar to the fully leptonic analysis, the signal efficiency ratios predominantly remain within 5\% of unity. For a few points, the ratios exceed the upper edge of this band, indicating an enhancement in the signal efficiency relative to the degenerate scenario. Such deviations do not weaken the exclusion limits inferred under the mass degeneracy assumption for comparable signal cross-sections. These results further support the validity of the mass degeneracy approximation for the parameter space under consideration.
As these results do not constitute a direct validation of the individual experimental signal regions implemented in \texttt{SModelS}, the light higgsino-bino region deserves an independent scrutiny.

\begin{table}[hbt!]
  \centering
  \renewcommand{\arraystretch}{1.25}
  \begin{tabular}{l cc cc}
    \hline\hline
    & \multicolumn{2}{c}{$3\ell0b$ SFOS1} & \multicolumn{2}{c}{$W(\ell\nu)Z(jj)$} \\
    \cline{2-3}\cline{4-5}
    & 300~fb$^{-1}$ & 3000~fb$^{-1}$ & 300~fb$^{-1}$ & 3000~fb$^{-1}$ \\
    \hline
    $N_{\mathrm{bkg}}$                     & 56.9 & 569.1 & $1.38\times10^{4}$ & $1.38\times10^{5}$ \\
    $N_{\mathrm{sig}}$                     & 61.3 & 612.5 & 286.9 & 2869   \\
    $S/\sqrt{B}$                           & 8.12 & 25.7  & 2.44  & 7.72   \\
    $S/\sqrt{B+(0.1B)^2}$                  & 6.48 & 9.93  & 0.21  & 0.21   \\
    $S/\sqrt{B+(0.2B)^2}$                  & 4.49 & 5.27  & 0.10  & 0.10   \\
    \hline\hline
  \end{tabular}
  \caption{Expected signal and background yields and signal significances for the original benchmark point
  ($pp\to\tilde\chi_1^\pm\tilde\chi_2^0$ and $\tilde\chi_1^\pm\tilde\chi_3^0$), using the \texttt{XGBoost} classifier
  trained on the degenerate 
  $\tilde\chi_1^\pm\tilde\chi_2^0$ sample with $m_{\tilde\chi_1^0}=1$~GeV  and a cut of
  $P_{\mathrm{sig}}>0.8$. Yields are normalised to the production cross sections at $\sqrt{s}=14$~TeV.
  The last two rows include a 10\% and a 20\% systematic uncertainty on the background.}
  \label{tab:org_bp_significance}
\end{table}

In Table\,\ref{tab:org_bp_significance}, we present the expected signal significance for our benchmark point in both analyses.
In each case, the corresponding \texttt{XGBoost} classifier is trained on the degenerate signal sample, considering only the $\tilde{\chi}_1^\pm\tilde{\chi}_2^0$ production channel.
We find that the $3\ell+\slashed{E}_T$ analysis achieves a signal significance of approximately $6\sigma$ at an integrated luminosity of 300\,fb$^{-1}$, even when accounting for a 10\%
systematic uncertainty on the background. This suggests that the benchmark point may already be within the exclusion reach of the LHC Run-2 searches.




\section{Looking into the future}
\label{sec:future}

In this section, we discuss the prospects for probing the surviving parameter space with future experiments.

\subsection{Future direct detection experiments}

\begin{figure}[hbt!]
    \centering
    \includegraphics[width=0.5\linewidth]{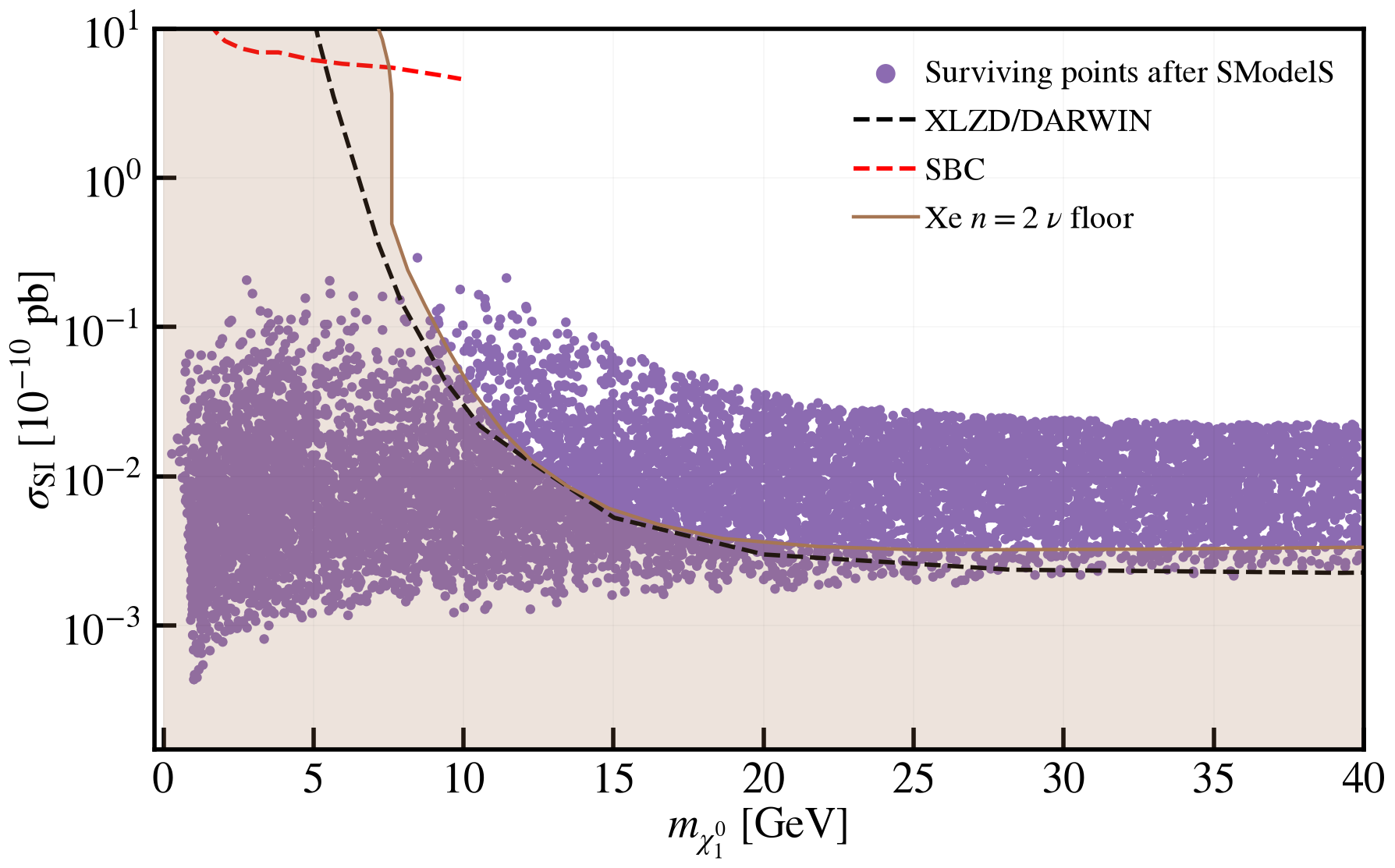}~
    \includegraphics[width=0.5\linewidth]{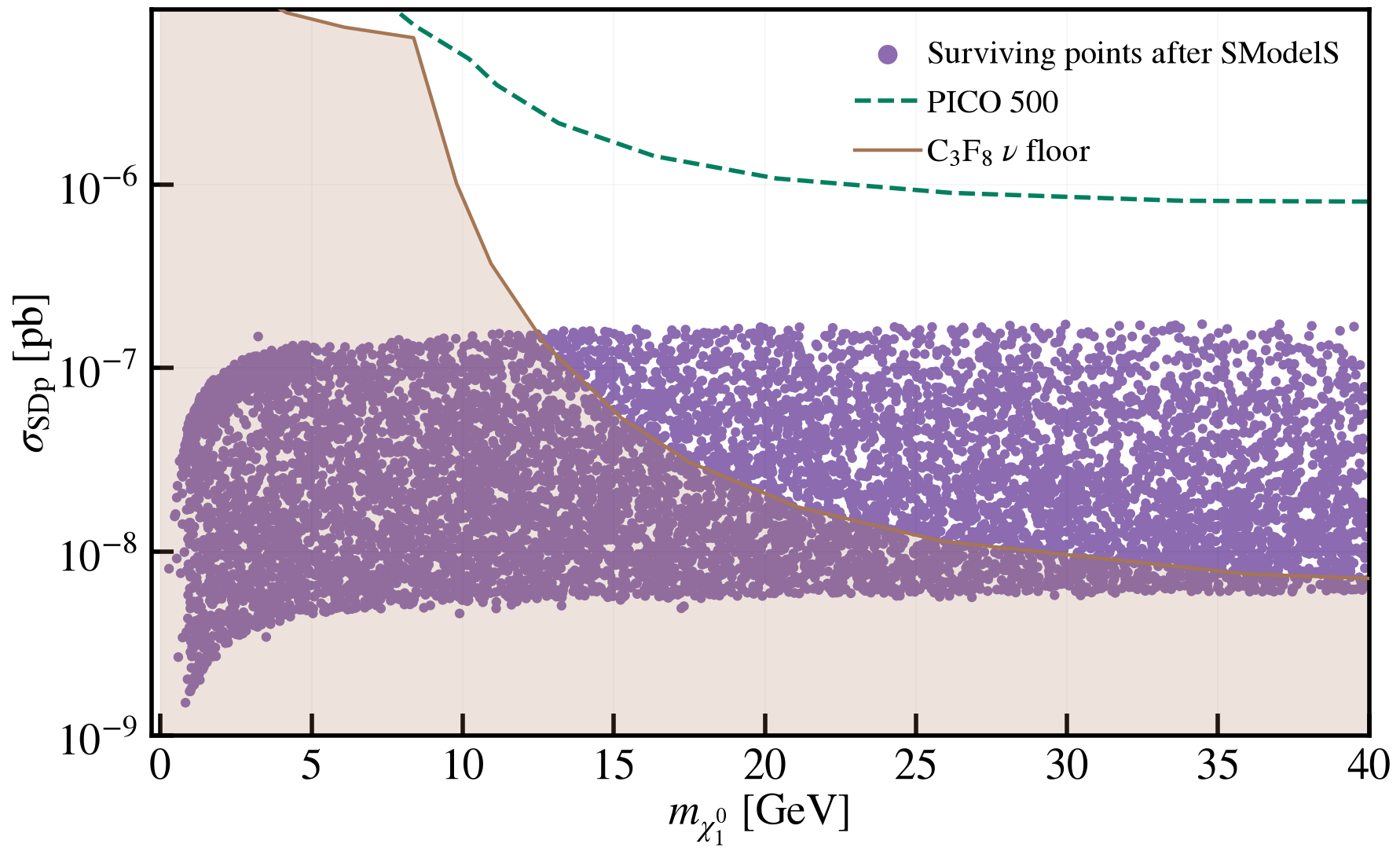}
    \caption{The spin-independent ({\it left}) and spin-dependent proton ({\it right}) direct detection cross-sections for the surviving parameter points are shown together with the corresponding projected sensitivities from XLZD/DARWIN, DarkSide, SuperCDMS, DS-20k (2025), PICO 40L and PICO 500, and the Xe and C$_3$F$_8$ neutrino floors.}
    \label{fig:DD_future}
\end{figure}

In Fig.\,\ref{fig:DD_future}, we present the SI and SDp cross-sections of the surviving parameter space points alongside the projected sensitivities of future direct detection experiments. While XLZD is expected to probe most of the surviving parameter space with $m_{\tilde{\chi}_1^0}>15$\,GeV, the projected SDp sensitivity of PICO-500 remains approximately one order of magnitude above the predicted cross-sections. Furthermore, for both SI and SDp interactions, a substantial fraction of the surviving points in the low LSP mass region lies below the neutrino floors for the respective Xe and C$_3$F$_8$ targets, highlighting the importance of alternative probes to explore this region of parameter space.

\subsection{Future $Z\to {\rm inv}$ and $h\to {\rm inv}$ measurements}

Next, we investigate the prospects of probing the surviving parameter space through precision measurements of the invisible decay widths of the $Z$ and Higgs bosons at future colliders, in particular FCC-ee and FCC-hh. The FCC-ee is expected to measure the invisible decay width of the $Z$ boson with a precision of $\mathcal{O}(0.1)$\,MeV~\cite{FCC:2018evy}. Earlier projections for the invisible Higgs decay branching fraction yield sensitivities of 0.19\% for FCC-ee and 0.024\% for the combined FCC programme at the 95\% CL~\cite{deBlas:2019rxi,Blondel:2021ema}. More recent projections presented in the FCC Feasibility Study Report~\cite{FCC:2025lpp} indicate that FCC-ee is expected to constrain the BSM contribution to the invisible Higgs decay branching fraction to $5\times10^{-4}$ at the 95\% CL, with the sensitivity improving to $2.3\times10^{-4}$ upon combining the FCC-ee and FCC-hh results. For FCC-ee, we consider both the earlier and the updated projections, referring to them as the `conservative' and `optimistic' sensitivities, respectively.

We present the results in the $m_{\tilde{\chi}_1^0}$--$\sigma_{\rm SI}$ plane to assess the potential of these measurements to probe the region of parameter space lying below the neutrino floor. We find that the projected sensitivity to the invisible $Z$ decay width does not provide any additional constraints on the surviving parameter space, as it primarily probes the low higgsino mass region, which is already excluded by the electroweakino search constraints imposed using \texttt{SModelS} with the degenerate assumption. In contrast, the projected sensitivity to the invisible Higgs decay branching fraction at FCC-ee, and particularly that of the combined FCC-ee and FCC-hh programme, is expected to probe a substantial fraction of the parameter space lying below the neutrino floor, thereby providing a complementary avenue to direct detection experiments for probing light neutralino dark matter.

\begin{figure}[hbt!]
    \centering
    \includegraphics[width=0.7\linewidth]{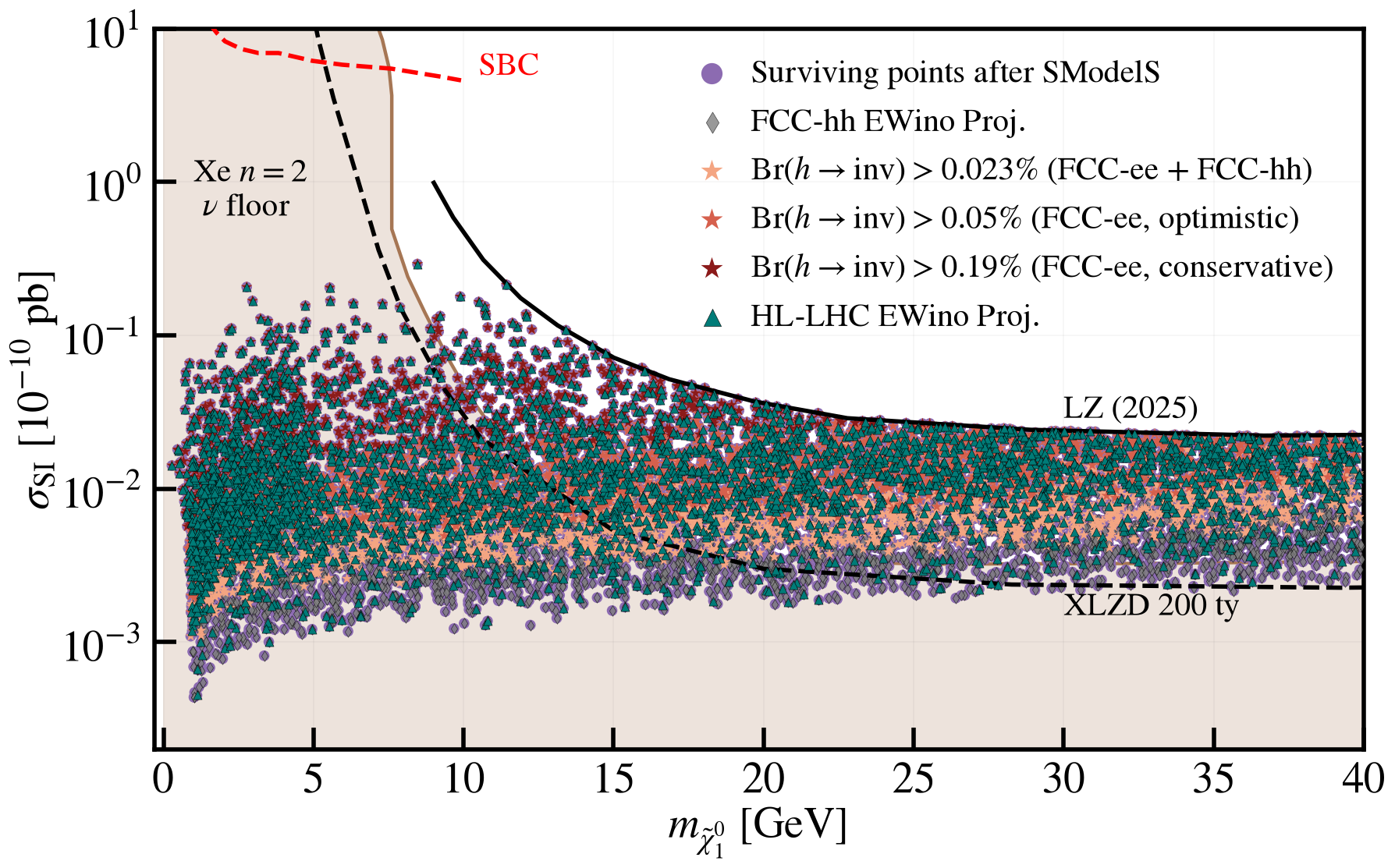}
    \caption{The spin-independent direct detection cross-sections for the surviving parameter points are shown together with the corresponding projected sensitivities from XLZD 200 ty exposure, the HL-LHC projection for direct higgsino searches, and the $Z\to{\rm inv}$ and $h\to{\rm inv}$ measurements at FCC-ee and FCC-hh.}
    \label{fig:DD_vs_collider}
\end{figure}

\subsection{Future direct EWino searches at HL-LHC and FCC-hh}

\subsubsection*{At HL-LHC}

To probe heavy higgsinos, the hadronic decay channels of the $W$ and $Z$ bosons provide greater sensitivity than the leptonic channels. The current ATLAS search with $\mathcal{L}=139$\,fb$^{-1}$ in hadronic final states excludes higgsinos with masses below 900\,GeV\,\cite{ATLAS:2021yqv}. Assuming that the upper limit on the signal cross section scales as 1/$\sqrt{\mathcal{L}}$ with the integrated luminosity, and is not limited by systematic uncertainties, Run 3 is expected to extend the reach to 950\,GeV with $\mathcal{L}=300$\,fb$^{-1}$, while the HL-LHC could further improve the sensitivity to approximately 1200\,GeV with $\mathcal{L}=3$\,ab$^{-1}$.

In our scan, since we vary $M_2$ from 1-3\,TeV, many of the NLSPs above 1\,TeV can have significant wino-admixtures. To obtain an indicative estimate of the HL-LHC sensitivity for such mixed scenarios, we extrapolate the existing Run-2 electroweakino search constraints implemented in \texttt{SModelS}. Assuming that the sensitivity remains statistically dominated and that the signal acceptance and selection efficiencies remain approximately unchanged, we scale the $R$ values with $\sqrt{\mathcal{L_{\rm HL-LHC}}/\mathcal{L_{\rm Run-2}}}$. Points satisfying $R_{\rm HL-LHC}\geq 1$ are identified as potentially accessible at the HL-LHC under these assumptions and are shown in Fig.\,\ref{fig:DD_vs_collider}.
We neglect the change in the centre-of-mass energy from 13 to 14\,TeV and possible
changes in the relative importance of systematic uncertainties.

\subsubsection*{At FCC-hh}

In Refs.\,\cite{Gori:2014oua,Golling:2016gvc}, the authors present the projected sensitivities of electroweakino searches at the FCC-hh for various SUSY scenarios. Of particular relevance to our study is the higgsino--bino scenario, for which the projected exclusion reach in the $3\ell+\slashed{E}_T$ channel extends to higgsino masses of around 2.9\,TeV, assuming a centre-of-mass energy of $\sqrt{s}=100$\,TeV and an integrated luminosity of $3\,{\rm ab}^{-1}$. We estimate the corresponding signal cross-section sensitivity to be 0.56\,fb. For each parameter space point lying beyond the combined FCC-ee and FCC-hh sensitivity to the invisible Higgs decay branching fraction, we estimate the signal cross-section in the $3\ell+\slashed{E}_T$ channel using the electroweakino production cross-sections at NLO in SUSY-QCD using \texttt{Prospino\,2.1}\,\cite{Beenakker:1996ed,Beenakker:1999xh}
and the corresponding decay branching fractions, Br$(\tilde{\chi}_1^\pm\to W\tilde{\chi}_1^0)$ and Br$(\tilde{\chi}_{2,3}^0\to Z\tilde{\chi}_1^0)$. Comparing these cross-sections with the estimated upper limit, assuming that the projection includes the corresponding branching of $W$ and $Z$ bosons to leptons, we find that all the remaining points in our parameter space are potentially within the reach of the FCC-hh electroweakino searches. This highlights the complementarity between precision Higgs measurements and direct electroweakino searches at future colliders in probing the entirety of the surviving parameter space.

\medskip\medskip

\begin{figure}[hbt!]
    \centering
    \includegraphics[width=0.7\linewidth]{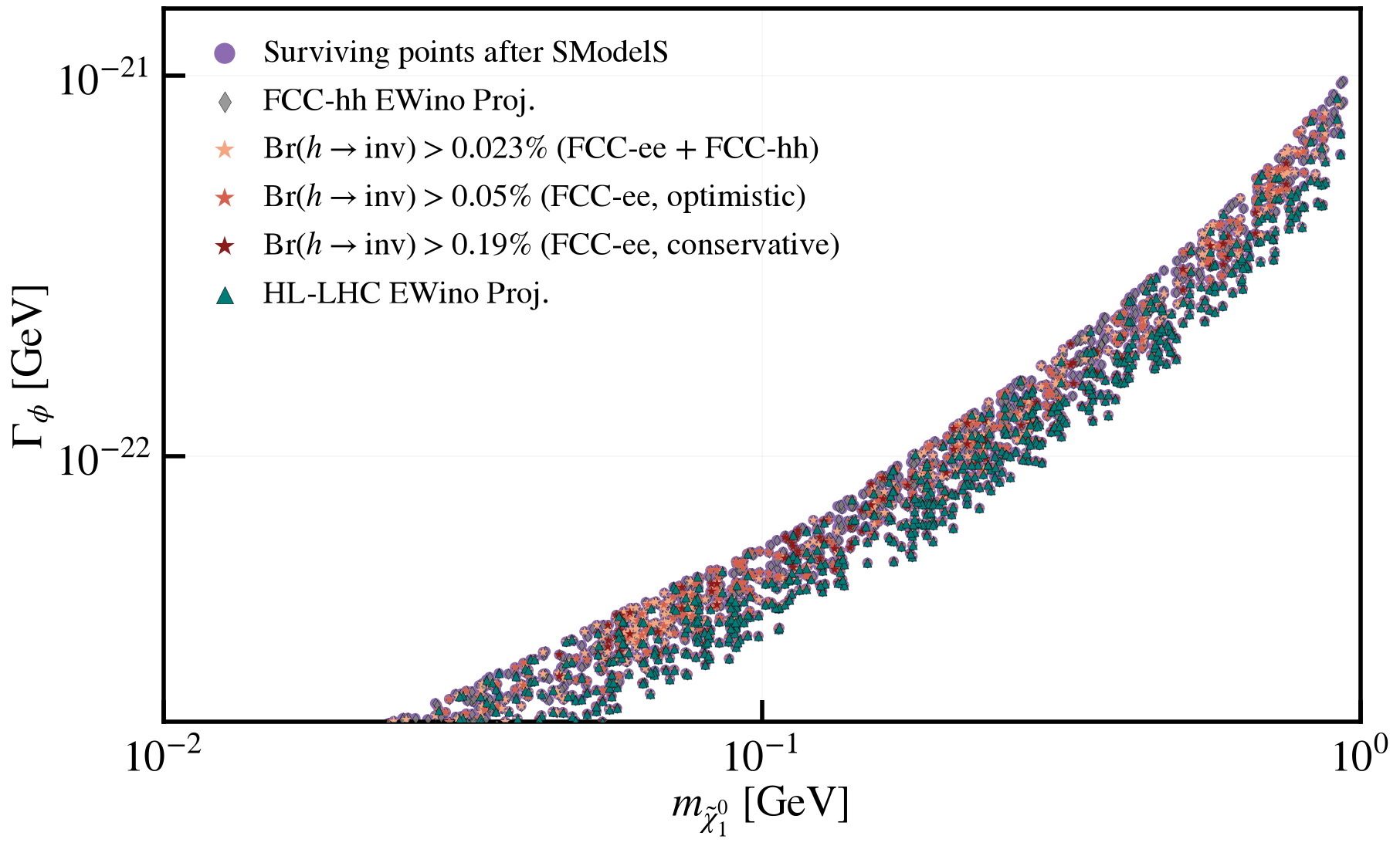}
    \caption{Future projections from $h\to{\rm inv}$ and direct electroweakino searches at the HL-LHC and FCC on the low LSP mass region from $0.01-1$\,GeV and $m_{\tilde{\chi}_2^0}\in(900,2000)$\,GeV.}
    \label{fig:lowmass_future}
\end{figure}

Future DM direct detection experiments, precision measurements of the invisible Higgs decay branching fraction, and direct electroweakino searches probe complementary regions of the surviving pMSSM parameter space within the non-standard cosmological framework considered in this work. For neutralino masses below $\sim10$\,GeV, a substantial fraction of the surviving parameter space lies below the neutrino floor, making collider searches particularly important for probing this region. To illustrate their potential, we revisit the dedicated low DM mass scan, focusing on neutralino masses between 10\,MeV and 1\,GeV. As shown in Fig.\,\ref{fig:lowmass_future}, the projected sensitivities of electroweakino searches at the HL-LHC and FCC-hh, together with precision measurements of the invisible Higgs decay branching fraction, extend to the lower limit set by the BBN constraint on neutralino masses. This highlights the unique role of future colliders in exploring light neutralino dark matter beyond the projected reach of direct detection experiments.

While much of the low-mass neutralino parameter space lies below the neutrino floor, advances in direct detection techniques might offer complementary probes for this region\,\cite{Kahlhoefer:2026gty}. With sufficiently large exposures, conventional detectors can exploit differences in the recoil energy spectra of DM and neutrino-induced events to probe parts of the neutrino fog~\cite{OHare:2021utq}. An alternative approach is provided by directional DM detection experiments, which exploit the distinct angular distributions of nuclear recoils induced by Galactic DM and solar neutrinos~\cite{Grothaus:2014hja,OHare:2015utx}. Ongoing efforts such as MIMAC\,\cite{Santos:2013hpa}, CYGNO\,\cite{Amaro:2022gub,Amaro:2026mes} and CYGNUS\,\cite{Vahsen:2020pzb} aim to develop the experimental capabilities required for such measurements. However, the projected sensitivities of these experiments remain insufficient to probe the low-mass neutralino parameter space considered in this work, see \cite[Fig.\,3]{OHare:2022jnx} for example. Substantial improvements in detector exposure, recoil energy thresholds and angular resolution would therefore be required for directional detection to provide an independent probe of this region, further highlighting the importance of future collider searches.

\section{Discussion and Conclusion}
\label{sec:concl}

The viability of light neutralino dark matter in pMSSM is intimately connected to the cosmological history preceding BBN. While the increasingly stringent experimental constraints severely restrict this scenario under standard cosmological assumptions, the additional entropy injection associated with late scalar decays opens up a substantially larger region of the pMSSM parameter space. Nevertheless, the requirement of reproducing the observed relic abundance does not allow for an arbitrary cosmological history, but restricts the scalar decay width and the corresponding reheating temperature to a well-defined range for a given neutralino spectrum.

An important observation from our study is the sensitivity of simplified model interpretations to the NLSP mass splittings, particularly in the very light LSP mass region. The apparent weakening of the exclusion limits obtained using \texttt{SModelS} in this region is not necessarily a consequence of reduced experimental sensitivity. Our dedicated collider analyses in the fully leptonic and semileptonic channels demonstrate that the signal efficiencies are largely insensitive to the mass splittings encountered in our parameter scan, supporting the use of the mass degeneracy approximation. This also highlights the importance of extending the coverage of experimental simplified model results to non-degenerate electroweakino spectra.

From the cosmological perspective, the lower bound on the reheating temperature imposed by BBN translates into a lower bound on the neutralino mass within the framework considered here. We find this bound to be approximately 22-27\,MeV for higgsino masses between 900 and 2000\,GeV.
It is interesting that a cosmological requirement, rather than the current collider or direct detection constraints, ultimately determines the lower mass reach of viable neutralino dark matter in this scenario.

A particularly interesting implication of our results is the possibility of constraining the pre-BBN cosmological history through complementary experimental observations. Should a light dark matter signal be observed in a future direct detection experiment, accompanied by a corresponding higgsino signal at the HL-LHC or the FCC, measurements of the dark matter and higgsino masses, together with information on their interactions, could be used to constrain the scalar decay width, $\Gamma_\phi$, and hence the reheating temperature, $T_{\rm rh}$, within the cosmological framework considered here. Such complementary observations would therefore provide an indirect probe of the thermal history of the early Universe.

However, towards lower neutralino masses, an increasing fraction of the surviving parameter space lies below the neutrino floors of the direct detection experiments considered in this work. Collider experiments then become particularly important for accessing this region. Our results highlight the complementarity between precision measurements of the invisible Higgs decay branching fraction and direct electroweakino searches at future colliders. In particular, the combined FCC programme has the potential to probe the remaining parameter space even in regions beyond the projected reach of DM DD experiments.

\section*{Acknowledgements}

The authors would like to thank Biplob Bhattacherjee for useful discussions, and Sabine Kraml and Wolfgang Waltenberger for their helpful guidance regarding the \texttt{SModelS} framework. 
RS is supported by the National Natural Science Foundation of China (grant No. E414660201), and the Fundamental Research Funds for the Central Universities (grant No. E4EQ6605X2 and E5ER6601A2). RS also acknowledges the support received from the BCTP and the Physics Institute at the University of Bonn during her postdoctoral tenure, when part of this work was undertaken. AS and RS are grateful to the Centre for High Energy Physics at the Indian Institute of Science for the cluster facility. The authors acknowledge the use of ChatGPT (OpenAI) for language editing and improving the readability of selected parts of the manuscript.




\clearpage
\bibliography{refs} 


\appendix

\section{Results for the surviving points after electroweakino searches without the degeneracy assumption}
\label{app:non_degenerate}

\begin{figure}[hbt!]
    \centering
    \includegraphics[height=5cm]{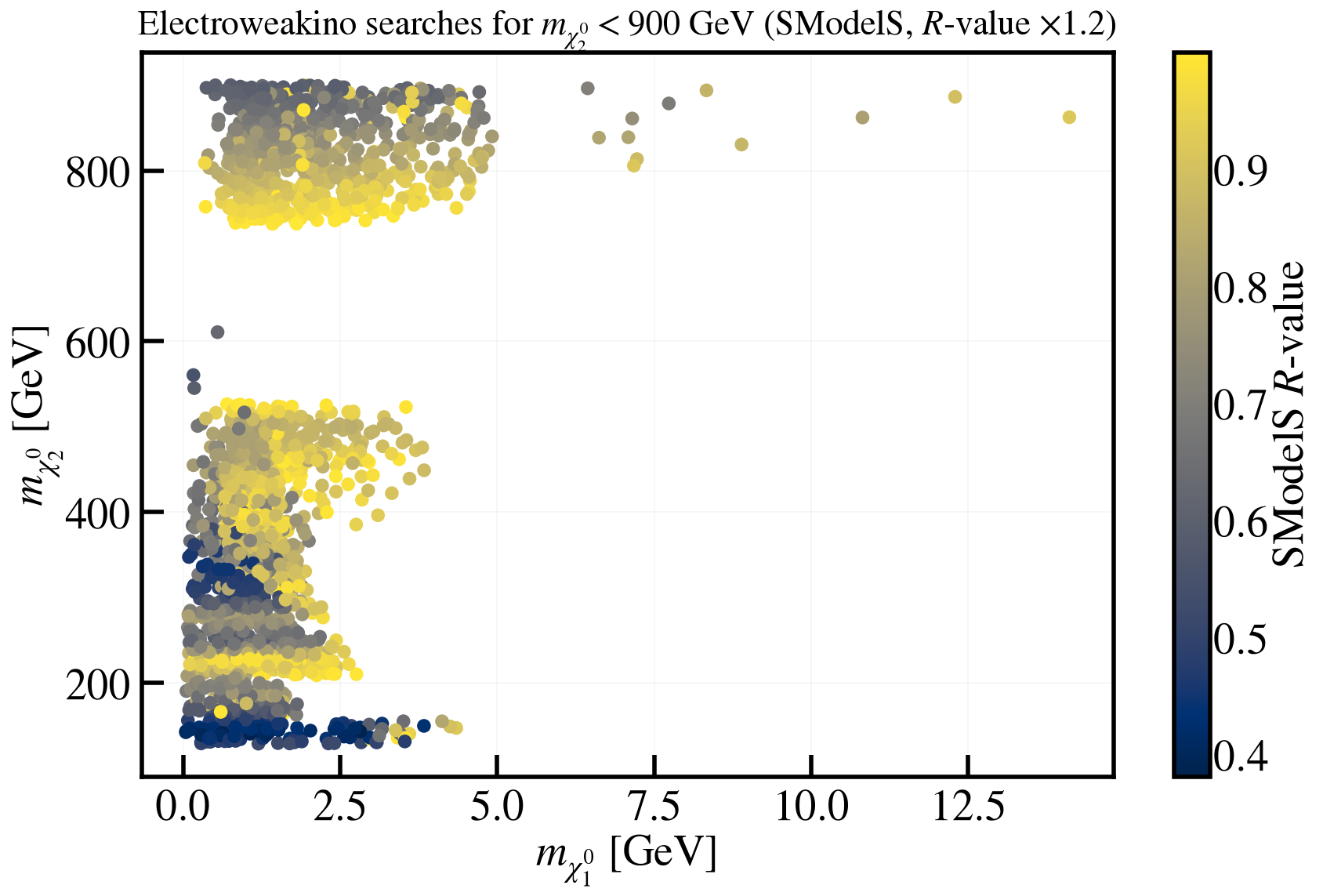}
    \caption{The surviving points in the low ($m_{\tilde{\chi}_2^0}<900$\,GeV) higgsino mass region with the corresponding $R$-values from \texttt{SModelS} shown in the {\it colorbar}.}
    \label{fig:smodels_Rvalues}
\end{figure}

\begin{figure}[hbt!]
    \centering
    \includegraphics[width=0.5\linewidth]{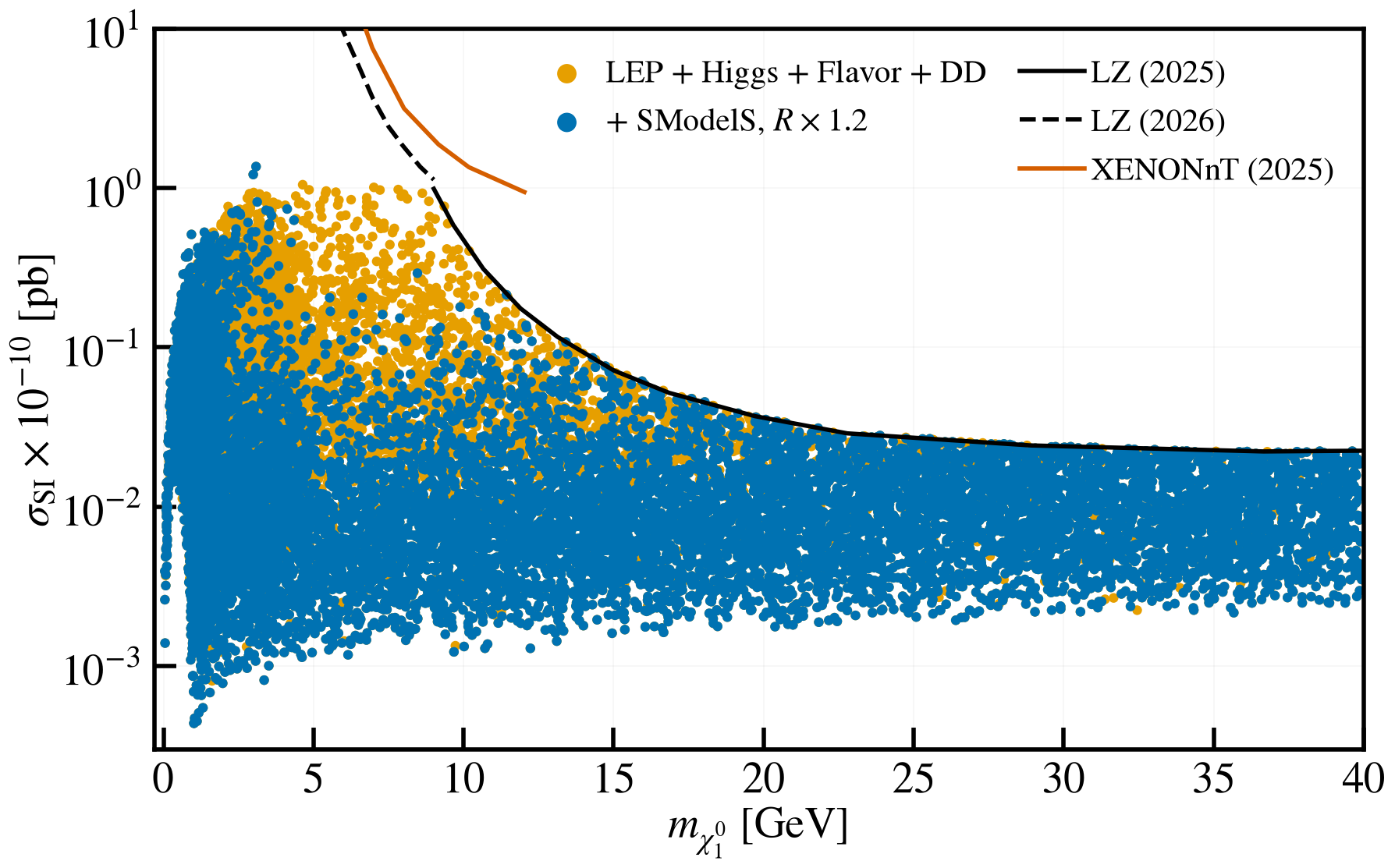}~
    \includegraphics[width=0.5\linewidth]{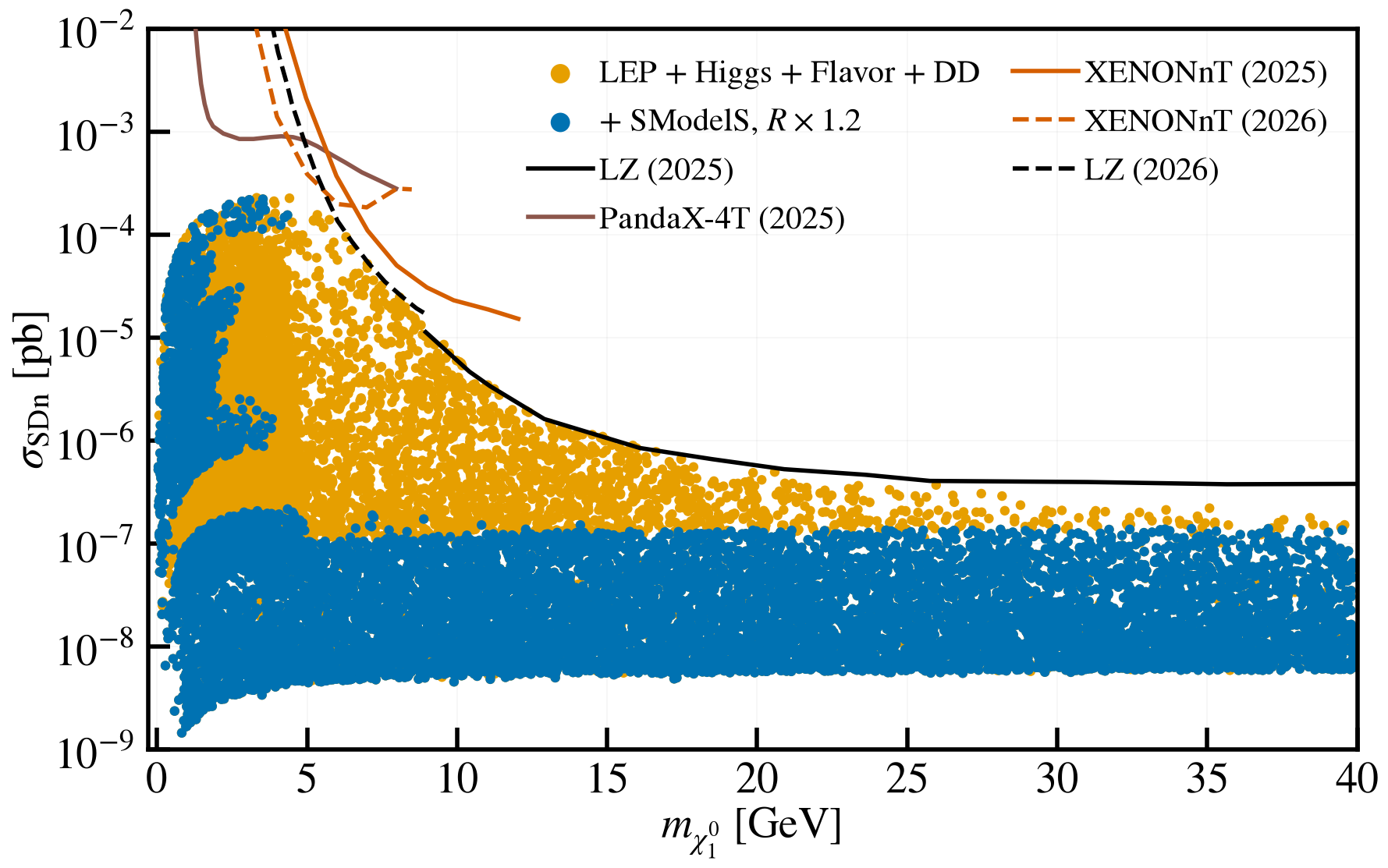}\\
    \includegraphics[width=0.5\linewidth]{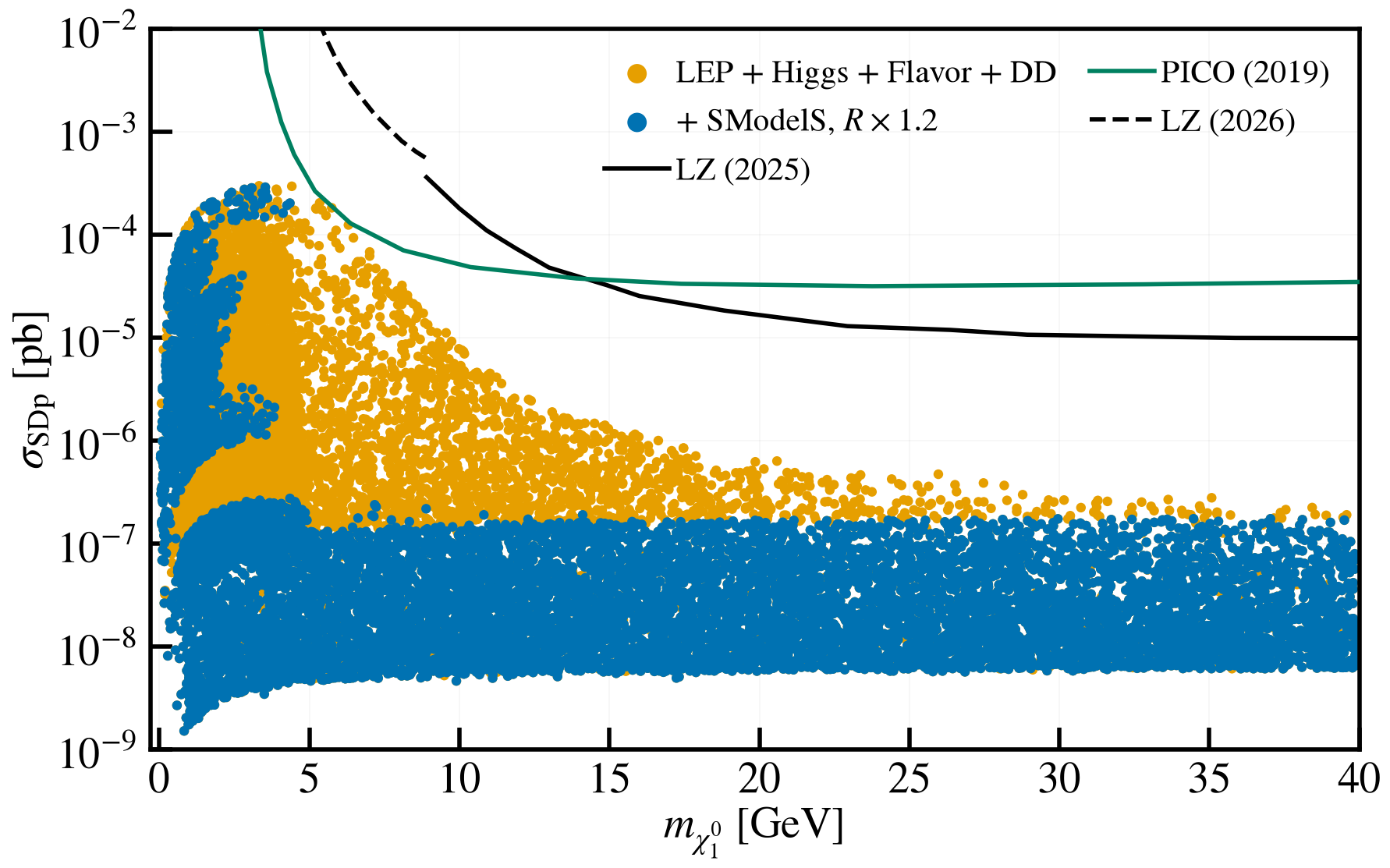}
    \caption{The spin-independent ({\it top left}), spin-dependent neutron ({\it top right}), and spin-dependent proton ({\it bottom}) direct detection cross sections for the surviving parameter points, without the degeneracy assumption in \texttt{SModelS}, are shown together with the corresponding upper limits from LZ, PandaX-4T, XENONnT, and DarkSide.}
    \label{fig:DD_current_K}
\end{figure}

Here, we present the results obtained using the standard \texttt{SModelS} recast of electroweakino searches, without imposing the mass degeneracy assumption on the higgsino-like states. In this case, a region of parameter space with light higgsinos remains viable for LSP masses below $\sim5$\,GeV. Fig.\,\ref{fig:smodels_Rvalues} illustrates this region, with the surviving points and their respective $R$-values shown in the {\it color bar}, rescaled by a $K$-factor of 1.2. In Fig.\,\ref{fig:DD_current_K}, we show the direct detection cross-sections of the surviving points alongside the current experimental upper limits.

\section{Supplementary plots for the collider analyses}
\label{app:collider}

\begin{figure}[htbp]
\centering
\includegraphics[width=0.45\textwidth]{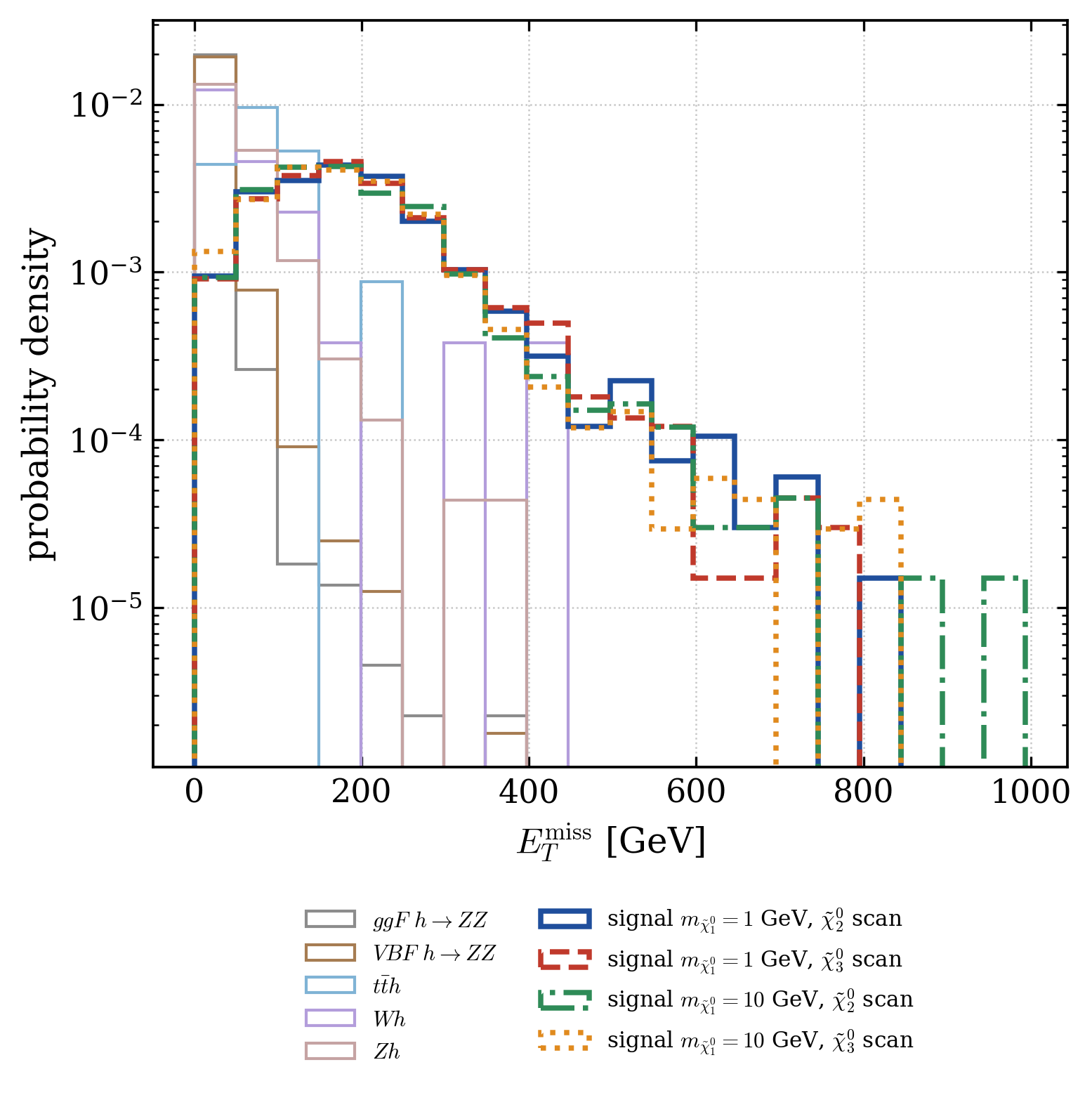}
\includegraphics[width=0.45\textwidth]{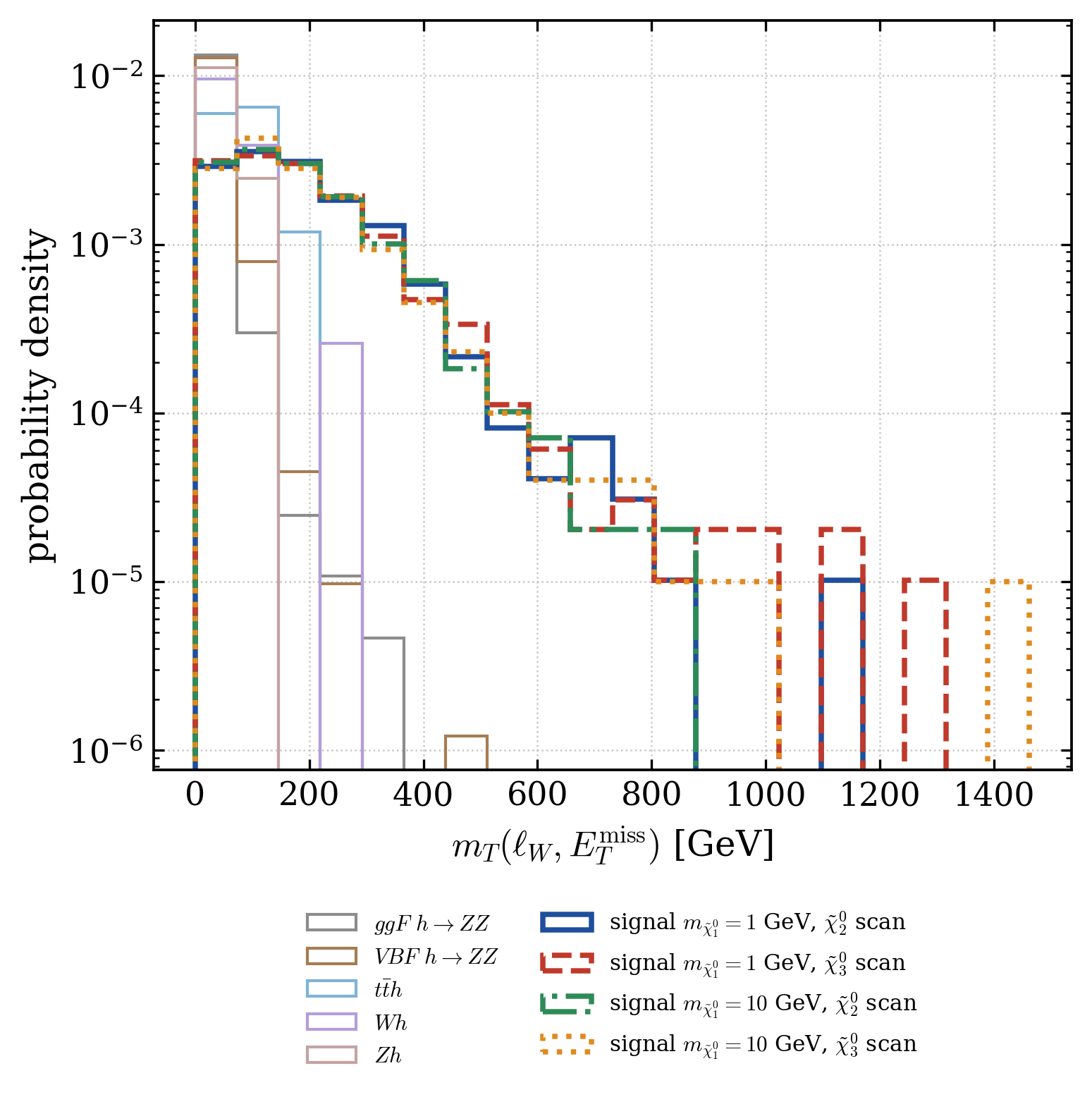}
\includegraphics[width=0.45\textwidth]{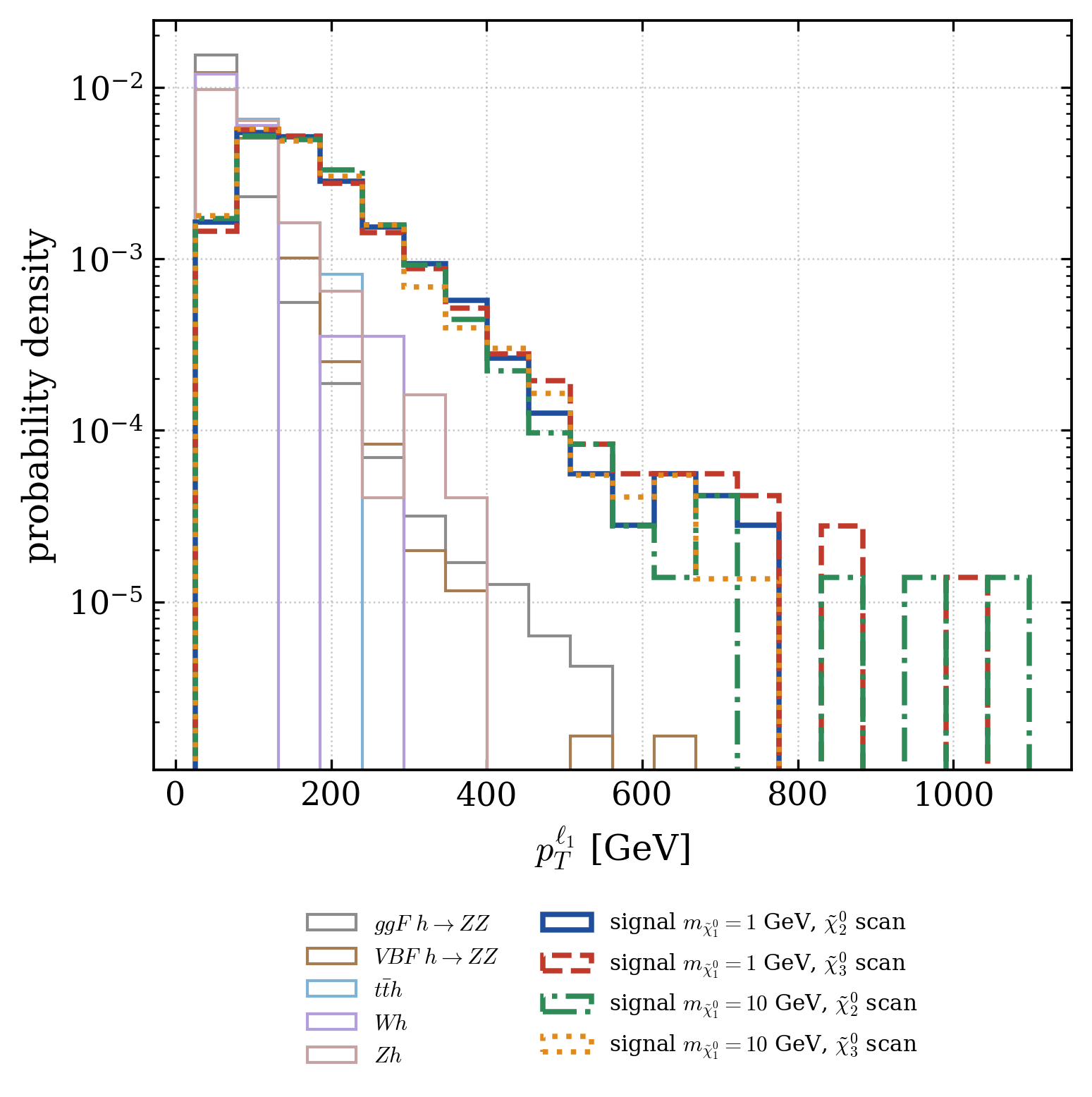}
\includegraphics[width=0.45\textwidth]{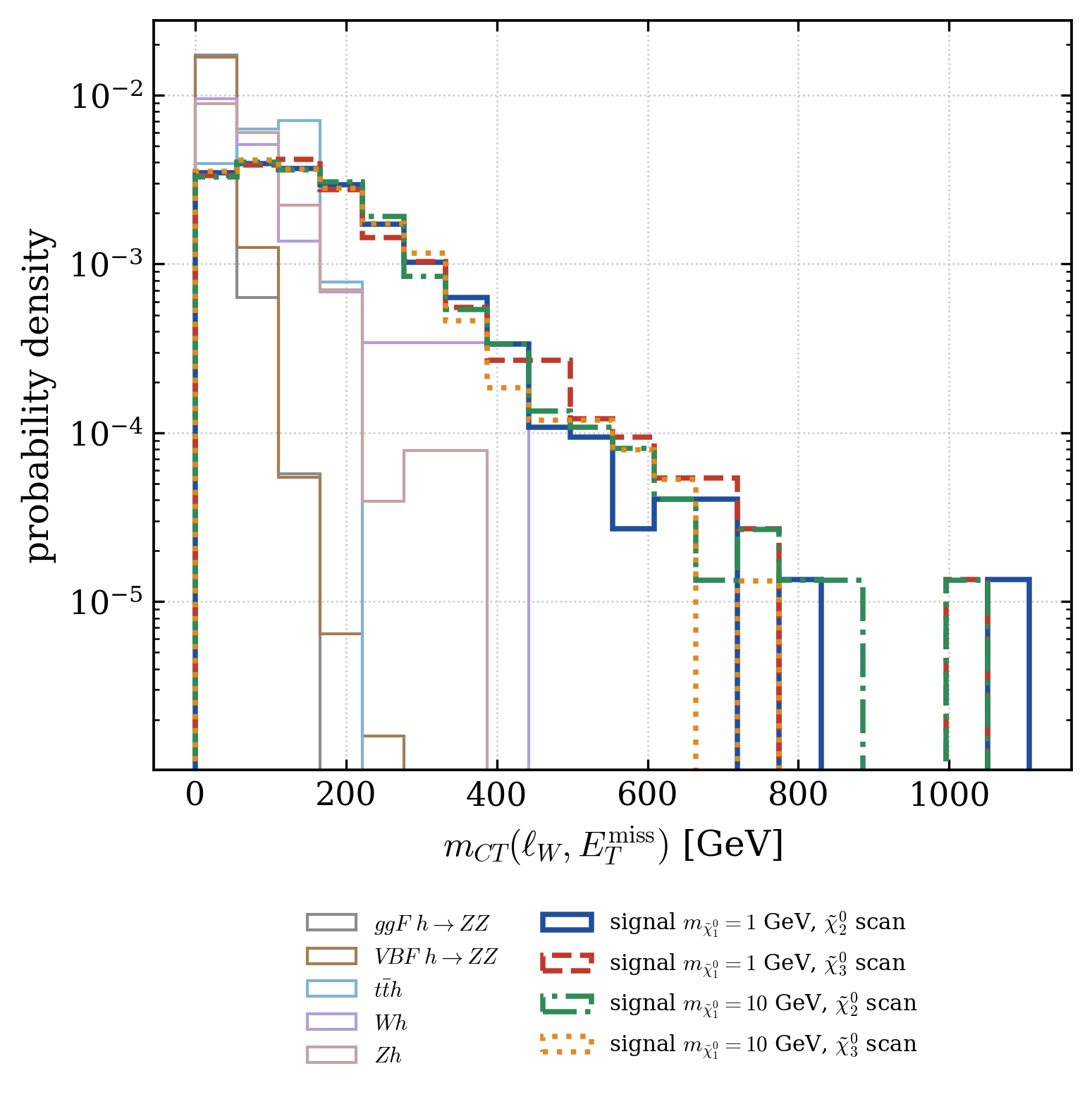}
\includegraphics[width=0.45\textwidth]{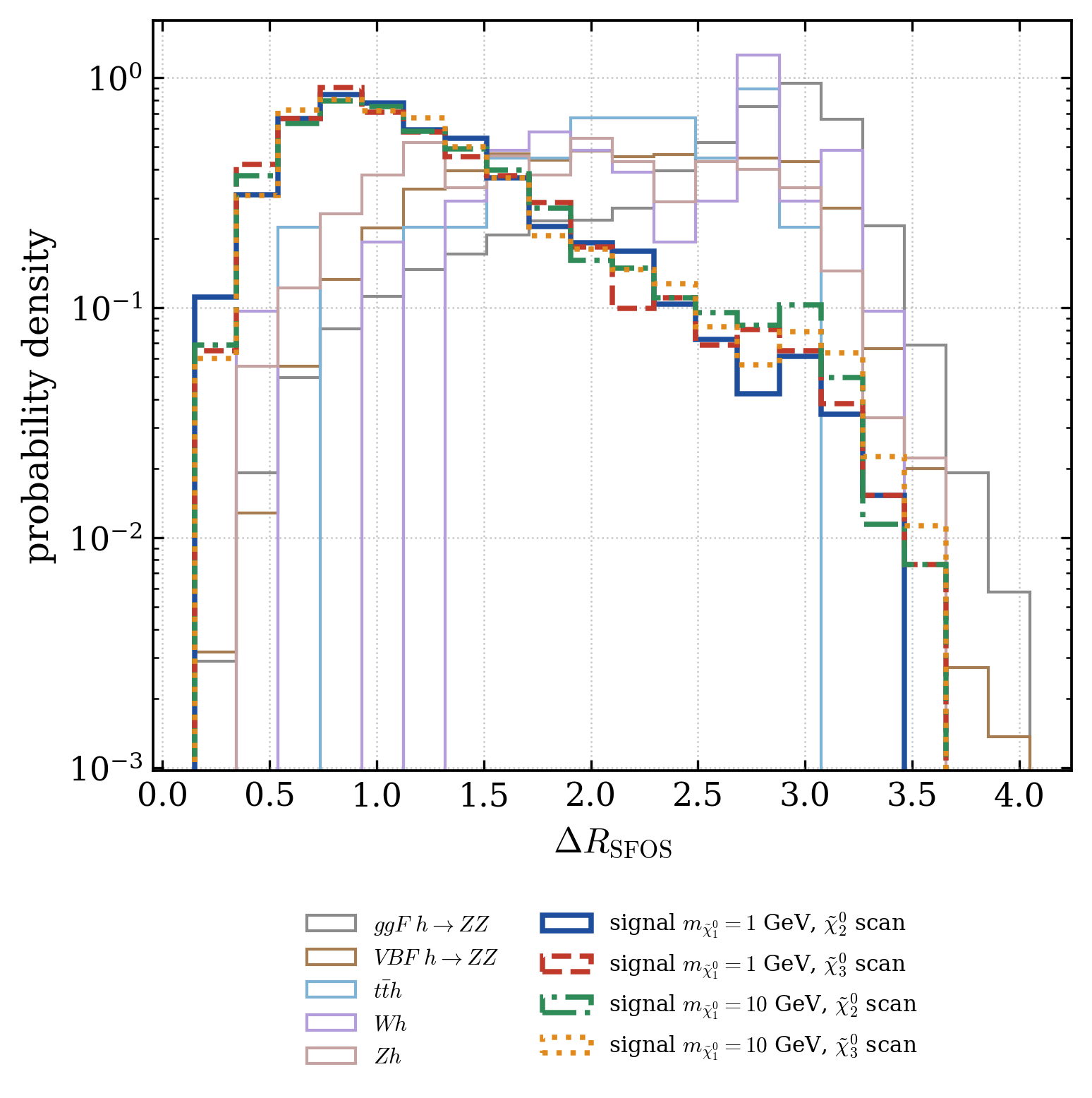}
\caption{Normalised distributions of the five most discriminating observables identified by the \texttt{XGBoost} classifier for the signal benchmark and the SM Higgs backgrounds in the $3\ell+\slashed{E}_T$ analysis.}
\label{fig:lep_higgs_bkg_top5}
\end{figure}

\begin{figure}[htbp]
\centering
\includegraphics[width=0.45\textwidth]{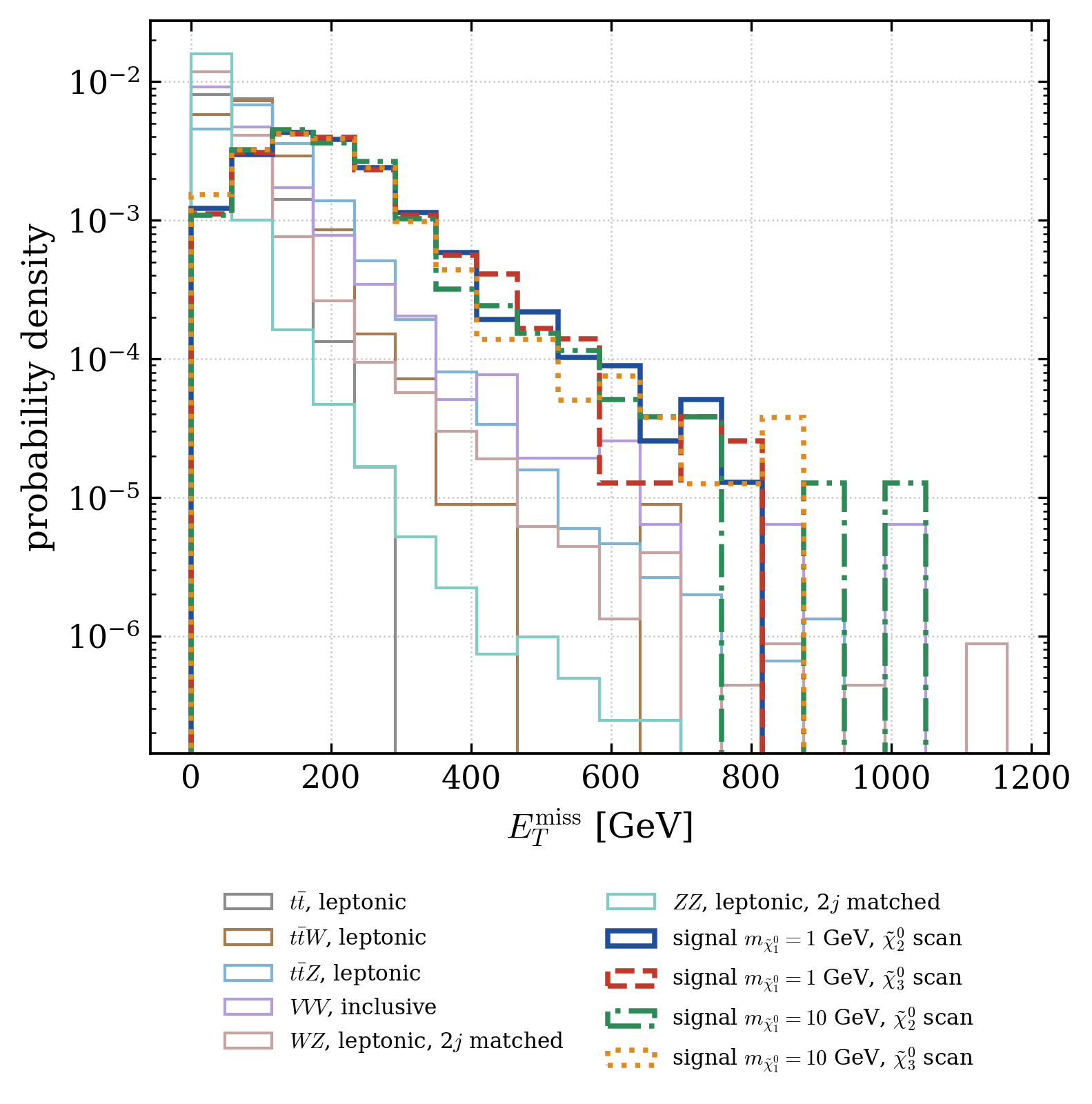}
\includegraphics[width=0.45\textwidth]{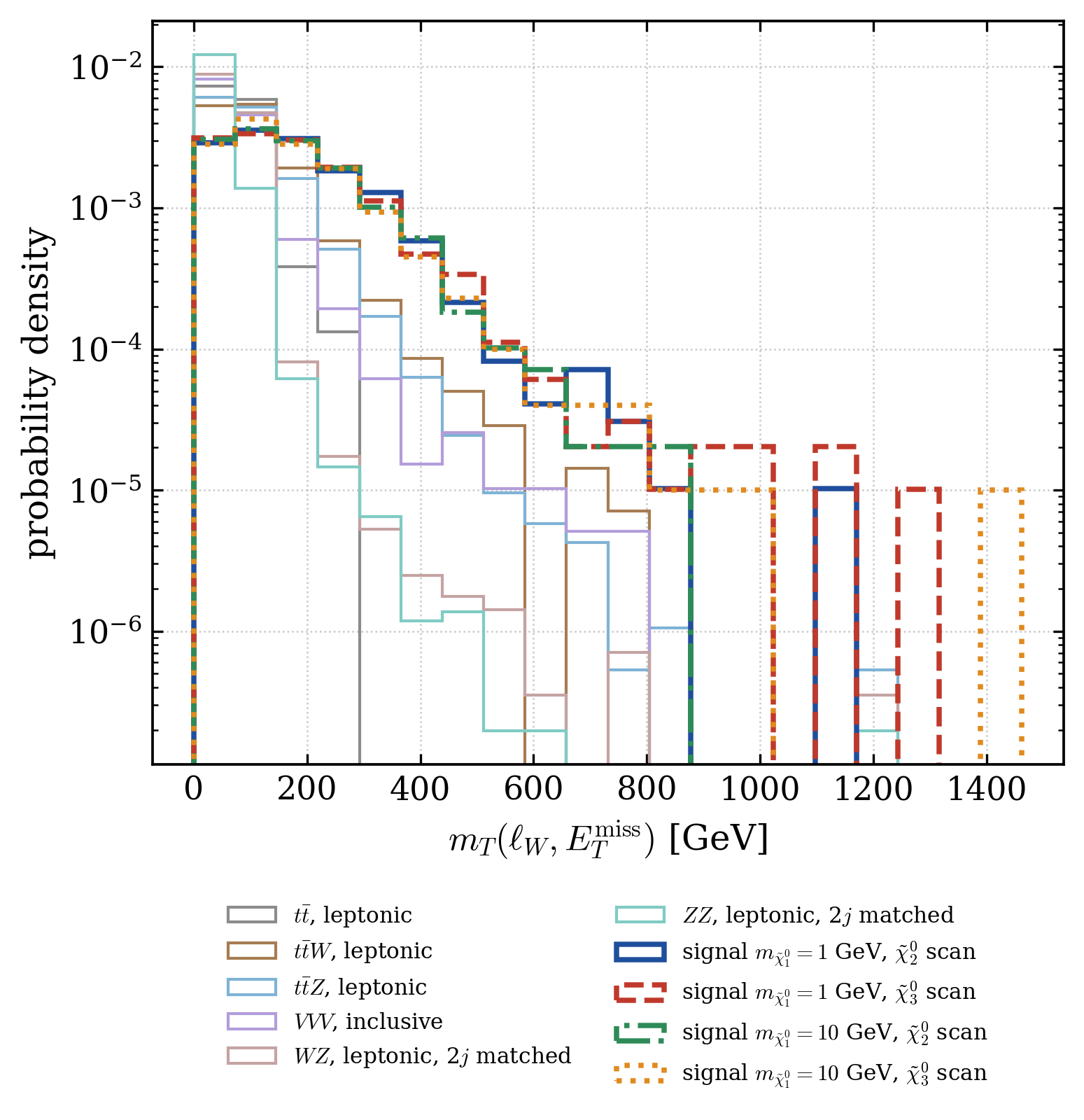}
\includegraphics[width=0.45\textwidth]{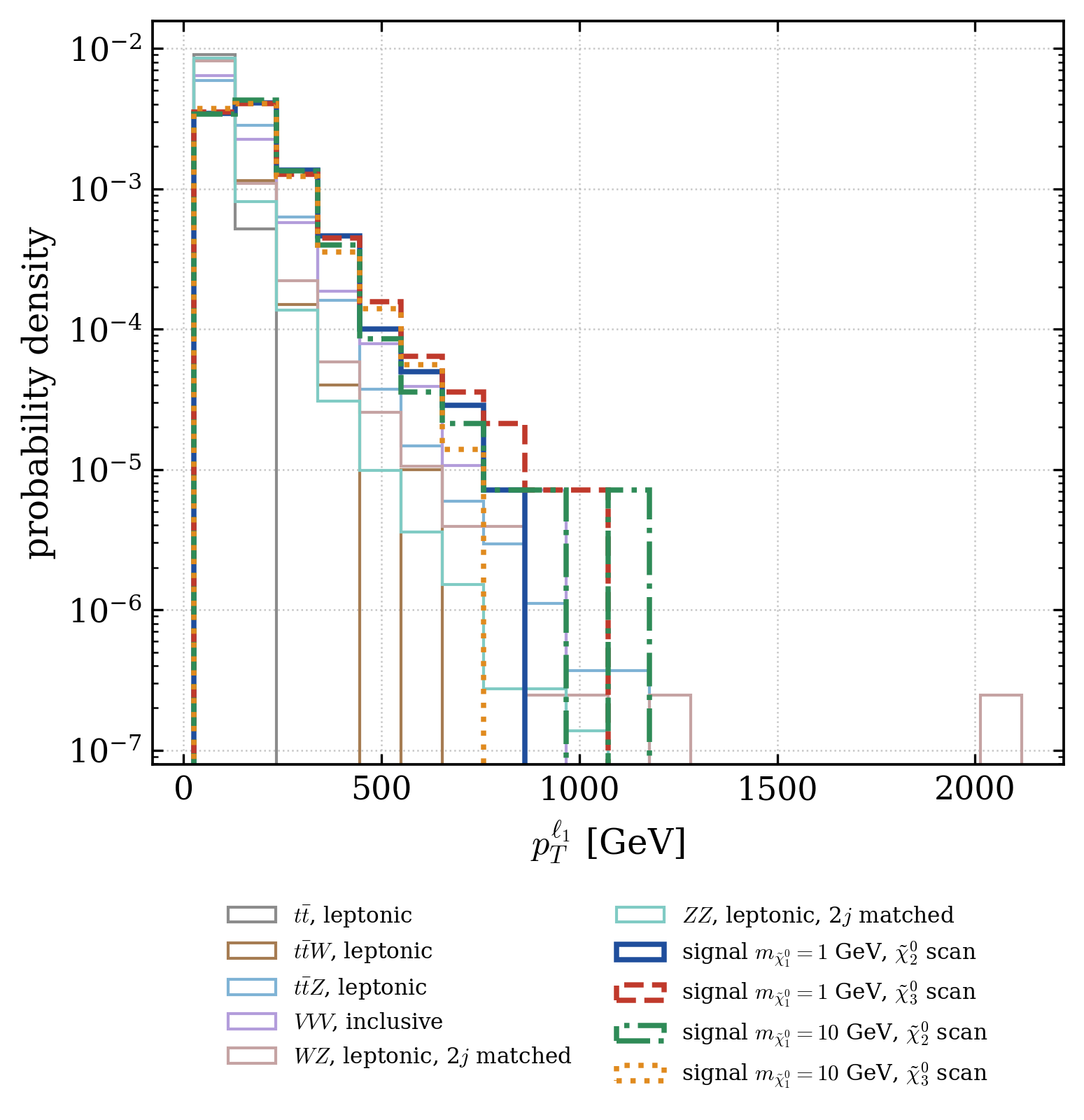}
\includegraphics[width=0.45\textwidth]{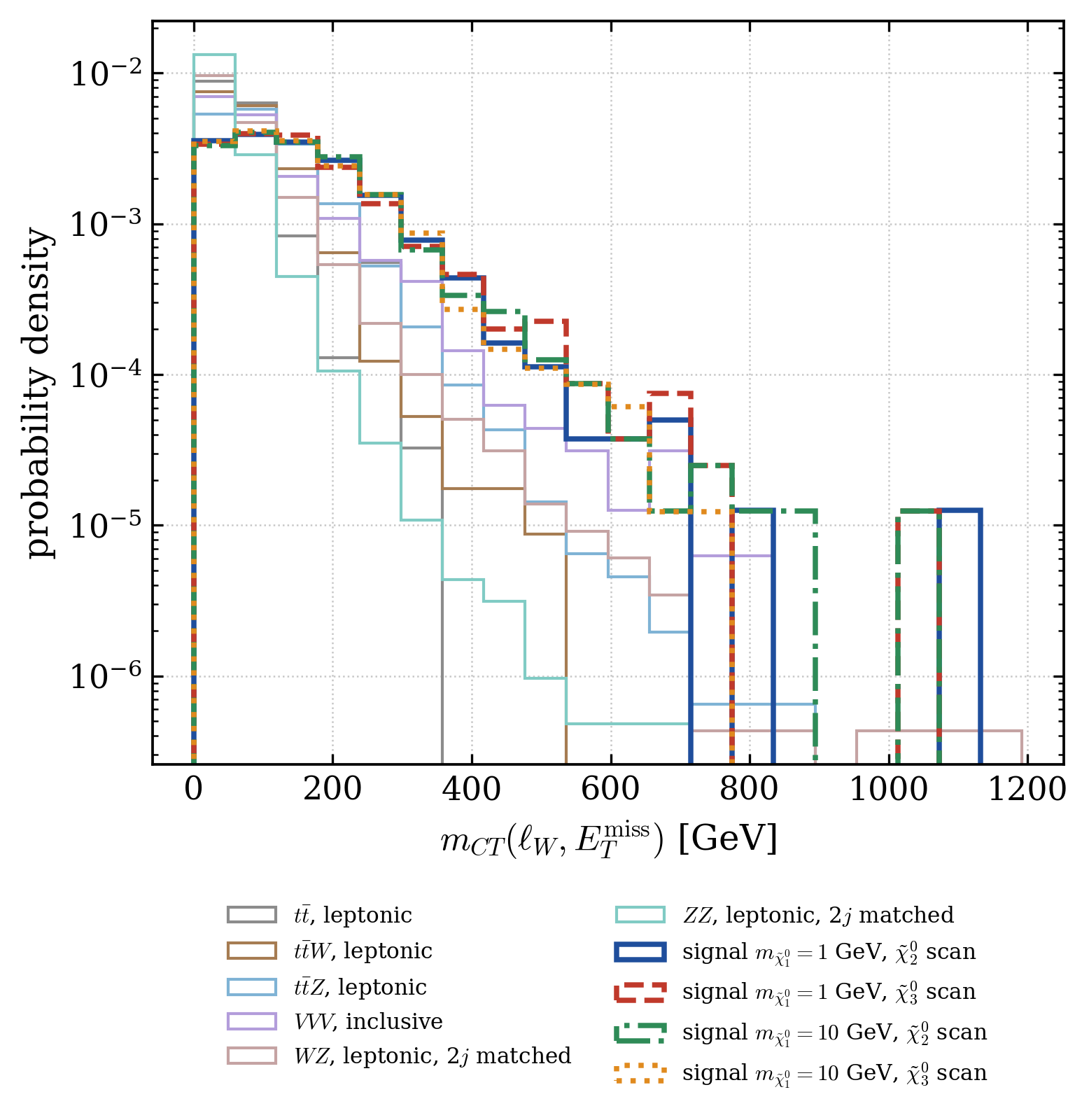}
\includegraphics[width=0.45\textwidth]{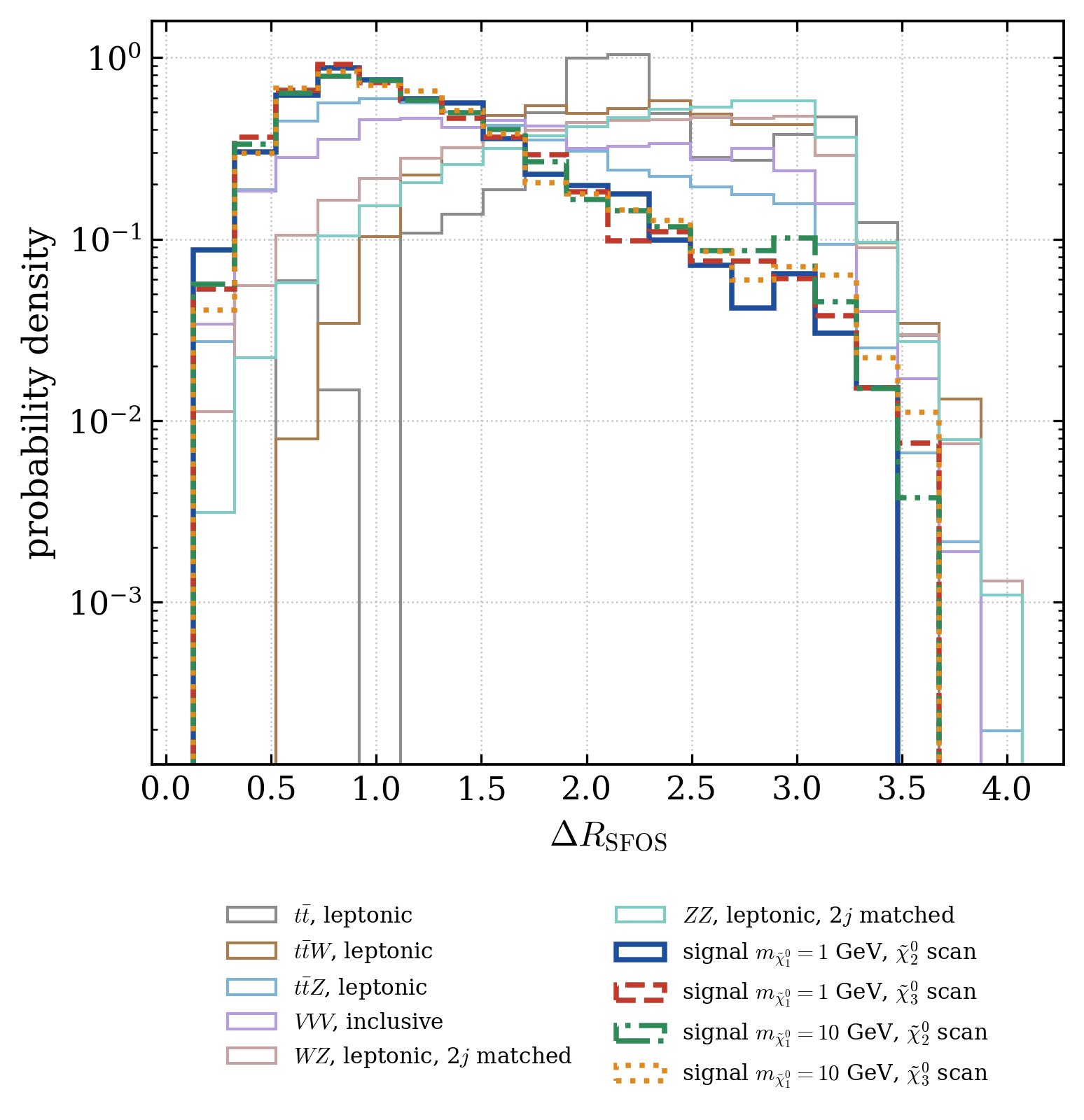}
\caption{Normalised distributions of the five most discriminating observables identified by the \texttt{XGBoost} classifier for the signal benchmark and the SM non-Higgs backgrounds in the $3\ell+\slashed{E}_T$ analysis.}
\label{fig:lep_non_higgs_bkg_top5}
\end{figure}

\begin{figure}[htbp]
\centering
\includegraphics[width=0.45\textwidth]{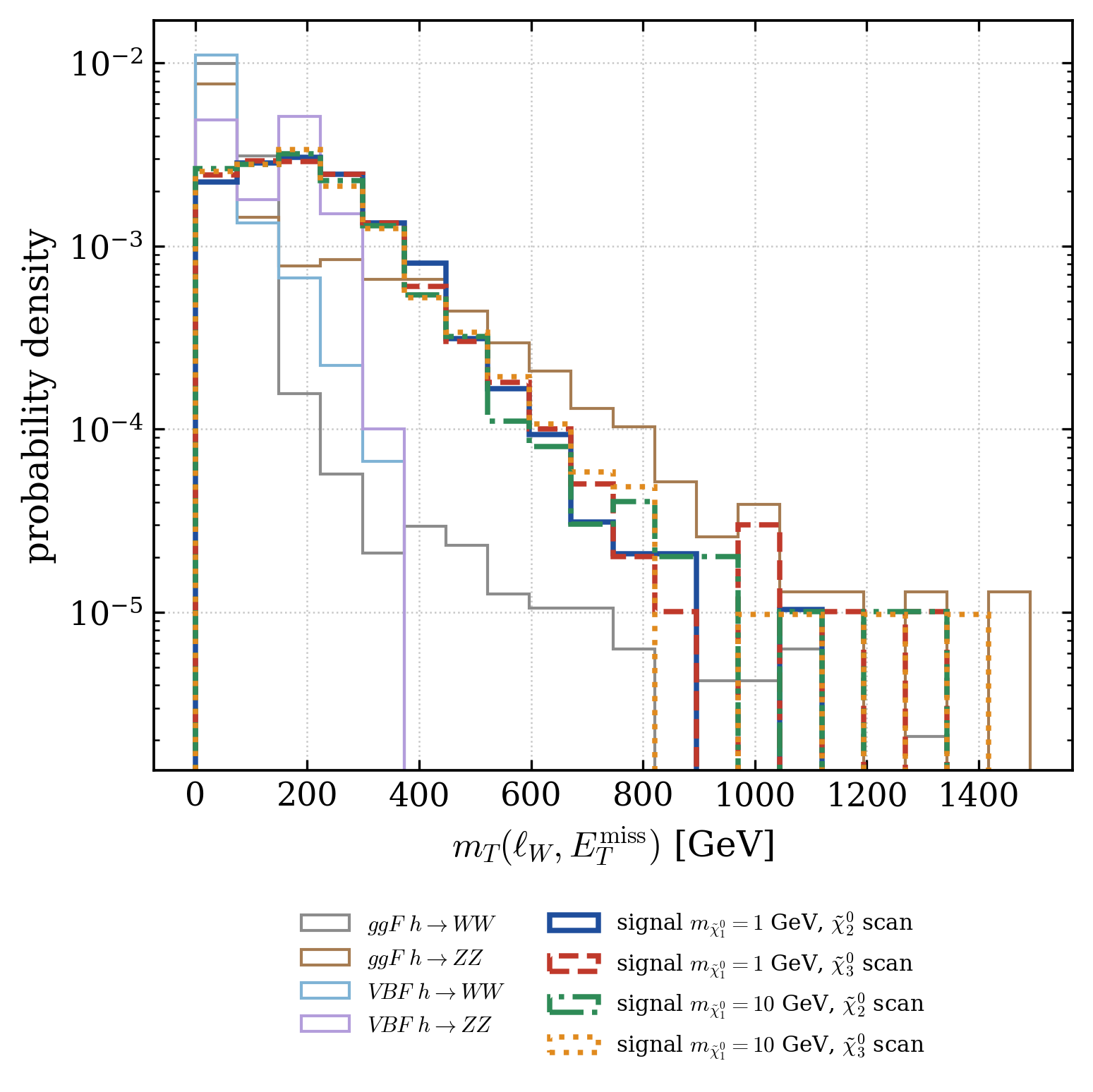}
\includegraphics[width=0.45\textwidth]{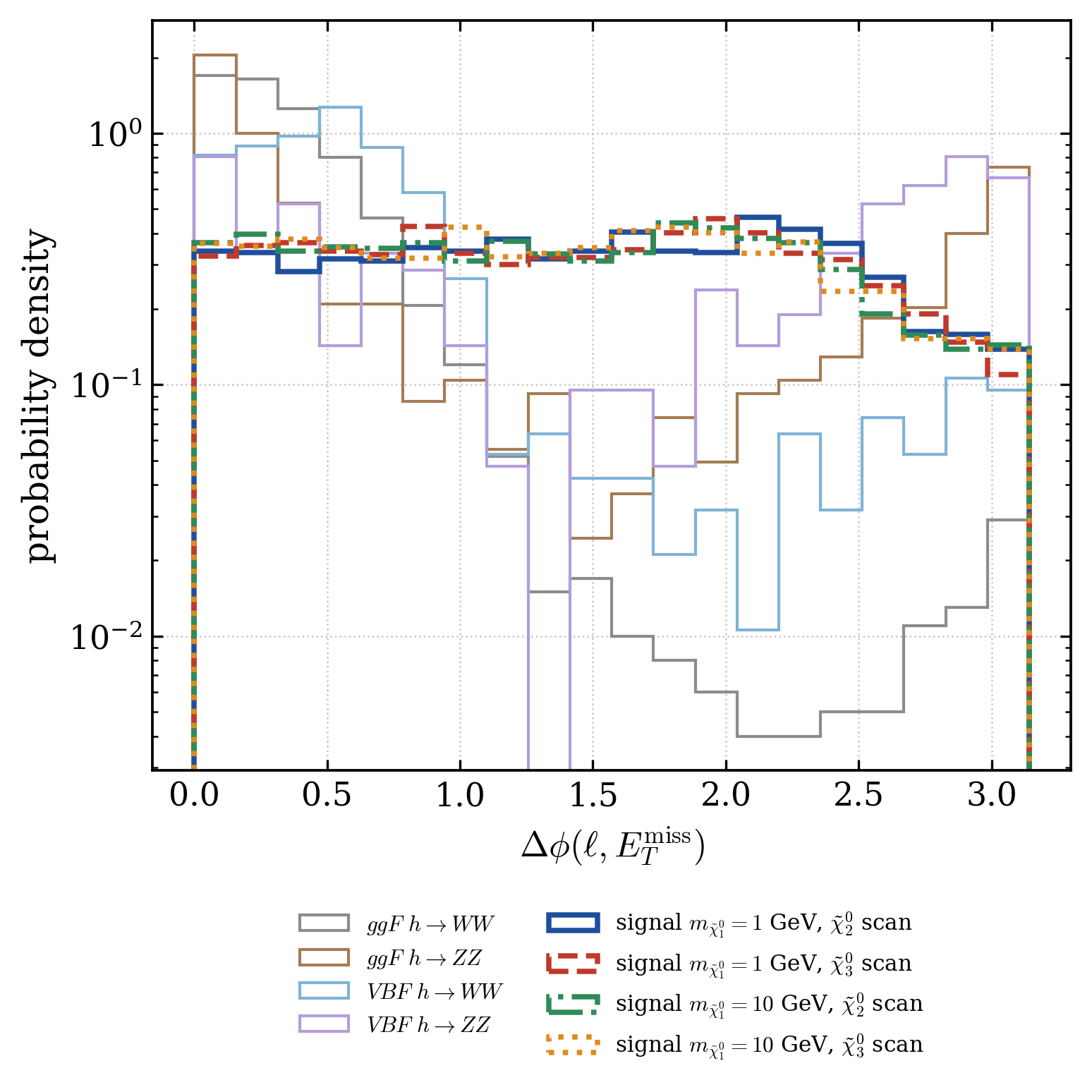}
\includegraphics[width=0.45\textwidth]{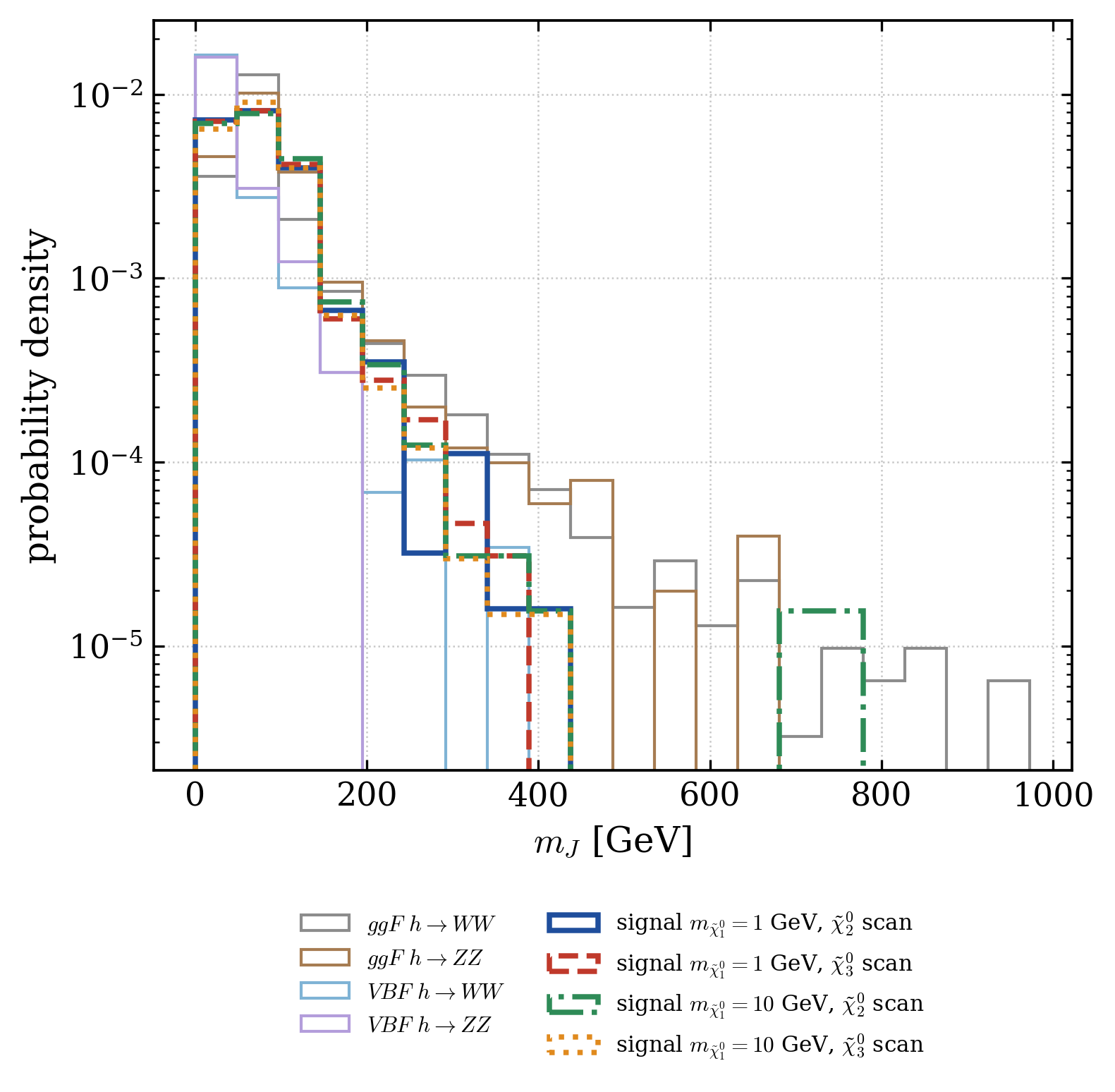}
\includegraphics[width=0.45\textwidth]{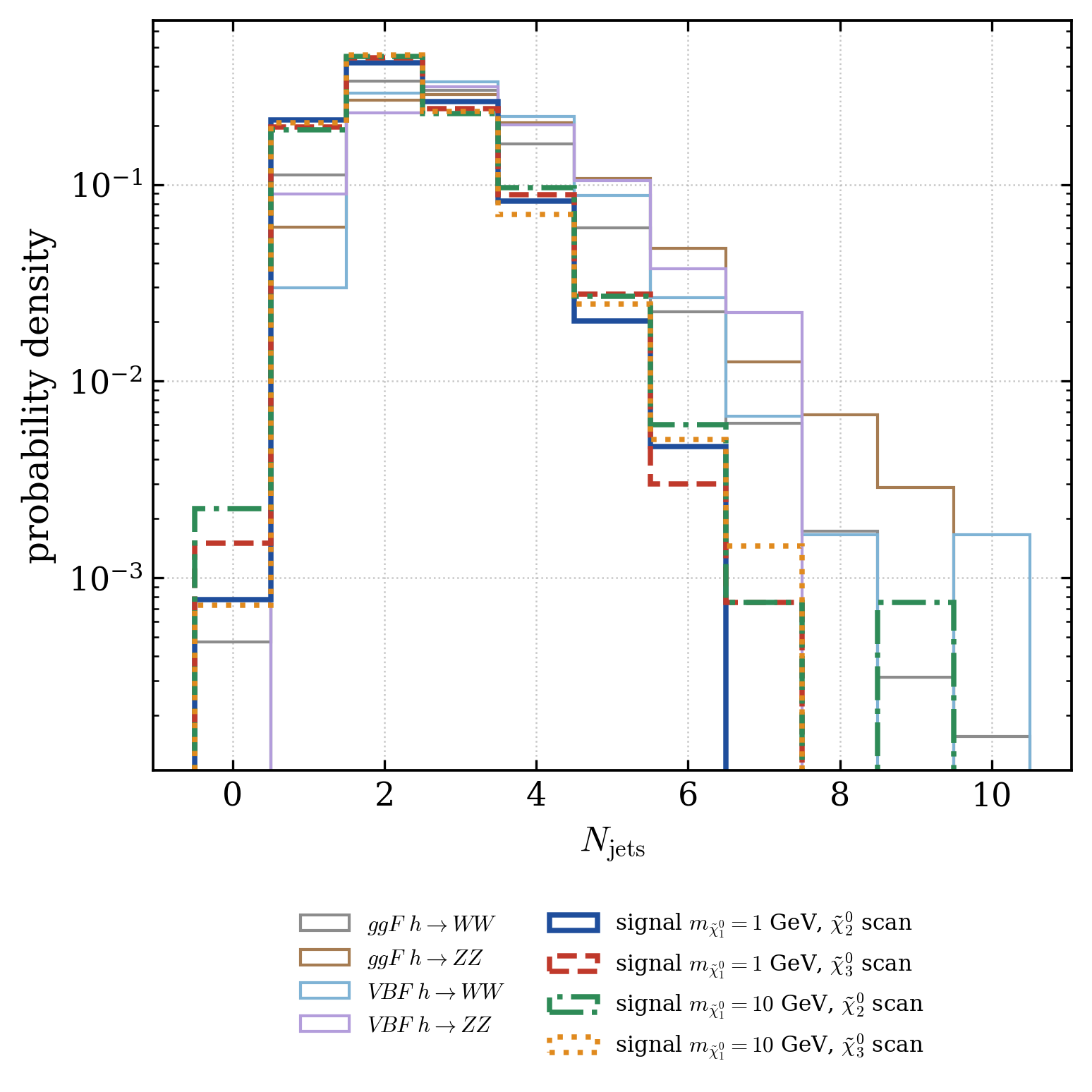}
\includegraphics[width=0.45\textwidth]{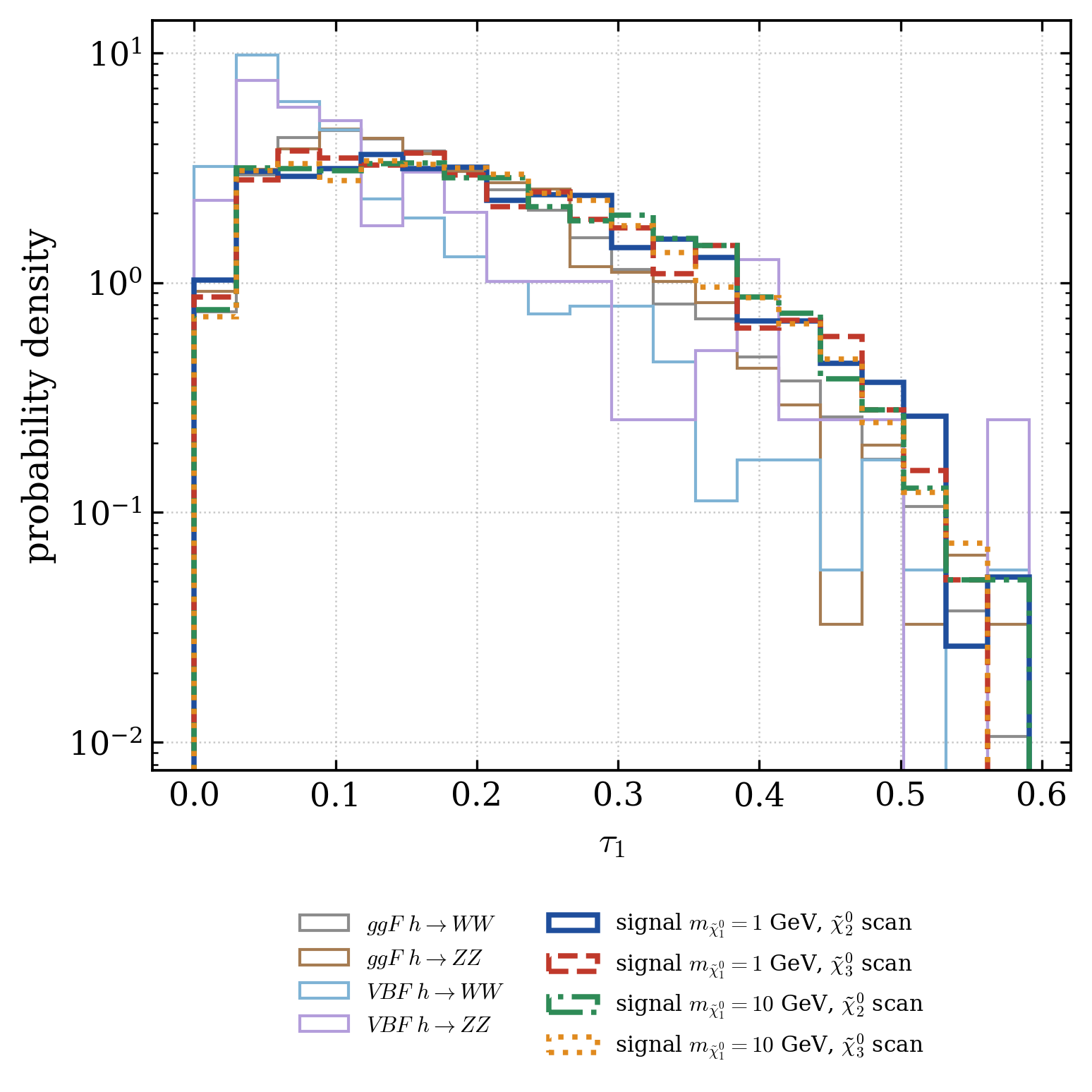}
\caption{Normalised distributions of the five most discriminating observables identified by the \texttt{XGBoost} classifier for the signal benchmark and the SM Higgs backgrounds in the $Z_J+\ell+\slashed{E}_T$ analysis.}
\label{fig:had_higgs_bkg_top5}
\end{figure}

\begin{figure}[htbp]
\centering
\includegraphics[width=0.45\textwidth]{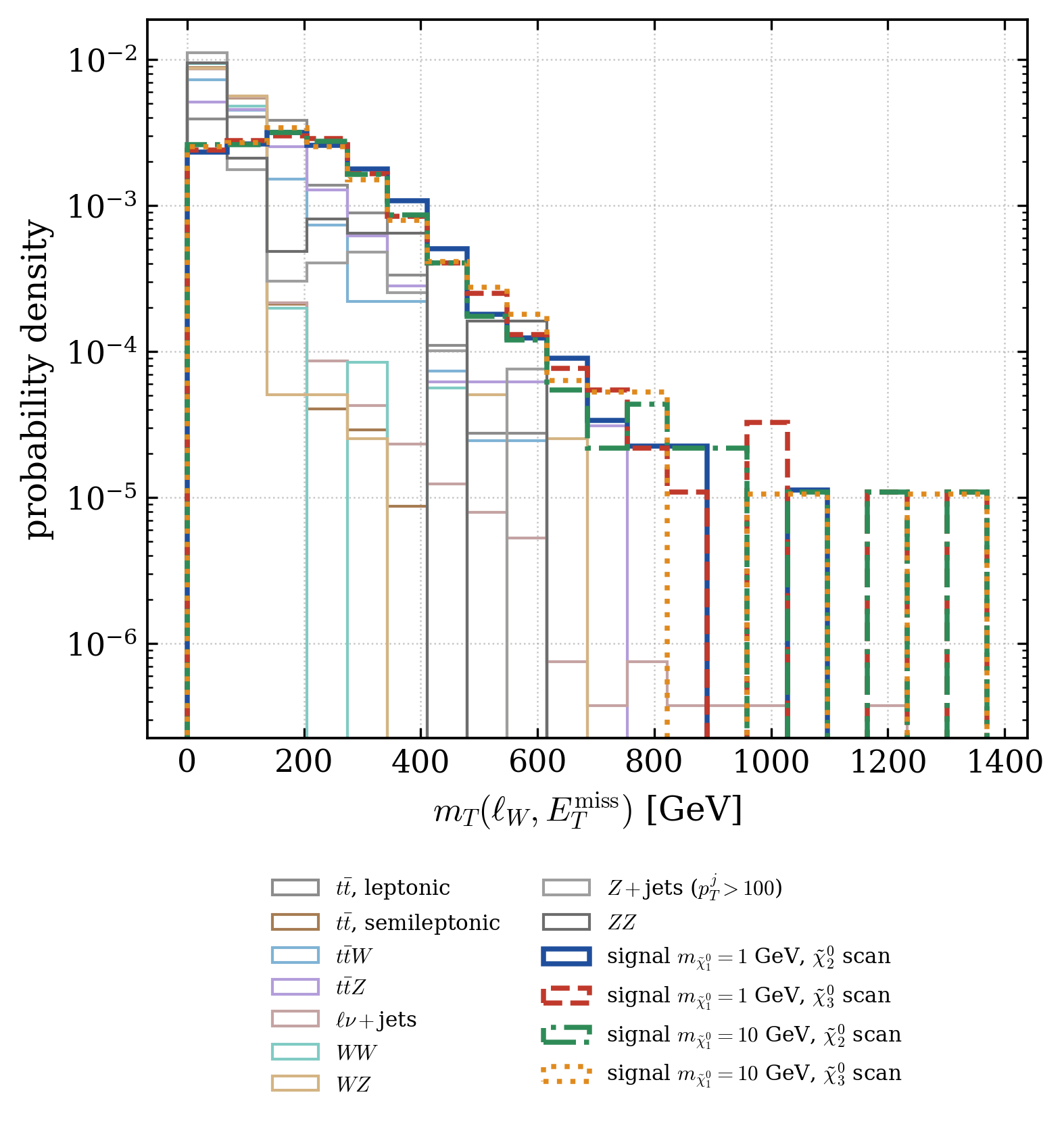}
\includegraphics[width=0.45\textwidth]{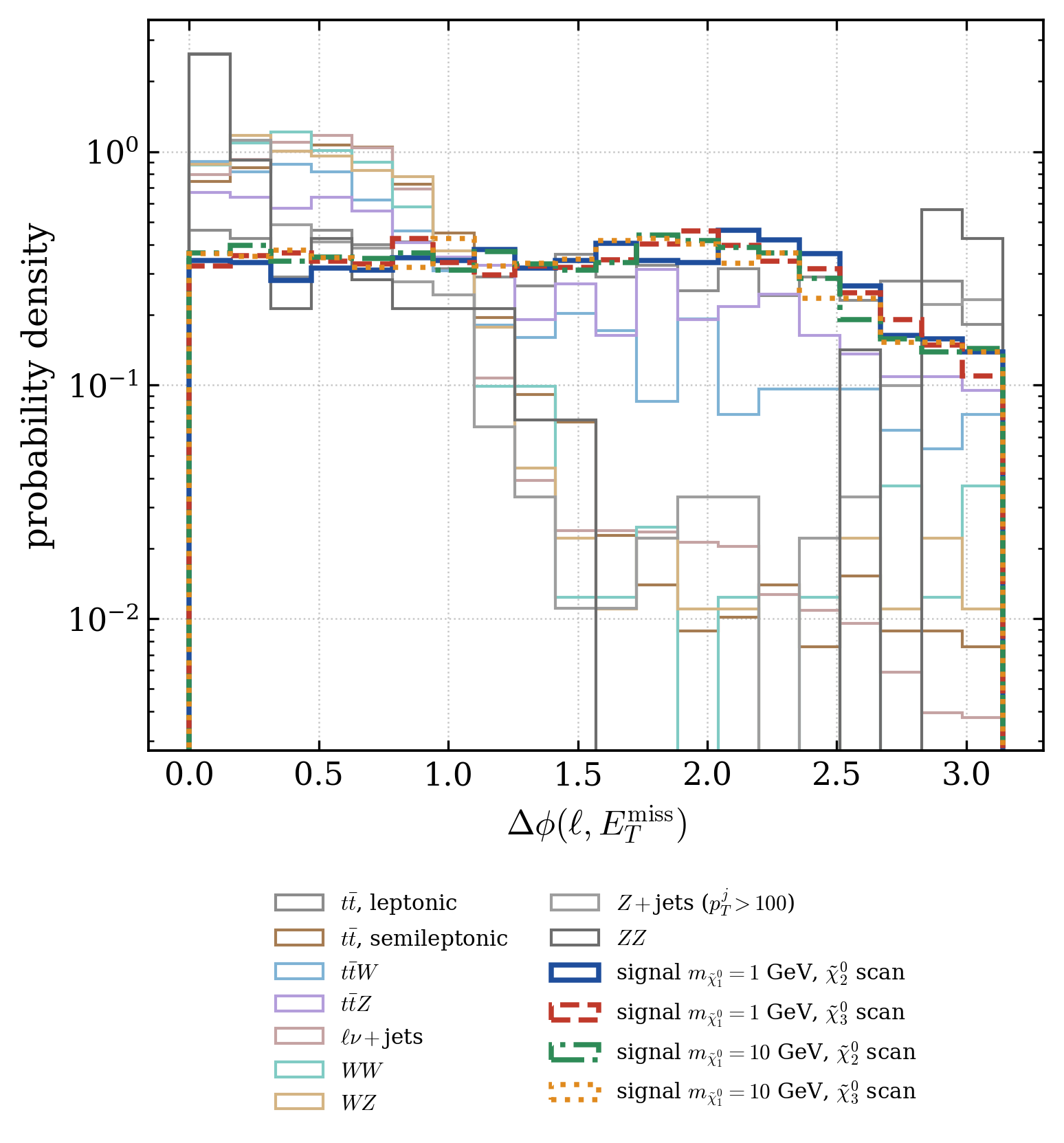}
\includegraphics[width=0.45\textwidth]{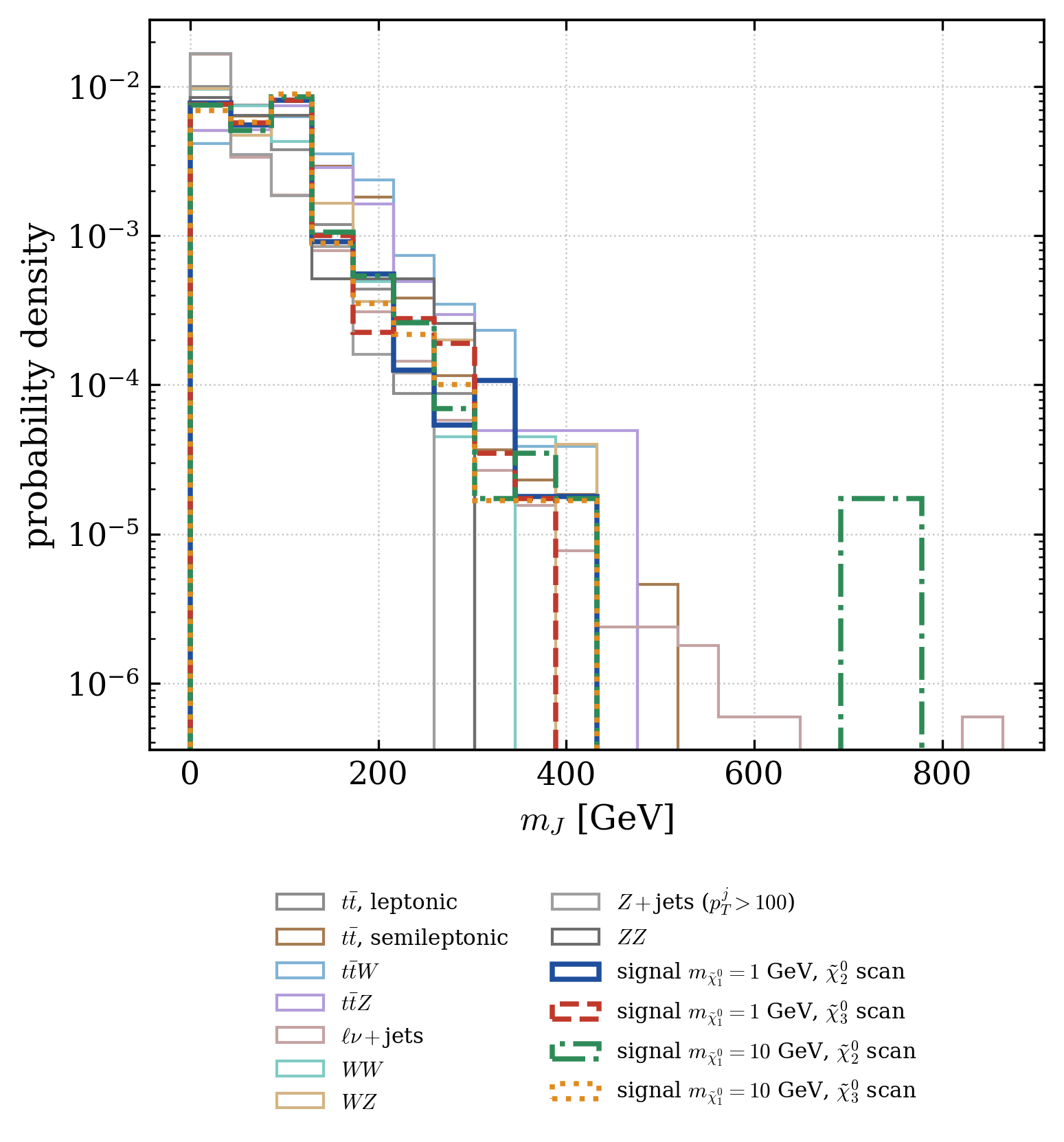}
\includegraphics[width=0.45\textwidth]{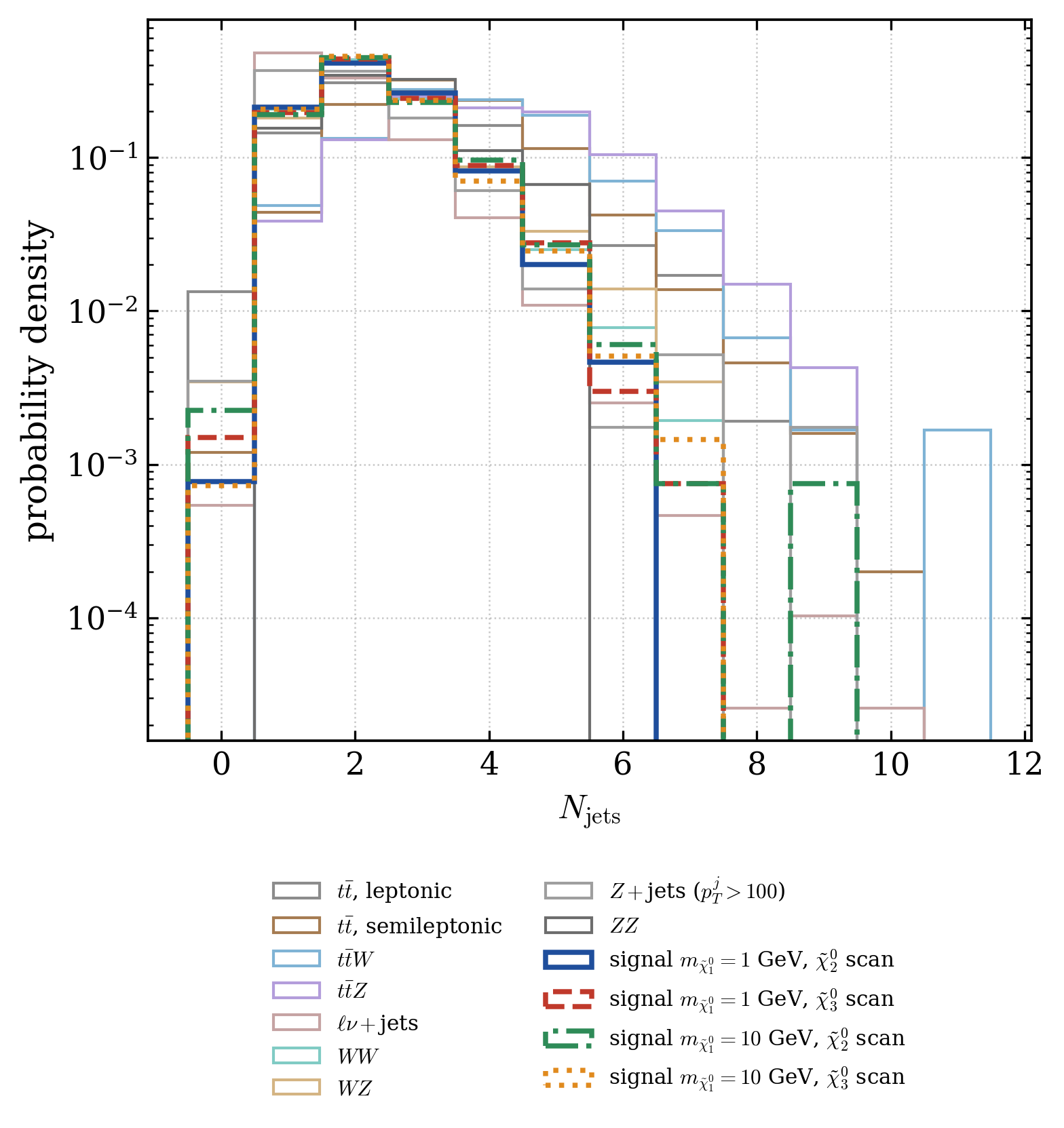}
\includegraphics[width=0.45\textwidth]{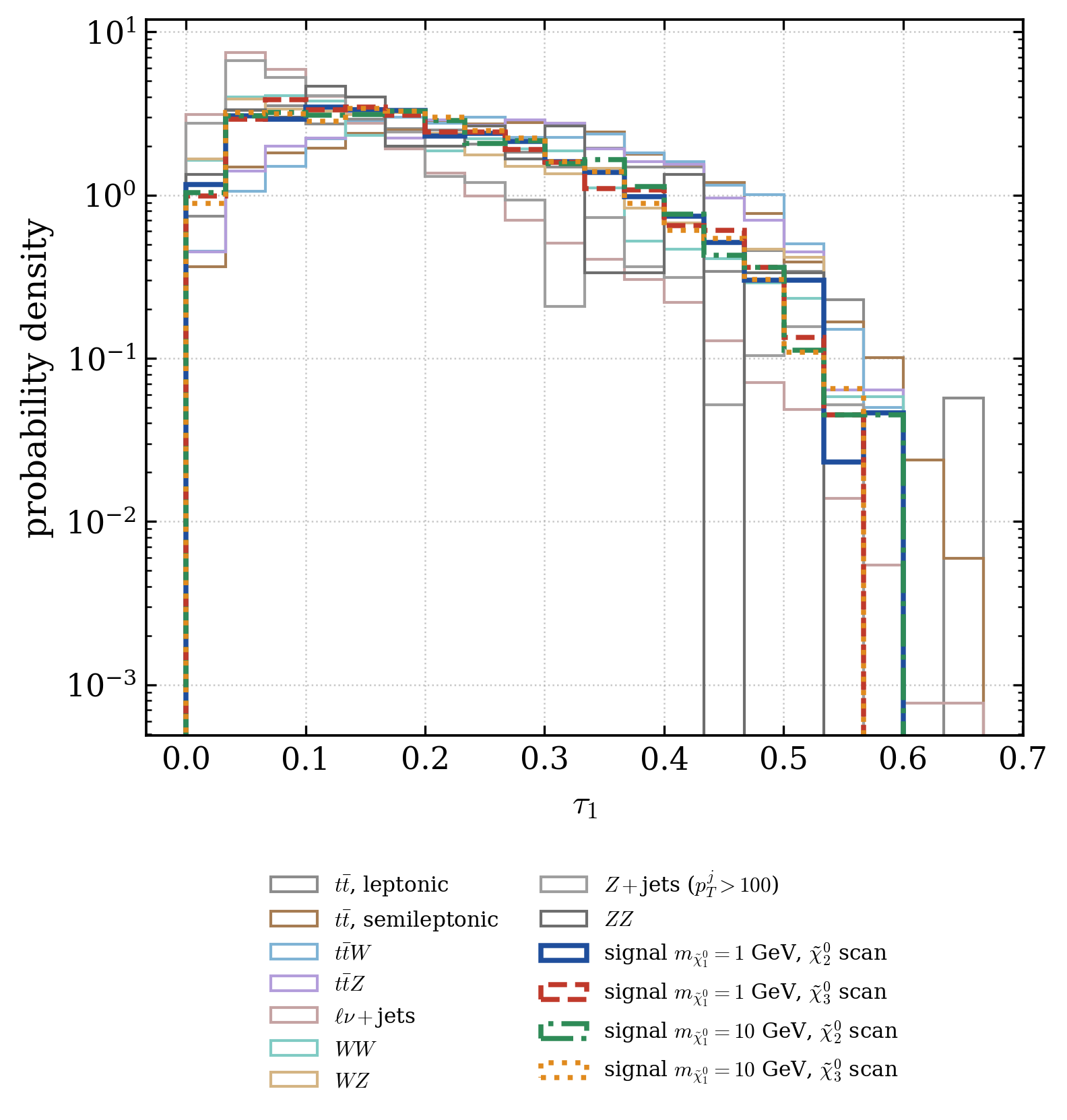}
\caption{Normalised distributions of the five most discriminating observables identified by the \texttt{XGBoost} classifier for the signal benchmark and the SM non-Higgs backgrounds in the $Z_J+\ell+\slashed{E}_T$ analysis.}
\label{fig:had_non_higgs_bkg_top5}
\end{figure}

In this section, we present the distributions of the five most discriminating observables identified by the \texttt{XGBoost} classifiers ranked according to the total gain for the fully leptonic and semileptonic analyses. For the $3\ell+\slashed{E}_T$ final state, the five most important observables are $\slashed{E}_T$, $m_T$, $p_T^{\ell_1}$, $m_{CT}$ and $\Delta R_{\rm SFOS}$. Their distributions for the signal are compared with those of the Higgs and non-Higgs backgrounds in Figs.\,\ref{fig:lep_higgs_bkg_top5} and \ref{fig:lep_non_higgs_bkg_top5}, respectively. Similarly, for the $Z_J+\ell+\slashed{E}_T$ final state, the five most important observables are $m_T$, $\Delta\phi(\ell,\slashed{E}_T)$, $m_J$, $N_{\rm jets}$ and $\tau_1$. The corresponding distributions for the signal and the Higgs and non-Higgs backgrounds are shown in Figs.\,\ref{fig:had_higgs_bkg_top5} and \ref{fig:had_non_higgs_bkg_top5}, respectively. All distributions are shown after applying the preselection requirements discussed in Sections\,\ref{ssec:leptonic_analysis} and \ref{ssec:hadronic_analysis}.

\newpage
\newpage

\newpage

\end{document}